\documentclass[11pt]{article}
\usepackage[margin=1in]{geometry}
\usepackage[T1]{fontenc}
\usepackage[utf8]{inputenc}
\usepackage{lmodern}
\usepackage{amsmath,amssymb,amsthm,bm}
\usepackage{graphicx}
\usepackage{booktabs}
\usepackage[round]{natbib}
\usepackage{setspace}
\usepackage{array}
\usepackage[colorlinks=true,allcolors=blue]{hyperref}

\usepackage{float}
\usepackage{adjustbox}
\usepackage{longtable}
\usepackage{subcaption}
\newcommand{\indicator}{\mathbb{I}}

\makeatletter
\renewcommand\@fnsymbol[1]{\@arabic{#1}}
\makeatother

\newenvironment{keywords}{\par\medskip\noindent\textbf{Keywords:} }{\par}

\begin{document}

\title{Bayesian variable selection in occupancy models: a general, automated and scalable framework}

\author{%
  Fabian R. Ketwaroo\thanks{Swiss Ornithological Institute, Sempach, Switzerland.
    Corresponding author: \texttt{fabian.ketwaroo@vogelwarte.ch}}
  \and
  Eleni Matechou\thanks{School of Mathematical Sciences, Queen Mary University of London, UK.}
  \and
  Nicolas J. Deere\thanks{Durrell Institute of Conservation and Ecology (DICE), School of
    Natural Sciences, University of Kent, London and South East University Group,
    Canterbury, Kent, UK.}
  \and
  Gurutzeta Guillera-Arroita\thanks{Pyrenean Institute of Ecology, Spanish National
    Research Council (CSIC), Jaca, Spain; School of Agriculture, Forest and Ecosystem
    Science, University of Melbourne, Parkville, Australia.}
}
\date{}

\maketitle
\date{}

\maketitle

\begin{abstract}

Occupancy models infer species distributions and their dynamics from detection/non-detection data, linking sub-models for occupancy, persistence and colonisation to a detection sub-model that accounts for imperfect detection. Identifying the covariates that drive each sub-model remains challenging, because candidate models multiply combinatorially across sub-models, making exhaustive comparison intractable for large covariate sets. We develop a Bayesian variable selection framework for occupancy models that explores high-dimensional model spaces on the full candidate set, without covariate pre-screening. Pólya--Gamma data augmentation yields conditionally conjugate updates, removing the need for tuning-intensive trans-dimensional algorithms. The framework covers single-species static, single-species dynamic and multi-species static occupancy models within a unified architecture, jointly selecting covariates and estimating their effects in all sub-models. Simulation studies show reliable covariate selection and parameter estimation for all three model classes. We illustrate the framework with three case studies. For a single-species static model of northern spotted owls, it agrees with an established AIC-based analysis on the dominant effects while identifying a detection effect absent from the original selected set. For a single-species dynamic model of Eurasian skylarks, operating on the full candidate set improves out-of-sample discrimination in every hold-out year relative to AIC-based pre-screening, while selecting a model with roughly half as many parameters. Finally, a multi-species static model of a tropical mammal community in Malaysian Borneo demonstrates scalability to more than $2^{52}$ candidate models per species.
\end{abstract}


{
\maketitle}





\section{Introduction}

Monitoring species occurrence and understanding the environmental drivers of species distributions and their dynamics are central goals in ecology and conservation \citep{thuiller_ecological_2024}. Species occurrence can be inferred from presence/absence records collected across sites, but target organisms are rarely detected with certainty. Imperfect detection conflates true and false absences, and failure to account for it induces bias in estimated species--environment relationships, species distributions and temporal dynamics \citep{kery2011, lahozmonfort2014}. Occupancy models (OMs) address this by using replicated surveys to estimate occupancy, and its changes over time (persistence and colonisation), jointly with detection probabilities in linked sub-models, thereby separating the latent ecological process from the observation process \citep{guillera2017modelling}.

By relating detection/non-detection data to environmental covariates within this framework, practitioners can identify the conditions that drive each of these processes and anticipate responses to environmental change, informing the management of threatened species \citep{berg_adapt_2010, deere2022riparian, burton2024mammal}. Advances in remote sensing and spatial data infrastructures have substantially expanded the pool of available covariates to explain spatio-temporal patterns of occurrence \citep{davies_advances_2014}. Although a large covariate set can provide greater insight into the environmental drivers of species occurrence, including too many covariates increases the risk of overfitting, while omitting ecologically relevant ones limits inference. These challenges are compounded by the hierarchical structure of OMs: covariates must be selected for each sub-model, so the candidate model space expands combinatorially.

Variable selection in OMs is typically approached through information criteria 
such as AIC \citep{akaike1974new} or WAIC \citep{watanabe2013widely}, implemented 
via stepwise selection or multi-model inference \citep{goldstein2024ecologists, 
kelleher2025twenty}. However, these approaches share a fundamental limitation \citep{whittingham2006we, 
grueber2011multimodel, sutherland2023practical}: exhaustive 
model comparison becomes computationally intractable as the candidate covariate space grows, 
forcing practitioners to rely on heuristic pre-screening that artificially restricts 
the candidate covariate set before selection even begins. Such pre-screening risks excluding key environmental drivers, introducing spurious associations into the analysis, and thus reducing predictive performance \citep{briscoe2021can}.

Bayesian variable selection (BVS) offers a principled solution: by placing a prior over the full candidate set and exploring it stochastically, it avoids pre-screening and propagates model selection uncertainty into posterior inference \citep{hoeting1999bayesian, barbieri2004optimal, dormann2018model}. In this paper, we develop a general, automated and scalable BVS framework for OMs. Using P\'olya--Gamma data augmentation \citep{polson2013bayesian}, we express the logistic likelihood components of OMs in conditionally Gaussian form. Conditional on the augmented variables, this yields a closed-form marginal likelihood for any candidate covariate subset, so that the model space can be explored efficiently by simple add--delete--swap Metropolis--Hastings moves with the coefficients integrated out. This removes the need for reversible-jump algorithms and proposal tuning \citep{green1995reversible, hooten2015guide}. Our approach also deals with the dependence between the detection and ecological sub-models. Misspecifying the detection sub-model biases inference on latent occupancy, and vice versa \citep{bromaghin2013plausible, broms2016model}. Because covariates are selected and their effects estimated for all sub-models in a single analysis, uncertainty about the covariate set in one sub-model is carried through to inference in the others.

The framework accommodates the three most widely used classes of OMs: single-species, single-season static occupancy models (SSOM; \citealp{mackenzie2002estimating}); single-species,
multiple-season dynamic occupancy models (SDOM; \citealp{mackenzie2003estimating}); and multi-species,
single-season static occupancy models (MSOM), also known as community occupancy models \citep{dorazio2005estimating, devarajan_multi-species_2020} within a unified inferential architecture, simultaneously selecting covariates and estimating their 
effects across all model components. 
To our knowledge, this is the first conjugate, tuning-free BVS approach applicable across these major classes of OMs.

The remainder of the paper is organised as follows. Section~\ref{sec:method}
sets out the general OM, the variable selection prior and the
MCMC algorithm. Section~\ref{sec:sim} reports simulation
studies for all three model classes, assessing recovery of known covariate
effects across sampling effort and baseline regimes. Section~\ref{sec:cs} presents one case study for each model class. The
northern spotted owl SSOM uses a candidate set small enough for direct benchmark against a published model selection.
The Eurasian skylark SDOM compares selection on the full candidate
set of 14 covariates with a published model in which covariates were first
screened individually by AIC. The tropical mammal MSOM has 26 candidate covariates
in each of the occupancy and detection sub-models, leading to
$2^{52}$ candidate models per species. Section~\ref{sec:discuss} discusses limitations and directions for extension. An \textsf{R} package, \texttt{bvsOccupancy}, implementing the proposed methods
is freely available at \url{https://github.com/Fabian-Ketwaroo/bvsOccupancy}.

\section{Modelling and inference approach}
\label{sec:method}

We present the model and MCMC algorithm for the most general setting, a
multi-species, multiple-season dyanmic OM. The SSOM, SDOM and MSOM are special cases
obtained by restricting the number of species $S$ and survey periods $T$:
$S=T=1$, $S=1$ and $T>1$, and $S>1$ and $T=1$, respectively. The general model
($S>1$, $T>1$) is also implemented in the accompanying \textsf{R} package.

We consider detection/non-detection data collected on $S$ species
($s=1,\ldots,S$), across $M$ sites ($m=1,\ldots,M$),
within $T$ survey periods ($t=1,\ldots,T$). Each site can be visited
on repeated sampling occasions within a survey period. We denote the
number of occasions at site $m$ and period $t$ by $J_{m,t}\ge 1$ and
index occasions by $j=1,\ldots,J_{m,t}$, thereby accommodating uneven
replication across sites and periods. Let $z_{s,m,t}\in\{0,1\}$ be a latent indicator of occupancy:
$z_{s,m,t}=1$ if species $s$ occupies site $m$ during survey period
$t$, and $0$ otherwise. As is standard
\citep{mackenzie2003estimating}, we assume that occupancy status is
constant within a survey period and may change between periods. Let $y_{s,m,j,t}\in\{0,1\}$ be the observed detection/non-detection
of species $s$ at site $m$, occasion $j$ in survey period $t$.

\paragraph{Process model}
In the first survey period, which is the only period in static models ($T=1$),
$z_{s,m,1}\sim \text{Bernoulli}\big(\psi_{s,m,1}\big),$
where $\psi_{s,m,1}$ is the initial occupancy probability for species
$s$ at site $m$. When $T>1$, occupancy in subsequent periods follows the dynamic
formulation:
$z_{s,m,t}\sim \text{Bernoulli}\!\left( z_{s,m,t-1}\,\phi_{s,m,t-1}
+ \big(1-z_{s,m,t-1}\big)\,\zeta_{s,m,t-1} \right),$
where $\phi_{s,m,t-1}$ is the persistence probability, and
$\zeta_{s,m,t-1}$ is the colonisation probability for species $s$ at site $m$ from period $t-1$ to $t$.

\paragraph{Observation model}
Conditional on occupancy, detections are assumed independent within a survey
period, with
$y_{s,m,j,t}\sim \text{Bernoulli}\big( z_{s,m,t}\,p_{s,m,j,t} \big),$
where $p_{s,m,j,t}$ is the detection probability of species $s$ at
occasion $j$ given presence at site $m$ during period $t$. Replication
(i.e., $J_{m,t}\ge 2$ at least for a subset of sites) is required
for robust separate identification of occupancy and detection
\citep{guillera2017modelling}. We assume detections are true, so that the observation process admits
false negative but not false positive errors. We hereafter refer to $\psi$, $\phi$, $\zeta$ and $p$ as the initial occupancy, persistence,
colonisation and detection components of the model; when $T=1$, we refer to
$\psi$ simply as the occupancy probability.

\paragraph{Joint likelihood}
The joint likelihood of the general OM can be expressed as
{
\begin{align}
L(\psi,\phi,\zeta,p;\,y,z) &=
\prod_{s=1}^S\prod_{m=1}^M
\bigg\{\psi_{s,m,1}^{z_{s,m,1}}(1-\psi_{s,m,1})^{1-z_{s,m,1}}
\prod_{t=2}^T\bigg[
\bigl(\phi_{s,m,t-1}^{z_{s,m,t}}
(1-\phi_{s,m,t-1})^{1-z_{s,m,t}}\bigr)^{z_{s,m,t-1}}
\nonumber\\
&\quad
\bigl(\zeta_{s,m,t-1}^{z_{s,m,t}}
(1-\zeta_{s,m,t-1})^{1-z_{s,m,t}}\bigr)^{1-z_{s,m,t-1}}
\bigg]
\prod_{t=1}^T\prod_{j=1}^{J_{m,t}}
\bigl(p_{s,m,j,t}^{y_{s,m,j,t}}
(1-p_{s,m,j,t})^{1-y_{s,m,j,t}}\bigr)^{z_{s,m,t}}
\bigg\}.
\label{eq:likelihood}
\end{align}
The product over species implies that species are conditionally independent given their coefficients; in multi-species models they remain marginally
dependent through a shared community-level prior on those coefficients (Section~\ref{s:inference}).

\subsection{Inference}
\label{s:inference}

We adopt a Bayesian approach using Markov chain Monte Carlo (MCMC),
treating occupancy states $z_{s,m,t}$ as latent.

\paragraph{Logistic regressions and variable inclusion indicators}

For each model component $\xi\in\{\psi,\phi,\zeta,p\}$, the
species-specific probabilities $\xi_s$ are linked to covariates
through logistic regression with BVS,
enabling simultaneous inference on which covariates are included and on 
their regression parameters. Let $D_\gamma^\xi$ denote the total number of candidate covariate groups 
(continuous covariates, binary indicators, and multi-level categorical factors) and $D_\beta^\xi$ the 
total number of predictor parameters. 
Variable inclusion is governed by a binary vector $\gamma^{\xi}_s$ of length 
$D_\gamma^\xi$, where $\gamma^{\xi}_{s,\ell} = 1$ indicates that candidate 
covariate group $\ell$ is included in the linear predictor for component $\xi$ 
and species $s$, and $\gamma^{\xi}_{s,\ell} = 0$ that it is excluded. Define $d^{\xi}_s=\sum_{\ell=1}^{D_\gamma^\xi}\gamma^{\xi}_{s,\ell}$ as 
the number of included covariate groups for species $s$ within component $\xi$, and 
let $r_s^\xi$ denote the corresponding number of included regression parameters. 
For $i = 1, \ldots, n_s^{\xi}$, $\text{logit}(\xi_{s,i}) = X^{\xi}_{s,i}\nu^{\xi}_{s},$
where $\nu^{\xi}_s=(\mu^{\xi}_s,\beta^{\xi}_s)^\top$ is a vector of
length $r^{\xi}_s+1$ collecting the species intercept $\mu^{\xi}_s$ and the
regression coefficients $\beta^{\xi}_s$ for included parameters, and $X^{\xi}_{s}$ is 
the corresponding $n^{\xi}_s\times(r^{\xi}_s+1)$ design matrix (first column is the
intercept). Specifically, $n^{\xi}_s$ counts site indices $m$ for $\psi$;
site--period pairs $(m,t-1)$, $t=2,\ldots,T$, with $z_{s,m,t-1}=1$ for
$\phi$; site--period pairs $(m,t-1)$, $t=2,\ldots,T$, with
$z_{s,m,t-1}=0$ for $\zeta$; and site--occasion--period triples
$(m,j,t)$ with $z_{s,m,t}=1$ for $p$. Because $z$ is sampled rather than fixed, the rows entering the conditional updates for $\phi$, $\zeta$ 
and $p$ and hence $n^{\xi}_s$ vary between MCMC iterations. The species intercept is always included, so selection operates only
over the $D_\gamma^\xi$ candidate covariate groups. Continuous covariates are standardised. A categorical covariate with $L_\ell+1$ levels forms a group of $L_\ell$ 
dummy-coded parameters relative to a reference level, and a single inclusion 
indicator $\gamma^\xi_{s,\ell}$ governs all $L_\ell$ associated entries of 
$\beta^\xi_s$ jointly, so $D_\beta^\xi > D_\gamma^\xi$ whenever at 
least one categorical covariate has more than two levels.

\paragraph{Priors}
Following \citet{griffin2020modelling} and \citet{ley2009effect}, we
employ Beta--Bernoulli priors on the inclusion indicators: $\gamma^{\xi}_{s,\ell} \sim \text{Bernoulli}(\tau^{\xi}_s),$ and $\tau^{\xi}_s \sim \text{Beta}\!\Big(1,\frac{D_\gamma^\xi-\bar{d}^\xi}{\bar{d}^\xi}\Big),$
for covariate group $\ell \in \{1, \ldots, D_\gamma^\xi\}$, where $\bar{d}^\xi$, with $0 < \bar{d}^\xi < D_\gamma^\xi$, is the prior expected 
number of included covariate groups; default values are given in Web 
Appendix~\ref{subsec:BVS_priors}. We assign multivariate Normal priors to the linear predictor
coefficients $\nu^{\xi}_s$. For multi-species models, we treat these
parameters as random effects arising from a shared community-level
distribution, capturing the tendency for species within a community
to respond similarly to environmental gradients
\citep{dorazio2005estimating}: $\nu^{\xi}_s \mid \gamma^{\xi}_s \sim
\text{Multivariate Normal}(\alpha^{\xi}_{\gamma^{\xi}_s},
\Sigma^{\xi}_{\gamma^{\xi}_s}),$ where $\alpha^{\xi}_{\gamma^{\xi}_s}$ and $\Sigma^{\xi}_{\gamma^{\xi}_s}$ denote 
the subvector and submatrix corresponding to the intercept and the included 
covariate groups indicated by $\gamma^{\xi}_s$. These are derived from the full 
community-level mean vector $\alpha^{\xi} = (\alpha^\xi_0, \alpha^\xi_1, \ldots, 
\alpha^\xi_{D_\beta^\xi})^\top$ and a block-diagonal covariance matrix 
$\Sigma^{\xi}$, constructed from a vector 
of variance parameters $\sigma^2_\xi = (\sigma^2_{\xi,0}, \sigma^2_{\xi,1}, 
\ldots, \sigma^2_{\xi,D_\gamma^\xi})$: one for the intercept and one per 
covariate group. Each continuous covariate contributes a scalar block, and each 
categorical covariate a block whose off-diagonal structure renders the prior on 
its dummy variable coefficients invariant to the choice of reference level. The index $0$ denotes the community-level hyperparameters for the 
species-specific intercepts. For single-species models, $\alpha^{\xi}$ and 
$\Sigma^{\xi}$ are treated as fixed hyperparameters carrying the same block 
structure, so the invariance property holds in both specifications. Full prior 
specifications for all model components are provided in Web 
Appendix~\ref{subsec:BVS_priors}.

\paragraph{Posterior target}
For simplicity, let $\nu^{\xi} = \{\nu^{\xi}_s\}_{s=1}^S$ and
$\gamma^{\xi} = \{\gamma^{\xi}_s\}_{s=1}^S$ such that
$\nu = (\nu^{\psi}, \nu^{\phi}, \nu^{\zeta}, \nu^p)$ and
$\gamma = (\gamma^{\psi}, \gamma^{\phi}, \gamma^{\zeta}, \gamma^p)$.
Community-level hyperparameters are denoted by
$\alpha = (\alpha^{\psi}, \alpha^{\phi}, \alpha^{\zeta}, \alpha^{p})$
and $\sigma^2 = (\sigma^2_{\psi}, \sigma^2_{\phi}, \sigma^2_{\zeta},
\sigma^2_p)$. Because the Beta prior on the inclusion probabilities $\tau^{\xi}_s$ is conjugate 
to the Bernoulli inclusion indicators, $\tau^{\xi}_s$ can be marginalised out 
analytically and need not be sampled. The joint posterior
distribution over all remaining unknowns is proportional to $f(\nu, \alpha, \sigma^2, \gamma, z \mid y) \propto L(\nu; y, z) \,
f(\nu \mid \alpha, \sigma^2, \gamma) \, f(\gamma) \, f(\alpha) \,
f(\sigma^2)$, where $f(\cdot)$ denotes a generic probability density function, 
identified by its arguments, and the joint likelihood $L(\nu; y, z)$ corresponds 
to Equation~\eqref{eq:likelihood} with the probabilities $\psi, \phi, \zeta$ and 
$p$ evaluated as deterministic functions of $\nu$ via their respective logistic 
regression links. For single-species models ($S = 1$), $\alpha$ and $\sigma^2$ 
are fixed hyperparameters, so $f(\alpha)$ and $f(\sigma^2)$ are omitted.

\paragraph{P\'olya--Gamma augmentation and variable selection} Variable selection in OMs is complicated by the logistic likelihood components, 
which are not conjugate to Gaussian priors. The marginal likelihood of a 
candidate covariate set is therefore not available in closed form. We address this by 
introducing P\'olya--Gamma (PG) latent variables \citep{polson2013bayesian}, 
which render the logistic likelihood conditionally Gaussian. Because the 
community-level priors on $\nu^\xi_s$ are also Gaussian, $\nu^\xi_s$ can then be 
integrated out analytically, yielding a closed-form marginal 
likelihood for any candidate covariate set conditional on the PG weights, the occupancy 
states, and, for 
multi-species models, the community-level hyperparameters. Variable selection then proceeds 
by Metropolis--Hastings moves on $\gamma^\xi_s$ that add, remove or swap a single 
covariate group, with acceptance probabilities computed from this marginal likelihood
\citep{brown1998multivariate, griffin2020modelling}. Because these moves require neither dimension-matching proposals nor tuning
parameters, the sampler avoids the main practical burden of reversible-jump MCMC
\citep{green1995reversible}. Full derivations, PG identities, and explicit acceptance ratios are detailed in Web Appendix~\ref{sec:pg}.

\paragraph{MCMC algorithm}
Each iteration proceeds as follows. First, for each model component $\xi$ and species $s$, the variable inclusion indicators $\gamma^\xi_s$ are updated via Metropolis--Hastings add--delete--swap moves evaluated against the conditional marginal likelihood. Second, conditional on the updated included covariate set, the species-specific regression coefficients $\nu^\xi_s$ are drawn directly from their Gaussian full conditional distributions. Third, for multi-species community OMs, the community-level mean and variance parameters ($\alpha, \sigma^2$) are updated, with the parameters for each covariate group 
informed only by the species for which that group is currently included.
Fourth, the latent occupancy states $z_{s,m,t}$ are updated: any site--period combination with at least one detection is set to $z_{s,m,t}=1$ deterministically, while the remaining unobserved states are sampled from their respective Bernoulli full conditionals. Finally, the 
PG latent variables are drawn for the observational units contributing to each 
component under the updated occupancy states. Full algorithmic details, explicit full conditionals, and acceptance ratios are given in Web Appendix~\ref{sec:mcmc}.

\paragraph{Variable selection criterion}
Covariates are summarised using the median probability model
\citep{barbieri2004optimal}. Specifically, a candidate covariate group
$\ell$ is described as \emph{active} for species $s$ and
component $\xi$ if its posterior inclusion probability (PIP),
$\Pr(\gamma^{\xi}_{s,\ell} = 1 \mid y)$, is at least $0.5$. We use the term
\emph{active} throughout to refer specifically to covariate groups
meeting this criterion. Selecting a covariate group as active in this sense is a summary of the posterior and
does not by itself establish ecological importance, which requires interpretation of the magnitude and direction of the estimated coefficients
in light of the subject-matter knowledge.
\citet{barbieri2004optimal} showed that for normal linear models with 
orthogonal design matrices, the PIP$\geq0.5$ threshold is optimal for
prediction under squared error loss.  Although these conditions do not hold exactly for 
OMs, the rule provides a principled and widely used alternative
to selecting the single highest-posterior-probability model.

\paragraph{Implementation}
All models are fitted in \textsf{R}  using custom variable selection MCMC samplers
written in \texttt{nimble} (version 1.4.1) \citep{devalpine2017programming} and provided in the
\textsf{R} package \texttt{bvsOccupancy}.

\section{Simulation studies}
\label{sec:sim}

We assessed the performance of the proposed BVS framework on data simulated under the
SSOM, SDOM and MSOM. In all model classes, sampling effort was varied
factorially across $M \in \{200, 500\}$ sites and $J \in \{2, 5\}$ sampling
occasions per site, with the SDOM additionally varying the number of survey
periods, $T \in \{5, 10\}$. Each configuration was replicated 100 times. For the
SSOM and SDOM, we considered two baseline probability
regimes, in which the intercepts of all model components were set either high or
low; in the MSOM, baseline occupancy and detection probabilities instead varied
across species of the community, as described below. In all
scenarios, the same ten candidate covariates were generated independently and included simultaneously in every model component: five continuous, two binary
and three categorical with three or four levels (Web Table~\ref{data_sim_dist}).

For each component $\xi$ of the single-species models, between three and five 
of the ten covariates were assigned a coefficient of zero, with the null set 
differing between components so that each covariate had a non-zero effect on 
some components and none on others (Web Appendix~\ref{sec:sim_single}). For the MSOM, a community of $S=30$ species was 
simulated and nulls were instead defined at the species level: for each linear 
predictor parameter, non-zero coefficients drawn from uniform distributions 
(Web Table~\ref{tab:msom_ranges}) were assigned to a randomly chosen 20 species, 
with the remaining 10 assigned zero (Web Appendix~\ref{sec:sim_multiple}).Species were divided equally into high and low baseline occupancy groups, and
the 15 species in the high baseline detection group were formed by sampling
eight from the high occupancy group and seven from the low. Performance was evaluated on three aspects. Selection was measured by the
selection frequency, the percentage of replicates in which a covariate group was
identified as active (PIP $\geq 0.5$). Estimation
accuracy was measured by the root mean square error (RMSE) of the posterior
mean given selection. Uncertainty quantification was measured by the coverage of the $95\%$
posterior credible interval and by $\mathrm{PCI}_0$, the proportion of 95\% posterior credible intervals for non-zero effects that contain zero. For the MSOM, where every covariate has a true effect for 
some species, false positive rates were computed separately over species--covariate combinations with a zero coefficient (Web Appendix~\ref{subsec:msom_fpr}). True variable importance (tVI) was used to quantify each covariate group's
contribution to the variance of the linear predictor, expressed as a proportion
of the total; it is comparable across continuous
and categorical covariates (Web Appendix~\ref{sec:tvi}).

\subsection{Single-species, single-season static occupancy model (SSOM)}

Selection frequency scaled with tVI for both occupancy and detection, with covariates of 
higher tVI identified as active more frequently and low false positive rates for 
covariates with a true coefficient of zero (Figure~\ref{fig:SSOM_PIP}). 
Performance also improved with sampling effort.
For detection, covariates were generally selected more often under the high
baseline than under the low baseline. For occupancy, the effect of the baseline regime depended on the number of
occasions. With $J=5$, occupancy covariates were selected less often under the
high than the low baseline 
whereas with $J=2$ the high baseline gave similar or higher selection
frequencies. Because occupancy and detection baselines were varied jointly,
two effects act in opposite directions. First, the information about an
occupancy coefficient scales with $\psi(1-\psi)$; at the high-baseline intercept
($\psi \approx 0.86$) this is about half its value at the low-baseline intercept
($\psi \approx 0.44$), so the same log-odds effect produces less variation in
occupancy across sites and is harder to identify. Second, higher detection
reveals the occupancy state of more occupied sites, which matters most when
sites are visited only twice. With five occasions, occupancy states are well
resolved under both regimes and the first effect dominates; with two, the second
offsets it. The comparison between regimes therefore reflects the intercept
values used here rather than a general property. Estimation accuracy and uncertainty metrics are provided 
in Web Appendix~\ref{subsec:sim_SSOM}.

\begin{figure}[!htbp]
\centering
\includegraphics[width=\textwidth]{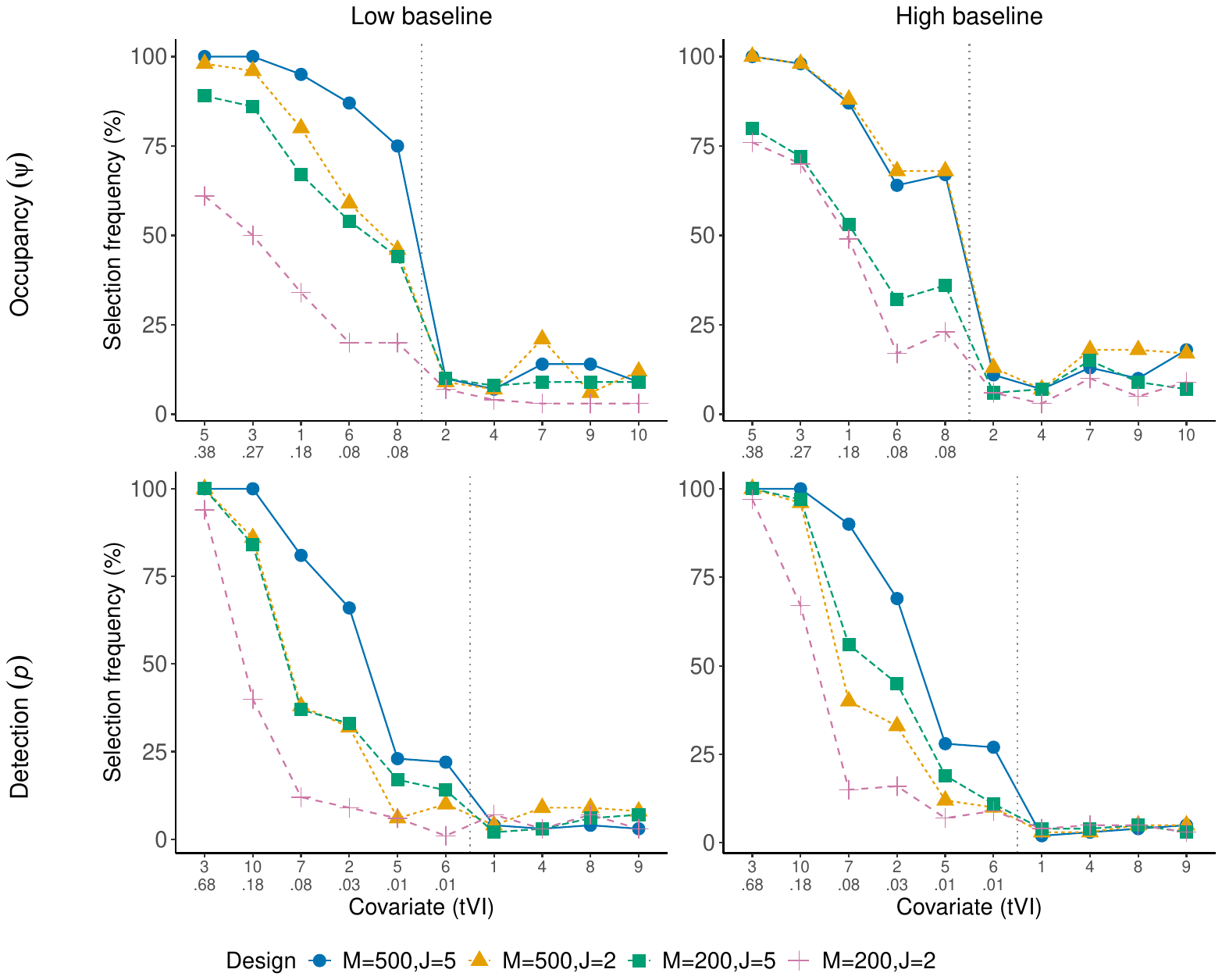}
\caption{Selection frequency for the occupancy ($\psi$, top row) and detection 
($p$, bottom row) components of the single-species single-season occupancy model, 
defined as the percentage of the 100 simulation replicates in which a covariate 
was identified as active (posterior inclusion probability $\geq 0.5$). Columns 
correspond to low (left) and high (right) baseline probability regimes for both occupancy and detectability. Colour, 
plotting symbol and line type distinguish sample size configurations, with $M$ 
sites and $J$ sampling occasions per site. Covariates are labelled by number, 
with true variable importance (tVI) shown beneath where non-zero, and are ordered 
by decreasing tVI; because tVI is component-specific, the ordering differs between 
rows. The dotted vertical rule separates covariates with non-zero effects from 
null covariates, for which the selection frequency estimates the false positive 
rate.}
\label{fig:SSOM_PIP}
\end{figure}

\subsection{Single-species multiple-season dynamic occupancy model (SDOM)}

Results under the SDOM were broadly consistent with those of the SSOM
(Figure~\ref{fig:SDOM_PIP} and Web Figure~\ref{fig:SDOM_PIP_low}): selection
frequency generally increased with tVI, and covariates of lower tVI were
recovered reliably only at higher values of $M$, $J$ and $T$. False positive
rates remained below $20\%$ for initial occupancy and $10\%$ for detection, but
were higher for the transition parameters, reaching $27\%$ for persistence and
$36\%$ for colonisation in some designs. The transition parameters $(\phi, \zeta)$ were additionally sensitive to baseline probability regimes through the number of site--periods available to inform each. Under high baseline regimes, $\zeta$ had fewer site--periods and was more design-dependent than $\phi$; under low baseline regimes, these roles reversed, with $\phi$ becoming the more design-dependent component. Under high baseline regimes, additional survey periods improved recovery of 
$\phi$, consistent with occupied site--periods accumulating over a longer study. Under low baseline regimes, the number of occasions per site determined whether
additional periods were needed: at $M = 200$, the $\phi$ covariate of highest
tVI was selected in 100\% of replicates at $J = 5$ for both values of $T$,
whereas at $J = 2$ selection rose from 31\% at $T = 5$ to 92\% at $T = 10$ (Web
Figure~\ref{fig:SDOM_PIP_low}). This reflects the underlying information structure of the dynamic model rather than a limitation of the BVS procedure.

\begin{figure}[!htbp]
\centering
\includegraphics[width=0.92\textwidth]{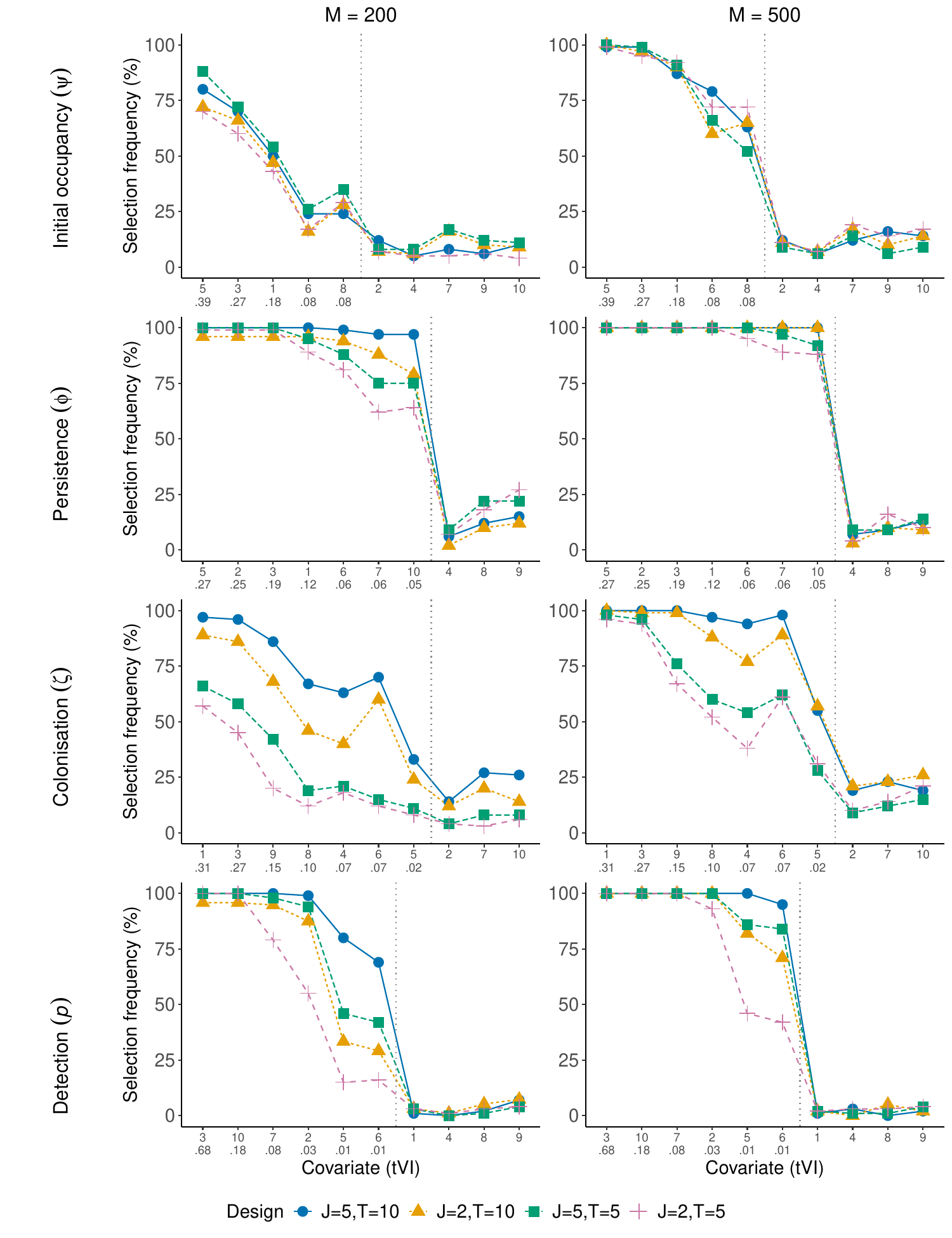}
\caption{Selection frequency for the initial occupancy ($\psi$), persistence 
($\phi$), colonisation ($\zeta$) and detection ($p$) components of the 
single-species dynamic occupancy model under the high baseline probability 
regime. Rows correspond to model components and columns to the number of sites, 
$M = 200$ (left) and $M = 500$ (right); colour, plotting symbol and line type 
distinguish the number of sampling occasions per site ($J$) and survey periods 
($T$). All panels share a common vertical scale. Definitions and labelling 
conventions are as in Figure~\ref{fig:SSOM_PIP}.}
\label{fig:SDOM_PIP}
\end{figure}

\subsection{Multi-species single season static occupancy model (MSOM)}

Results in the MSOM were consistent with the single-species models, with
selection frequency generally increasing with tVI and with sampling effort
(Figure~\ref{fig:MSOM_psi}). Because non-zero coefficients were assigned to
species-specific subsets, every covariate has a true effect for some species and
there is no null region of the kind separated by the vertical rule in
Figures~\ref{fig:SSOM_PIP} and~\ref{fig:SDOM_PIP}. Selection frequencies are
therefore reported for species with a true effect. Because tVI is summarised across species by the median, a covariate affecting fewer than half the species shown has a tVI of zero even
though it has a true effect for the others, so the selection gradient is not
strictly monotonic in tVI.

For detection, covariates were selected
more often for species with low baseline detection, for nine of the ten
covariates in most designs, including several for which these species had
smaller tVI. For occupancy, the ordering depended on sampling effort: in the
smaller designs covariates were selected more often for species with low
baseline occupancy, whereas at $M=500$, $J=5$ the continuous covariates were
selected more often for species with high baseline occupancy. The detection
result is consistent with the steeper logistic slope at intermediate
probabilities discussed for the SSOM; as there, these orderings reflect the
baseline ranges used here rather than a general property.

For species with no effect on a given covariate, false positive rates did not
exceed $11.6\%$ for occupancy or $7.2\%$ for detection in any design (Web
Appendix~\ref{subsec:msom_fpr}). Borrowing strength across species therefore 
comes at little cost in specificity for the 
species that depart from the community pattern. Community-level means were also recovered with low RMSE across designs (Web Figure~\ref{fig:comm_mean_rmse}).

\begin{figure}[!htbp]
\centering
\includegraphics[width=\textwidth]{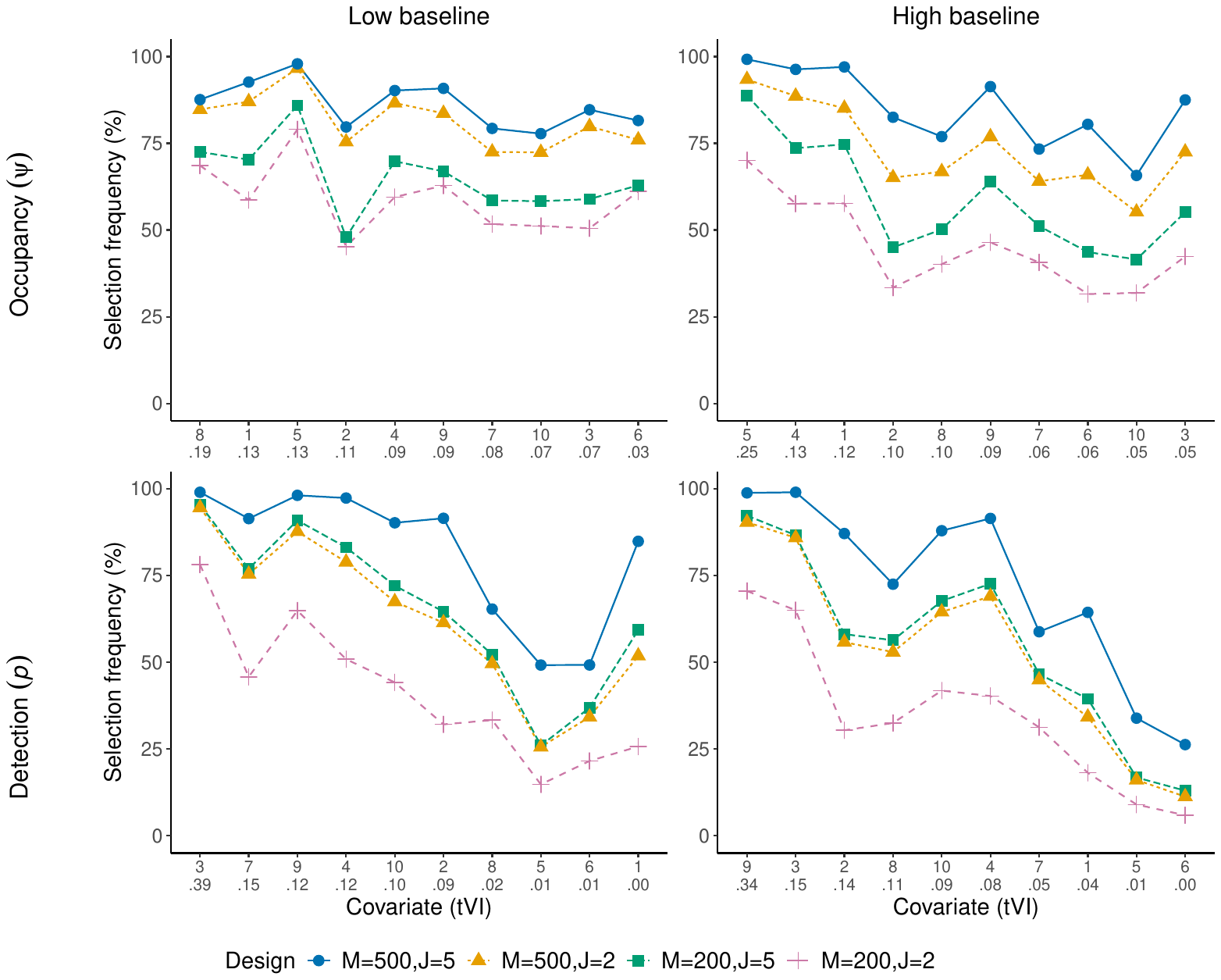}
\caption{Selection frequency for the occupancy ($\psi$, top row) and detection 
($p$, bottom row) components of the multi-species single-season occupancy model, defined as the percentage of species--replicate combinations in which a covariate was identified as active (posterior inclusion probability 
$\geq$ 0.5), restricted to species for which that covariate has a non-zero effect. Columns 
correspond to low (left) and high (right) baseline probability regimes. Colour, 
plotting symbol and line type distinguish sample size configurations, with $M$ 
sites and $J$ sampling occasions per site. Covariates are labelled by number, with true variable importance (tVI) shown 
beneath, and are ordered by decreasing tVI within each panel. Because coefficients 
were assigned independently to different species subsets, tVI is specific to the 
group of species shown, and both the values and the ordering therefore differ 
between panels columns; positions on the horizontal axis are not comparable across panels.}
\label{fig:MSOM_psi}
\end{figure}

\section{Case studies}
\label{sec:cs}

\subsection{Single-species single-season static occupancy model (SSOM) -- Northern
spotted owls}
In our first case study, we reanalyze a dataset on northern spotted owls
(\textit{Strix occidentalis caurina}) in the Pacific Northwest of the United 
States \citep{bailey2009modeling} using the SSOM with proposed BVS approach, and compare the results 
with the AIC-based model selection reported for the same data by 
\citet{gerber2009occupancy}. Surveys were conducted at 159 sites, 
each approximately the size of a spotted owl territory, using vocal imitation or 
playback of spotted owl calls; each site received up to six sampling occasions, conducted 
during the day or at night, giving an unbalanced design. Two site-level 
covariates, barred owl presence (whether barred owls were detected at the 
site during the season) and the proportion of edge habitat, were 
considered for both occupancy and detection, and a survey-level indicator of 
night versus day surveys was considered for detection only.

BVS agreed with the AIC analysis of \citet{gerber2009occupancy} on occupancy and 
on the dominant effect on detection, but selected a richer detection structure. 
Neither barred owl presence nor edge habitat was identified as active for 
spotted owl occupancy ($\text{PIP} = 0.348$ and $0.223$), consistent with the 
top-ranked AIC model, in which occupancy was constant. For detection, barred owl 
presence had a strong negative effect ($\text{PIP} = 1.000$; posterior mean 
$= -1.168$, 95\% PCI: $-1.578, -0.751$), as in all supported AIC models. BVS 
additionally identified reduced detection during night surveys 
($\text{PIP} = 0.962$; posterior mean $= -0.483$, 95\% PCI: $-0.863, -0.115$), 
and weak evidence of a positive effect of edge habitat ($\text{PIP} = 0.649$; 
posterior mean $= 0.097$, 95\% PCI: $-0.099, 0.299$). Neither combination was 
among the six candidate models compared by \citet{gerber2009occupancy}, in which 
day/night survey timing was considered only as an alternative to barred owl 
presence and edge habitat was not considered for detection. Exhaustive comparison 
of all $2^{2} \times 2^{3} = 32$ candidate models would have likely identified these 
structures, but requires 32 separate fits; BVS only requires a single fit, which 
completed in 13 seconds, and returns inclusion probabilities for every covariate. 
Full posterior summaries are provided in Web Appendix~\ref{subsec:case_SSOM}.

\subsection{Single-species, multiple-season  dynamic occupancy model (SDOM) -- Eurasian skylark}

In our second case study, we consider annual detection/non-detection data on the Eurasian skylark 
(\textit{Alauda arvensis}) in Switzerland from 2000 to 2013, previously 
analysed by \cite{briscoe2021can}. The data were collected within the Swiss Common Breeding Bird Monitoring program \citep{strebel2025data}, which 
annually covers 267 sampling sites (1-km$^2$ cells), each sampled two or three 
times per season. For SDOM fitting, records were simplified from counts to detection/non-detection data, 
and cleaned to exclude observations without a recorded survey date and those prior 
to the species' breeding period.

\cite{briscoe2021can} considered 14 covariates for initial occupancy, persistence 
and colonisation probabilities, together with their quadratic terms. Covariates comprised
six dynamic variables and eight static land cover variables. Detection probability was 
modelled as a function of survey date, its quadratic term, elevation, and their 
interactions. They conducted model selection via AIC in two stages, first ranking 
single-variable models to reduce the candidate pool 
to reduce the candidate pool to four covariates, then comparing all combinations of these across components (see Web Appendix~\ref{subsubsec:case_SDOM_pre} for details). This 
requires fitting and comparing many candidate models, and, more importantly, 
commits to the reduced subset before the joint selection begins, so that 
covariates ranking poorly in isolation cannot enter the final model, an approach that can reduce model performance \citep{kelleher_comparing_ecography}.

Here we fit an SDOM to the same data and covariate set using the proposed BVS algorithm, operating 
directly on the full candidate set in a single model fit. As a 
direct comparison, we also refit the model selected by 
\cite{briscoe2021can} within our Bayesian framework, using the same prior 
distributions as for the BVS model; we refer to this as the pre-selected model. Like \cite{briscoe2021can}, we use the first ten 
years for training and the remaining four (2010--2013) for evaluation, and assess predictive performance in each hold-out year by the area under the
receiver operating characteristic curve (AUC; 0.5 = no discrimination,
1 = perfect), computed from the predicted probability of at least one detection
at a site given survey effort and evaluated at each posterior draw (Web
Appendix~\ref{subsubsec:auc_calc}). 

Our BVS framework identified a sparse set of ten active covariates 
(Table~\ref{Skylark quadratic}). Land cover dominated the selected set. For 
$\psi$, three land cover covariates were active, all with 
negative linear effects: forest (except brush forest), selected with certainty 
(PIP $= 1.000$), unproductive areas (PIP $= 0.773$), and orchard, vineyard and 
horticulture areas (PIP $= 0.568$). The quadratic term for the last of these was also marginally active
(PIP $= 0.508$), but with both PIPs close to $0.5$ and credible intervals
spanning zero, the shape of this relationship is weakly determined. For persistence ($\phi$), orchard, vineyard and horticulture areas 
(PIP $= 0.843$) and unproductive areas (PIP $= 0.878$) were active with negative 
linear effects, and a negative quadratic effect of woodland cover was active 
(PIP $= 0.816$) with no corresponding linear term. Because woodland cover is 
standardised, this indicates that persistence is highest at average woodland 
cover and declines, at an accelerating rate, for sites with either unusually low 
or unusually high woodland cover. Colonisation ($\zeta$) was driven 
solely by forest cover (PIP $= 0.994$), again with a negative effect. The selection  of 
forest and woods$^2$ as active is broadly consistent with the selection of these 
land cover types by \cite{briscoe2021can}, although BVS attributes them to 
different components of the process and, in the case of woodland, only through a 
quadratic term. For detection ($p$), survey date was active with near certainty 
(PIP $= 0.987$) and had a positive effect, and elevation was also active 
(PIP $= 0.725$) with a negative effect; neither the quadratic date term nor the 
date--elevation interactions retained by \cite{briscoe2021can} were supported. 

\begin{table}[!ht]
\centering
\caption{Bayesian variable selection results for the Eurasian skylark using a single species, multiple-season dynamic occupancy model based on data from 2000--2009. Only active covariates 
(posterior inclusion probability (PIP) $\geq 0.5$) are shown; covariates marked 
$^2$ denote quadratic effects.}
\vspace{0.25cm}
\label{Skylark quadratic}
\begin{tabular}{@{}llccc@{}}
\toprule
Component & Predictor & PIP & Mean & 95\% PCI \\
\midrule
$\psi$ 
  & Orchard, vineyard and horticulture areas   & 0.568 & $-0.598$ & $(-1.352,\ 0.152)$ \\
  & Forest (except brush forest)               & 1.000 & $-1.055$ & $(-1.450,-0.675)$ \\
  & Unproductive areas                         & 0.773 & $-0.717$ & $(-1.285,\ 0.001)$ \\
  & Orchard, vineyard and horticulture areas$^2$ & 0.508 & $-0.371$ & $(-1.226,\ 0.056)$ \\
\addlinespace
$\phi$ 
  & Orchard, vineyard and horticulture areas   & 0.843 & $-0.925$ & $(-1.598,-0.197)$ \\
  & Unproductive areas                         & 0.878 & $-0.670$ & $(-1.131,-0.165)$ \\
  & Woods$^2$                                  & 0.816 & $-0.399$ & $(-0.685,-0.117)$ \\
\addlinespace
$\zeta$ 
  & Forest (except brush forest)               & 0.994 & $-0.699$ & $(-1.055,-0.349)$ \\
\addlinespace
$p$ 
  & Date                                       & 0.987 & $0.464$  & $(0.186,\ 0.756)$ \\
  & Elevation                                  & 0.725 & $-0.258$ & $(-0.511,-0.013)$ \\
\bottomrule
\end{tabular}
\end{table}

Out-of-sample discriminative ability was higher for the BVS model, with
predictions averaged over the posterior distribution on models, than for the
pre-selected model in every year of the hold-out period
(Web Table~\ref{AUC_skylarks}). Posterior mean AUC for BVS ranged from $0.771$ to $0.807$, 
against $0.723$ to $0.746$ for the pre-selected model, with the lowest value for 
both models in 2010. Treating the two posteriors as independent, the 95\% 
credible interval for the difference excluded zero in every year, and the 
posterior probability that the BVS model attained the higher AUC was at least 
$0.98$ in every year, rising to $0.99$ in 2013.
The BVS credible 
intervals for the AUC are roughly two to three times wider than those of the 
pre-selected model, which reflects the propagation of uncertainty about which 
covariates are active, uncertainty that the pre-selected model does not account for. The model selected by BVS was also considerably sparser, 
with 14 parameters (ten active covariates and four intercepts) against 25 in the 
pre-selected model. Together, these results 
illustrate the cost of restricting the candidate covariate set before 
selection. The BVS analysis completed in just 328 seconds.

\subsection{Multi-species, single season static occupancy model (MSOM) -- Tropical Mammals}

To demonstrate the scalability of our framework, we apply the BVS algorithm to 
a multi-species camera-trap dataset comprising detection/non-detection records 
for 27 medium to large-bodied mammal species ($>1$~kg) in Malaysian Borneo 
\citep{deere2018high}. Data were collected across 119 sampling units spanning a 
gradient of anthropogenic disturbance, including managed forest in an advanced stage of recovery, 
heavily-degraded forest, forest fragments embedded within an agricultural matrix and oil palm plantations. To accommodate varying survey effort caused by 
equipment theft and malfunction, deployment periods were binned into seven-day 
replicates, resulting in an unbalanced design with a total of 4,666 camera-trap 
nights. We consider 26 site-level 
covariates capturing topography, habitat structure, anthropogenic pressure, land use and sampling artefacts, including deployment feature and survey effort, 
to model both the latent occupancy and conditional detection processes 
simultaneously. Because the same 26 covariates are mapped to both sub-models, 
this yields a candidate model space of $2^{26} \times 2^{26} = 2^{52}$ possible 
models per species, which is entirely intractable by exhaustive manual comparison.

\begin{table}[!htbp]
\centering
\footnotesize
\setlength{\tabcolsep}{7pt}
\caption{Multi-species single season static occupancy model (MSOM) variable
selection results for the tropical mammal community. Only active covariates
(posterior inclusion probability, $\text{PIP} \geq 0.5$) are displayed, with
posterior means and 95\% posterior credible intervals (PCI). Coefficients for
categorical covariates are contrasts relative to a reference level: forest
fragment for land use and clearing for deployment feature. The Factor level
column applies only to categorical covariates and is shown as --- for continuous covariates.}
\label{MSOM_Tmammals}
\vspace{0.25cm}
\begin{tabular}{l>{\raggedright\arraybackslash}p{3.0cm}>{\raggedright\arraybackslash}p{3cm}cccc}
\toprule
Component & Predictor & Species & PIP & Factor Level & Mean & 95\% PCI \\
\midrule
$\psi$ & Elevation & Red Muntjac & 0.553 & --- & 0.755 & (-0.141,1.868) \\
\addlinespace
       & Slope & Greater Mousedeer & 0.585 & --- & -0.736 & (-1.938,0.143) \\
\addlinespace
       & Aboveground biomass (Satellite-derived) & Bearded Pig        & 0.879 & --- & 1.156 & (0.256,2.021) \\
       &                                         & Orangutan          & 0.569 & --- & 0.973 & (-0.025,2.641) \\
       &                                         & Pig-tailed Macaque & 0.903 & --- & 1.185 & (0.301,2.012) \\
\midrule
$p$ & Land use & Leopard Cat & 0.512 & Heavily-degraded & -0.183 & (-1.405,0.956) \\
    &          &             &       & Managed forest   &  0.281 & (-0.887,1.524) \\
    &          &             &       & Oil palm         &  1.041 & (-0.343,2.607) \\
\addlinespace
    & Slope & Bearded Pig & 0.522 & --- & -0.327 & (-0.693,-0.036) \\
    &       & Sun Bear    & 0.604 & --- & -0.550 & (-1.207,0.090) \\
\addlinespace
    & Aboveground biomass (Satellite-derived) & Common Porcupine & 0.549 & --- & 0.544 & (-0.080,1.330) \\
\addlinespace
    & Vegetation greenness & Sun Bear & 0.837 & --- & -1.075 & (-2.030,-0.068) \\
\addlinespace
    & Edge effect & Common Porcupine & 0.689 & --- & -0.589 & (-1.148,-0.034) \\
    &             & Lesser Mousedeer & 0.914 & --- &  1.172 & (0.192,2.411) \\
\addlinespace
    & Distance to the nearest road & Lesser Mousedeer & 0.640 & --- & -0.757 & (-2.152,0.249) \\
\addlinespace
    & Human population density & Yellow Muntjac & 0.805 & --- & -1.468 & (-3.117,-0.168) \\
\addlinespace
    & Accessibility (travel time)$^c$ & Common Porcupine & 0.777 & --- & 0.748 & (-0.008,1.387) \\
\addlinespace
    & Human population pressure ($\delta = 2$)$^b$  & Pig-tailed Macaque & 0.579 & --- &  0.479 & (-0.135,0.976) \\
\addlinespace
    & Human population pressure ($\delta = 5$)$^b$  & Lesser Mousedeer & 0.548 & --- &  0.585 & (-0.198,1.432) \\
    &                                              & Red Muntjac      & 0.536 & --- & -0.469 & (-1.058,0.005) \\
\addlinespace
    & Human population pressure ($\delta = 25$)$^b$ & Bearded Pig & 0.734 & --- & 0.716 & (-0.223,1.584) \\
\addlinespace
    & Deployment feature & Bearded Pig       & 0.976 & --- & ---$^a$ & --- \\
    &                    & Greater Mousedeer & 0.888 & --- & ---$^a$ & --- \\
    &                    & Sambar Deer       & 0.791 & --- & ---$^a$ & --- \\
    &                    & Sun Bear          & 0.644 & --- & ---$^a$ & --- \\
    &                    & Lesser Mousedeer  & 0.619 & --- & ---$^a$ & --- \\
    &                    & Common Porcupine  & 0.547 & --- & ---$^a$ & --- \\
\bottomrule
\addlinespace
\multicolumn{7}{@{}p{\linewidth}}{\scriptsize \textbf{Notes:}} \\
\multicolumn{7}{@{}p{\linewidth}}{\scriptsize $^a$ Estimated detection coefficients for each factor level are displayed in Figure~\ref{fig:MSOM_TMp_DF}, with full posterior summaries in Web Table~\ref{tbl:MSOM_p_case_study}.} \\
\multicolumn{7}{@{}p{\linewidth}}{\scriptsize $^b$ The $\delta$ value dictates distance decay, with smaller values indicating more localised pressure.} \\
\multicolumn{7}{@{}p{\linewidth}}{\scriptsize $^c$ Travel time cost surface; higher values indicate less accessible sites.} \\
\end{tabular}
\end{table}

\begin{figure}[!htbp]
\centering
\includegraphics[width=0.75\linewidth]{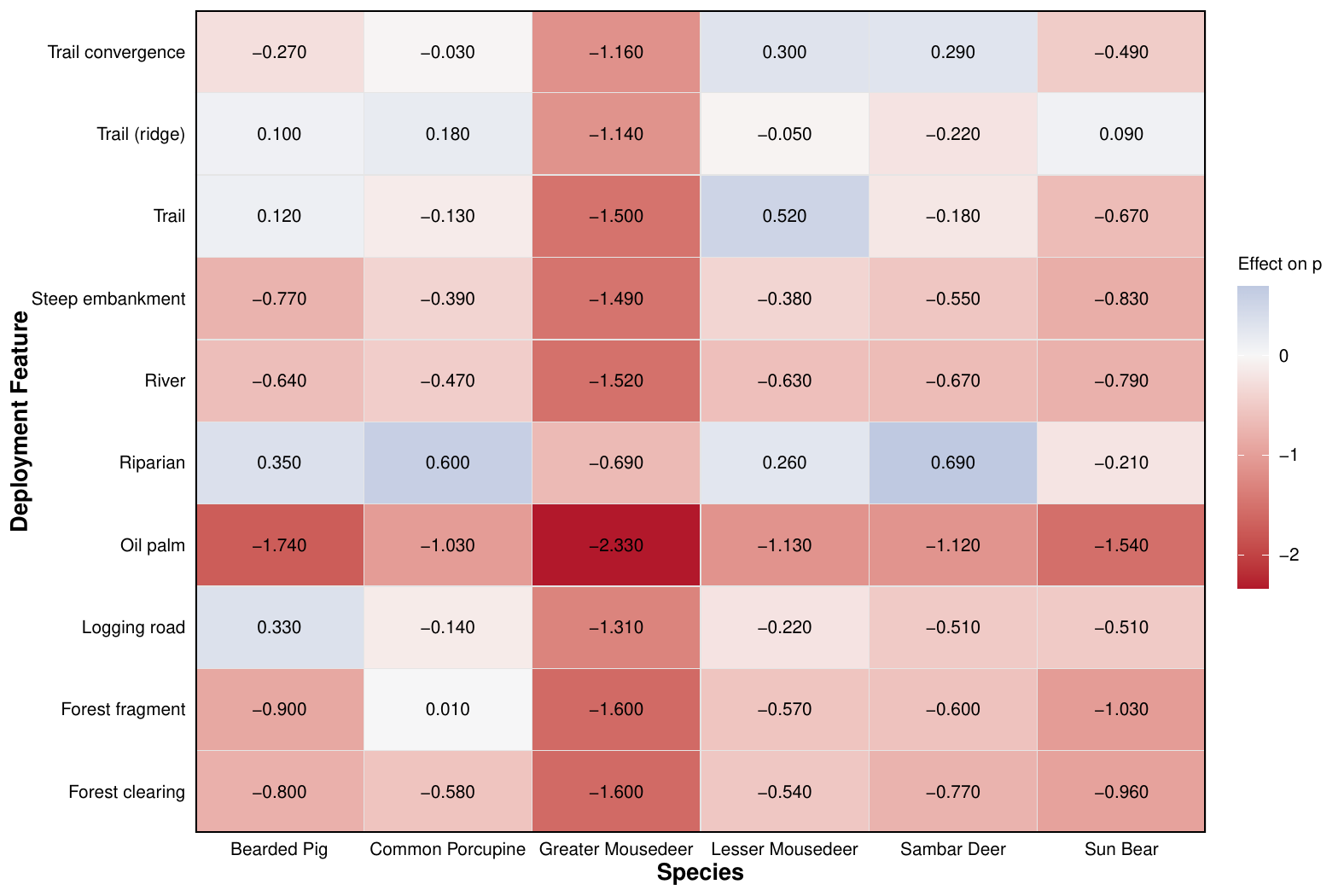}
\caption{ Multi-species single season static occupancy model Bayesian variable selection results for the detection
probability ($p$) across levels of the categorical predictor deployment
feature. Tiles display the posterior means of the estimated fixed effects for
the five species where this covariate achieved a posterior inclusion
probability ($\text{PIP} \geq 0.5$).}
\label{fig:MSOM_TMp_DF}
\end{figure}

The BVS framework selected a sparse subset of active covariates from the
candidate pool (Table~\ref{MSOM_Tmammals}, Web Table~\ref{tbl:MSOM_p_case_study}, Figure~\ref{fig:MSOM_TMp_DF}). For $\psi$, satellite-derived aboveground biomass
was the most frequently selected covariate, entering positively for three
species, the Bearded Pig, the Pig-tailed Macaque
and the Orangutan. Topographic variables structured
occupancy for two further species, with elevation entering positively for the Red Muntjac and steeper slopes reducing occupancy for the Greater Mousedeer.

More covariates were selected for $p$ than for $\psi$, and across a wider set of
species. Deployment feature was the most frequently selected (6 species), with
detectability lowest for all in oil palm, and highest along logging roads
and in riparian corridors for the Bearded Pig, in riparian corridors for the
Sambar Deer and Common Porcupine, and along trails for the Lesser Mousedeer
(Figure~\ref{fig:MSOM_TMp_DF}). Human
population density reduced detection for the Yellow Muntjac, vegetation greenness reduced it for the Sun Bear, and steeper slopes reduced it for the Sun Bear and the Bearded Pig. Detection of
the Common Porcupine increased in less accessible
sites, and with aboveground biomass. Human population pressure was active at all three
scales ($\delta$=2, 5, 25, with smaller values indicating more local pressures): positively for the Pig-tailed Macaque at $\delta=2$, for the Lesser Mousedeer and Red Muntjac at $\delta=5$
and for the Bearded Pig at $\delta=25$. The other detection
covariates were each selected for one or two species (Table~\ref{MSOM_Tmammals}).
Edge effects, for example, increased detection for the Lesser Mousedeer but decreased it for the Common Porcupine.

\section{Discussion}
\label{sec:discuss}

We have developed a general, automated and scalable BVS framework for occupancy 
models. By exploiting P\'olya--Gamma data augmentation to obtain closed-form conditional marginal likelihoods, the full candidate set can be explored without pre-screening, reversible-jump
MCMC or proposal tuning. The framework covers SSOM, SDOM, and MSOM within a unified computational 
architecture. 

Across all three model classes, selection frequency generally increased with
true variable importance, coefficients were well estimated conditional on
selection, and false positive rates were low except for persistence and
colonisation in the SDOM. Two results are worth highlighting for applied modellers. First, selection
performance depended on sampling effort, and which dimension of effort mattered
depended on the component: in dynamic models, persistence and colonisation were
also sensitive to the baseline regime, through the number of site--periods
informing each. Second, how easily a covariate effect is identified depends on
the baseline probability as well as on the size of the effect on the log-odds
scale, since a given log-odds effect changes the probability less near 0 or 1.
Both results reflect the information in the data rather than the selection
procedure, and are relevant when designing surveys intended to identify drivers
of a particular component.

The case studies illustrate complementary uses. For the northern spotted owl, BVS
agreed with the AIC-based analysis of \citet{gerber2009occupancy} on the dominant
effects, but also selected a day/night effect on detection that the original
candidate set had not tested in combination with barred owl presence. For the
Eurasian skylark, operating on the full covariate set improved out-of-sample
discrimination in every hold-out year relative to the model selected by AIC from
the pre-screened covariate set of \citet{briscoe2021can}, while also selecting a considerably sparser
model (Web Table~\ref{AUC_skylarks}). For the tropical mammal community, the approach selected a sparse subset
of covariates from a space of $2^{52}$ candidate models per species. Total run
times on a 2024 MacBook Pro (Apple M4 Max, 48 GB RAM) were 13 seconds for the
SSOM, 328 seconds for the SDOM and 3.9 hours for the MSOM (0.27, 3.28 and 11.98
ms per iteration per chain). The longer MSOM run reflects the chain length used
to assess convergence of the community-level variance parameters
(Web Appendix~\ref{sec:msom_convergence}). MCMC settings are reported in Web
Appendix~\ref{subsec:case_MCMC}.

Notably, reporting the median probability model summarises the posterior over
models by a single selected set, and in doing so discards some of the
uncertainty that BVS quantifies. Covariates with posterior inclusion
probabilities of $0.51$ and $0.95$ are both reported as active despite very
different evidential support, while those just below the threshold are omitted
entirely. This is a property of the threshold rather than of the approach: the
full posterior over $\gamma$ is available, and inclusion probabilities should be
read as a continuous measure of support rather than a binary verdict
\citep{griffin2025expressing}. Inference also depends on the prior on model
size, set here through the prior expected number of active covariate groups,
and selection operates on whole groups, so it does not identify which levels of
a categorical covariate drive an effect.

The framework can be extended in a number of ways. The multi-species formulation currently models species independently given their covariate coefficients; accommodating 
residual inter-species correlations \citep{warton2015so} remains an important direction. The community-level variance of a covariate group is informed only by the
species for which that group is currently included. In the tropical mammal
analysis this set was small ($2$--$6$ species) for the categorical covariates,
leaving their variances weakly identified and slow to mix even with extended
runs (Web Appendix~\ref{sec:msom_convergence}); species-level inclusion probabilities were stable for well-supported effects
across chains and priors, with changes confined to pairs close to the median probability threshold. The models also assume covariate effects that are
constant across space and time and do not account for spatial correlation in
occupancy across sites; both are worthwhile extensions, the latter building
naturally on existing spatial occupancy implementations
\citep{doser2022spoccupancy}.

The framework does not impose the principle of hierarchy. The inclusion indicators have an exchangeable prior and the sampler updates them one column at a time, so a model can include an interaction or higher-order term without its main effects. Prior structures that make inclusion of a term depend on its lower-order terms could be incorporated, with corresponding changes to the proposal and acceptance probabilities. Finally, while the framework remains statistically 
valid under collinearity, posterior inclusion probabilities should be interpreted 
with care in such settings: distributed support across correlated covariates 
reflects genuine structural uncertainty rather than a failure of the selection 
mechanism, and its impact diminishes asymptotically as sample size grows 
\citep{griffin2025expressing}. Where high collinearity persists, correlated covariates can be placed in a common group, which the group structure of the prior accommodates directly; empirical 
correlation profiles for each case study are provided in Web Appendix~\ref{sec:case_studies}.

The approach offers a principled and computationally practical route to BVS in OMs, one that scales to the covariate sets
now routinely available from remote sensing and spatial data infrastructures.
It is implemented, together with the multi-species, multiple-season dynamic model, in
the \textsf{R} package \texttt{bvsOccupancy}, which we hope will make it a practical option for applied modellers.

\section*{Acknowledgments}
We thank Marc K\'ery for reading the manuscript and for his helpful feedback,
and Nat Briscoe for providing details of the original skylark analysis. FRK was
supported by grant no.~215689 from the Swiss National Science Foundation. GGA
was supported by a Ram\'on y Cajal grant funded by MCIN/AEI/10.13039/501100011033
and ``ESF Investing in your future'' (RYC2020-028826-I), and by the Spanish
National Research Council (CSIC; project 20223AT013). The authors used a large
language model (Claude, Anthropic) during the preparation of this manuscript for editing 
and improving the clarity of the text. All scientific content, 
analyses, and conclusions are the sole responsibility of the authors.

\section*{Data Availability}
The northern spotted owl data (\texttt{NSO\_SSoccupancy.inp}) are distributed
with the Program MARK book materials \citep{gerber2009occupancy}. The Eurasian
skylark data are from the Swiss common breeding bird monitoring program
\citep{strebel2025data}, with environmental covariates from GEOSTAT, CHELSA and
MODIS (MOD13A3) as processed by \citet{briscoe2021can}. The tropical mammal data were collected under the NERC Human Modified Tropical
Forests programme (NE/K016407/1) and are partially archived at
\url{https://zenodo.org/records/4010757}; covariates were derived from SRTM
topography, Global Forest Change data, forest biomass \citep{asner2018mapped},
airborne LiDAR (\url{https://zenodo.org/records/4020697}) and anthropogenic
pressure surfaces \citep{frakes2015national, platts2012spatial}. Full occurrence and covariate
data are available on request (contact: \texttt{n.j.deere@kent.ac.uk}). Code to reproduce the simulation studies and case study analyses are archived on Zenodo  \citep{ketwaroo_2026_25372117}. The methods are implemented for general use in the \textsf{R}
package \texttt{bvsOccupancy}
(\url{https://github.com/Fabian-Ketwaroo/bvsOccupancy}).

\section*{Supplementary Materials}
Web Appendices, Tables and Figures referenced in
Sections~\ref{sec:method}--\ref{sec:discuss} are available with this paper at
the Biometrics website on Oxford Academic. These include full prior
specifications, derivations of the P\'olya--Gamma augmented posteriors and MCMC
updates, simulation settings and additional results, and covariate details,
MCMC settings and predictive comparisons for the case studies. Complete
simulation results are provided in \texttt{simulation\_results.csv}, with a
data dictionary. 

\bibliographystyle{plainnat}
\bibliography{references}

@article{griffin2020modelling,
  title={Modelling environmental {DNA} data; {B}ayesian variable selection accounting for false positive and false negative errors},
  author={Griffin, Jim E and Matechou, Eleni and Buxton, Andrew S and Bormpoudakis, Dimitrios and Griffiths, Richard A},
  journal={Journal of the Royal Statistical Society Series C: Applied Statistics},
  volume={69},
  number={2},
  pages={377--392},
  year={2020},
  publisher={Oxford University Press}
}

@article{devalpine2017programming,
  author  = {{de Valpine}, Perry and Turek, Daniel and Paciorek, Christopher J.
             and Anderson-Bergman, Clifford and {Temple Lang}, Duncan and Bodik, Rastislav},
  title   = {Programming with models: writing statistical algorithms for general
             model structures with {NIMBLE}},
  journal = {Journal of Computational and Graphical Statistics},
  volume  = {26},
  number  = {2},
  pages   = {403--413},
  year    = {2017},
  doi     = {10.1080/10618600.2016.1172487},
}

@article{kery2011,
  author    = {K{\'e}ry, Marc},
  title     = {Towards the modelling of true species distributions},
  journal   = {Journal of Biogeography},
  volume    = {38},
  number    = {4},
  pages     = {617--618},
  year      = {2011},
  publisher = {Wiley}
}

@article{lahozmonfort2014,
  author    = {Lahoz-Monfort, Jos{\'e} J. and Guillera-Arroita, Gurutzeta 
               and Wintle, Brendan A.},
  title     = {Imperfect detection impacts the performance of species 
               distribution models},
  journal   = {Global Ecology and Biogeography},
  volume    = {23},
  number    = {4},
  pages     = {504--515},
  year      = {2014},
  publisher = {Wiley}
}

@article{polson2013bayesian,
  title={Bayesian inference for logistic models using {P}{\'o}lya--{G}amma latent variables},
  author={Polson, Nicholas G and Scott, James G and Windle, Jesse},
  journal={Journal of the American {S}tatistical {A}ssociation},
  volume={108},
  number={504},
  pages={1339--1349},
  year={2013},
  publisher={Taylor \& Francis}
}

@article{brown1998multivariate,
  title={Multivariate {B}ayesian variable selection and prediction},
  author={Brown, Philip J and Vannucci, Marina and Fearn, Tom},
  journal={Journal of the Royal Statistical Society: Series B (Statistical Methodology)},
  volume={60},
  number={3},
  pages={627--641},
  year={1998},
  publisher={Wiley Online Library}
}

@article{mackenzie2003estimating,
  title={Estimating site occupancy, colonization, and local extinction when a species is detected imperfectly},
  author={MacKenzie, Darryl I and Nichols, James D and Hines, James E and Knutson, Melinda G and Franklin, Alan B},
  journal={Ecology},
  volume={84},
  number={8},
  pages={2200--2207},
  year={2003},
  publisher={Wiley Online Library}
}

@article{ley2009effect,
  title={On the effect of prior assumptions in {B}ayesian model averaging with applications to growth regression},
  author={Ley, Eduardo and Steel, Mark FJ},
  journal={Journal of {A}pplied {E}conometrics},
  volume={24},
  number={4},
  pages={651--674},
  year={2009},
  publisher={Wiley Online Library}
}

@article{briscoe2021can,
  title={Can dynamic occupancy models improve predictions of species' range dynamics? {A} test using {S}wiss birds},
  author={Briscoe, Natalie J and Zurell, Damaris and Elith, Jane and K{\"o}nig, Christian and Fandos, Guillermo and Malchow, Anne-Kathleen and others},
  journal={Global Change Biology},
  volume={27},
  number={18},
  pages={4269--4282},
  year={2021},
  publisher={Wiley Online Library}
}

@article{guillera2017modelling,
  title={Modelling of species distributions, range dynamics and communities under imperfect detection: advances, challenges and opportunities},
  author={Guillera-Arroita, Gurutzeta},
  journal={Ecography},
  volume={40},
  number={2},
  pages={281--295},
  year={2017},
  publisher={Wiley Online Library}
}

@article{thuiller_ecological_2024,
    title = {Ecological niche modelling},
    volume = {34},
    issn = {0960-9822},
    doi = {10.1016/j.cub.2024.02.018},
    number = {6},
    urldate = {2025-12-17},
    journal = {Current Biology},
    author = {Thuiller, Wilfried},
    month = mar,
    year = {2024},
    pages = {R225--R229},
}

@article{dormann2018model,
  title={Model averaging in ecology: A review of {B}ayesian, information-theoretic, and tactical approaches for predictive inference},
  author={Dormann, Carsten F and Calabrese, Justin M and Guillera-Arroita, Gurutzeta and Matechou, Eleni and Bahn, Volker and Barto{\'n}, Kamil and Beale, Colin M and Ciuti, Simone and Elith, Jane and Gerstner, Katharina and others},
  journal={Ecological monographs},
  volume={88},
  number={4},
  pages={485--504},
  year={2018},
  publisher={Wiley Online Library}
}

@article{dorazio2005estimating,
  title={Estimating size and composition of biological communities by modeling the occurrence of species},
  author={Dorazio, Robert M and Royle, J Andrew},
  journal={Journal of the American Statistical Association},
  volume={100},
  number={470},
  pages={389--398},
  year={2005},
  publisher={Taylor \& Francis}
}

@article{kelleher2025twenty,
  title={Twenty years of dynamic occupancy models: a review of applications and look to the future},
  author={Kelleher, Saoirse and Guillera-Arroita, Gurutzeta and Elith, Jane and Briscoe, Natalie J},
  journal={Ecography},
  pages={e07757},
  year={2025},
  publisher={Wiley Online Library}
}

@article{sutherland2023practical,
  title={Practical advice on variable selection and reporting using {A}kaike information criterion},
  author={Sutherland, Chris and Hare, Darragh and Johnson, Paul J and Linden, Daniel W and Montgomery, Robert A and Droge, Egil},
  journal={Proceedings of the Royal Society B},
  volume={290},
  number={2007},
  pages={20231261},
  year={2023},
  publisher={The Royal Society}
}

@article{whittingham2006we,
  title={Why do we still use stepwise modelling in ecology and behaviour?},
  author={Whittingham, Mark J and Stephens, Philip A and Bradbury, Richard B and Freckleton, Robert P},
  journal={Journal of {A}nimal {E}cology},
  volume={75},
  number={5},
  pages={1182--1189},
  year={2006},
  publisher={Wiley Online Library}
}

@article{grueber2011multimodel,
  title={Multimodel inference in ecology and evolution: challenges and solutions},
  author={Grueber, Catherine E and Nakagawa, Shinichi and Laws, Rebecca J and Jamieson, Ian G},
  journal={Journal of {E}volutionary {B}iology},
  volume={24},
  number={4},
  pages={699--711},
  year={2011},
  publisher={Blackwell Publishing Ltd Oxford, UK}
}

@article{goldstein2024ecologists,
  title={How do ecologists estimate occupancy in practice?},
  author={Goldstein, Benjamin R and Keller, Abigail G and Calhoun, Kendall L and Barker, Kristin J and Montealegre-Mora, Felipe and Serota, Mitchell W and others},
  journal={Ecography},
  pages={e07402},
  year={2024},
  publisher={Wiley Online Library}
}

@article{deere2022riparian,
  title={Riparian buffers can help mitigate biodiversity declines in oil palm agriculture},
  author={Deere, Nicolas J and Bicknell, Jake E and Mitchell, Simon L and Afendy, Aqilah and Baking, Esther L and Bernard, Henry and Chung, Arthur YC and Ewers, Robert M and Heroin, Herry and Joseph, Nellcy and others},
  journal={Frontiers in Ecology and the Environment},
  volume={20},
  number={8},
  pages={459--466},
  year={2022},
  publisher={Wiley Online Library}
}

@article{burton2024mammal,
  title={Mammal responses to global changes in human activity vary by trophic group and landscape},
  author={Burton, A Cole and Beirne, Christopher and Gaynor, Kaitlyn M and Sun, Catherine and Granados, Alys and Allen, Maximilian L and Alston, Jesse M and Alvarenga, Guilherme C and Calder{\'o}n, Francisco Samuel {\'A}lvarez and Amir, Zachary and others},
  journal={Nature {E}cology \& {E}volution},
  volume={8},
  number={5},
  pages={924--935},
  year={2024},
  publisher={Nature Publishing Group UK London}
}

@article{berg_adapt_2010,
    title = {Adapt or disperse: understanding species persistence in a changing world},
    volume = {16},
    copyright = {© 2009 Blackwell Publishing Ltd},
    issn = {1365-2486},
    shorttitle = {Adapt or disperse},
    doi = {10.1111/j.1365-2486.2009.02014.x},
    language = {en},
    number = {2},
    urldate = {2025-12-17},
    journal = {Global Change Biology},
    author = {Berg, Matty P. and Kiers, E. Toby and Driessen, Gerard and Van Der Heijden, Marcel and Kooi, Bob W. and others},
    year = {2010},
    pages = {587--598},
}

@article{davies_advances_2014,
    title = {Advances in animal ecology from {3D}-{LiDAR} ecosystem mapping},
    volume = {29},
    issn = {0169-5347},
    doi = {10.1016/j.tree.2014.10.005},
    number = {12},
    urldate = {2025-12-17},
    journal = {Trends in Ecology \& Evolution},
    author = {Davies, Andrew B. and Asner, Gregory P.},
    month = dec,
    year = {2014},
    pages = {681--691},
}

@article{green1995reversible,
  author  = {Green, Peter J.},
  title   = {Reversible jump {M}arkov chain {M}onte {C}arlo computation and 
             {B}ayesian model determination},
  journal = {Biometrika},
  year    = {1995},
  volume  = {82},
  number  = {4},
  pages   = {711--732},
  doi     = {10.1093/biomet/82.4.711}
}

@article{warton2015so,
  author    = {Warton, David I. and Blanchet, F. Guillaume and
               O'Hara, Robert B. and Ovaskainen, Otso and
               Taskinen, Sara and Walker, Steven C. and
               Hui, Francis K. C.},
  title     = {So many variables: joint modeling in community ecology},
  journal   = {Trends in Ecology and Evolution},
  year      = {2015},
  volume    = {30},
  number    = {12},
  pages     = {766--779},
  doi       = {10.1016/j.tree.2015.09.007}
}

@article{devarajan_multi-species_2020,
    title = {Multi-species occupancy models: review, roadmap, and recommendations},
    volume = {43},
    copyright = {© 2020 The Authors. Ecography published by John Wiley \& Sons Ltd on behalf of Nordic Society Oikos},
    issn = {1600-0587},
    shorttitle = {Multi-species occupancy models},
    doi = {10.1111/ecog.04957},
    language = {en},
    number = {11},
    urldate = {2025-12-17},
    journal = {Ecography},
    author = {Devarajan, Kadambari and Morelli, Toni Lyn and Tenan, Simone},
    year = {2020},
    pages = {1612--1624},
}

@article{bromaghin2013plausible,
  author    = {Bromaghin, Jeffrey F. and McDonald, Trent L. and Amstrup, Steven C.},
  title     = {Plausible combinations: An improved method to evaluate the covariate structure of {C}ormack-{J}olly-{S}eber mark-recapture models},
  journal   = {Open Journal of Ecology},
  year      = {2013},
  volume    = {3},
  number    = {1},
  pages     = {11--22},
  doi       = {10.4236/oje.2013.31002},
  publisher = {Scientific Research Publishing}
}

@article{broms2016model,
  title={Model selection and assessment for multi-species occupancy models},
  author={Broms, Kristin M and Hooten, Mevin B and Fitzpatrick, Ryan M},
  journal={Ecology},
  volume={97},
  number={7},
  pages={1759--1770},
  year={2016},
  publisher={Wiley Online Library}
}

@article{hooten2015guide,
  title={A guide to {B}ayesian model selection for ecologists},
  author={Hooten, Mevin B and Hobbs, N Thompson},
  journal={Ecological {M}onographs},
  volume={85},
  number={1},
  pages={3--28},
  year={2015},
  publisher={Wiley Online Library}
}

@article{doser2022spoccupancy,
  title={sp{O}ccupancy: An {R} package for single-species, multi-species, and integrated spatial occupancy models},
  author={Doser, Jeffrey W and Finley, Andrew O and K{\'e}ry, Marc and Zipkin, Elise F},
  journal={Methods in Ecology and Evolution},
  volume={13},
  number={8},
  pages={1670--1678},
  year={2022},
  publisher={Wiley Online Library}
}

@article{deere2018high,
  title={High carbon stock forests provide co-benefits for tropical biodiversity},
  author={Deere, Nicolas J and Guillera-Arroita, Gurutzeta and Baking, Esther L and Bernard, Henry and Pfeifer, Marion and Reynolds, Glen and Wearn, Oliver R and Davies, Zoe G and Struebig, Matthew J},
  journal={Journal of Applied Ecology},
  volume={55},
  number={2},
  pages={997--1008},
  year={2018},
  publisher={Wiley Online Library}
}

@article{barbieri2004optimal,
  author  = {Barbieri, Maria Maddalena and Berger, James O.},
  title   = {Optimal predictive model selection},
  journal = {The Annals of Statistics},
  year    = {2004},
  volume  = {32},
  number  = {3},
  pages   = {870--897},
  doi     = {10.1214/009053604000000238}
}

@article{hoeting1999bayesian,
  author    = {Hoeting, Jennifer A. and Madigan, David and 
               Raftery, Adrian E. and Volinsky, Chris T.},
  title     = {Bayesian model averaging: a tutorial},
  journal   = {Statistical Science},
  volume    = {14},
  number    = {4},
  pages     = {382--417},
  year      = {1999}
}

@article{watanabe2013widely,
  title={A widely applicable {B}ayesian information criterion},
  author={Watanabe, Sumio},
  journal={The Journal of Machine Learning Research},
  volume={14},
  number={1},
  pages={867--897},
  year={2013},
  publisher={JMLR. org}
}

@article{akaike1974new,
  author    = {Akaike, Hirotugu},
  title     = {A new look at the statistical model identification},
  journal   = {IEEE Transactions on Automatic Control},
  volume    = {19},
  number    = {6},
  pages     = {716--723},
  year      = {1974},
  publisher = {IEEE}
}

@article{strebel2025data,
  title   = {Data of the {Swiss} common breeding bird monitoring program},
  author  = {Strebel, Nicolas and Wechsler, Stephanie and B{\"u}hler, Rolf and
             H{\"a}fliger, Guido and Keller, Verena and K{\'e}ry, Marc and others},
  journal = {Ecology},
  volume  = {106},
  number  = {12},
  pages   = {e70268},
  year    = {2025},
  publisher={Wiley Online Library},
  doi     = {10.1002/ecy.70268}
}

@article{mackenzie2002estimating,
  title={Estimating site occupancy rates when detection probabilities are less than one},
  author={MacKenzie, Darryl I and Nichols, James D and Lachman, Gideon B and Droege, Sam and Andrew Royle, J and Langtimm, Catherine A},
  journal={Ecology},
  volume={83},
  number={8},
  pages={2248--2255},
  year={2002},
  publisher={Wiley Online Library}
}

@article{griffin2025expressing,
  title={Expressing and visualizing model uncertainty in {B}ayesian variable selection using {C}artesian credible sets},
  author={Griffin, Jim},
  journal={Bayesian Analysis},
  volume={20},
  number={4},
  pages={1371--1397},
  year={2025},
  publisher={International Society for Bayesian Analysis}
}

@article{de2017programming,
  title={Programming with models: writing statistical algorithms for general model structures with {NIMBLE}},
  author={de Valpine, Perry and Turek, Daniel and Paciorek, Christopher J and Anderson-Bergman, Clifford and Lang, Duncan Temple and Bodik, Rastislav},
  journal={Journal of Computational and Graphical Statistics},
  volume={26},
  number={2},
  pages={403--413},
  year={2017},
  publisher={Taylor \& Francis}
}

@article{robin2011proc,
  title={p{ROC}: an open-source package for {R} and {S+} to analyze and compare {ROC} curves},
  author={Robin, Xavier and Turck, Natacha and Hainard, Alexandre and Tiberti, Natalia and Lisacek, Fr{\'e}d{\'e}rique and Sanchez, Jean-Charles and M{\"u}ller, Markus},
  journal={BMC bioinformatics},
  volume={12},
  number={1},
  pages={77},
  year={2011},
  publisher={Springer}
}

@article{brooks1998general,
  title={General methods for monitoring convergence of iterative simulations},
  author={Brooks, Stephen P and Gelman, Andrew},
  journal={Journal of {C}omputational and {G}raphical {S}tatistics},
  volume={7},
  number={4},
  pages={434--455},
  year={1998},
  publisher={Taylor \& Francis}
}

@article{vehtari2021rank,
  title     = {Rank-normalization, folding, and localization: An improved $\widehat{R}$ for assessing convergence of {MCMC} (with discussion)},
  author    = {Vehtari, Aki and Gelman, Andrew and Simpson, Daniel and Carpenter, Bob and B{\"u}rkner, Paul-Christian},
  journal   = {Bayesian Analysis},
  volume    = {16},
  number    = {2},
  pages     = {667--718},
  year      = {2021},
  publisher = {International Society for Bayesian Analysis},
  doi       = {10.1214/20-BA1221}
}

@article{plummer2006coda,
  title={{CODA}: convergence diagnosis and output analysis for {MCMC}},
  author={Plummer, Martyn and Best, Nicky and Cowles, Kate and Vines, Karen and others},
  journal={R news},
  volume={6},
  number={1},
  pages={7--11},
  year={2006}
}

@article{kelleher_comparing_ecography,
  author  = {Kelleher, Saoirse and Briscoe, Natalie J and Elith, Jane and K{\'{e}}ry, Marc and Zurell, Damaris and Guillera-Arroita, Gurutzeta},
  title   = {Comparing covariate selection strategies for predictive dynamic occupancy models},
  journal = {Ecography},
  year    = {2026},
  note    = {Under review}
}

@incollection{gerber2009occupancy,
  title     = {Occupancy models -- single-species},
  author    = {Gerber, Brian D. and Martin, Daniel and Bailey, Larissa and
               Chambert, Thierry and Mosher, Brittany},
  booktitle = {Program {MARK}: A Gentle Introduction},
  editor    = {Cooch, Evan G. and White, Gary C.},
  chapter   = {21},
  pages     = {21-1--21-46},
  year      = {2022},
  url       = {http://www.phidot.org/software/mark/docs/book/pdf/chap21.pdf}
}

@article{bailey2009modeling,
  title={Modeling co-occurrence of northern spotted and barred owls: accounting for detection probability differences},
  author={Bailey, Larissa L and Reid, Janice A and Forsman, Eric D and Nichols, James D},
  journal={Biological Conservation},
  volume={142},
  number={12},
  pages={2983--2989},
  year={2009},
  publisher={Elsevier}
}

@article{asner2018mapped,
  title={Mapped aboveground carbon stocks to advance forest conservation and recovery in {M}alaysian {B}orneo},
  author={Asner, Gregory P and Brodrick, Philip G and Philipson, Christopher and Vaughn, Nicolas R and Martin and others},
  journal={Biological Conservation},
  volume={217},
  pages={289--310},
  year={2018},
  publisher={Elsevier}
}

@article{frakes2015national,
  title={National park service travel time cost surface model (TTCSM)},
  author={Frakes, Brent and Flowe, Thomas and Sherrill, Kirk R},
  journal={Natural Resource Report NPS/NRSS/NRR—2015},
  volume={933},
  year={2015}
}

@phdthesis{platts2012spatial,
  title={Spatial modelling, phytogeography and conservation in the Eastern Arc Mountains of Tanzania and Kenya},
  author={Platts, Philip John},
  year={2012}
}

@misc{ketwaroo_2026_25372117,
  author       = {Ketwaroo, Fabian Ricardo and Matechou, Eleni and
                  Deere, Nicolas J. and Guillera-Arroita, Gurutzeta},
  title        = {Code and data for ``{B}ayesian variable selection in occupancy
                  models: a general, automated and scalable framework''},
  year         = {2026},
  howpublished = {Zenodo},
  note         = {Version v1.0. \url{https://doi.org/10.5281/zenodo.25372117}}
}

\clearpage
\appendix
\begin{center}
  {\Large\bfseries Supplementary Materials}
\end{center}

\setcounter{section}{0}
\setcounter{table}{0}
\setcounter{figure}{0}
\setcounter{equation}{0}
\renewcommand{\thesection}{\Alph{section}}
\renewcommand{\tablename}{Web Table}
\renewcommand{\figurename}{Web Figure}
\renewcommand{\theequation}{S\arabic{equation}}

\section{Models and inference}
\label{sec:methods}

\subsection{Data structure and notation}
We consider detection/non--detection data for $S$ species (indexed by $s=1,\ldots,S$), 
across $M$ sites ($m=1,\ldots,M$), within $T$ survey periods ($t=1,\ldots,T$). Each 
site $m$ can be visited on repeated sampling occasions within period $t$; we denote the 
number of occasions by $J_{m,t}\ge 1$ and index occasions by $j=1,\ldots,J_{m,t}$. Let 
$z_{s,m,t}\in\{0,1\}$ be the latent occupancy state: $z_{s,m,t}=1$ if species $s$ occupies 
site $m$ during period $t$, and $0$ otherwise. We assume occupancy is constant within a 
survey period and may change between periods. Let $y_{s,m,j,t}\in\{0,1\}$ be the observed 
detection/non--detection at occasion $j$; we account only for false negatives (no false 
positives), and assume detections are conditionally independent given occupancy.

\subsection{Process and observation models}
For the initial survey period,
\[
 z_{s,m,1} \sim \mathrm{Bernoulli}\big(\psi_{s,m,1}\big),
\]
where $\psi_{s,m,1}$ is the initial occupancy probability for species $s$ at site $m$. 
For $t>1$, occupancy evolves via persistence and colonisation:
\[
 z_{s,m,t} \sim \mathrm{Bernoulli}\!\left( z_{s,m,t-1}\,\phi_{s,m,t-1} + 
 \big(1-z_{s,m,t-1}\big)\,\zeta_{s,m,t-1} \right),
\]
where $\phi_{s,m,t-1}$ is the persistence probability, and $\zeta_{s,m,t-1}$ is the 
colonisation probability for species $s$ at site $m$ from period $t-1$ to $t$. The 
observation process is conditional on occupancy:
\[
 y_{s,m,j,t} \sim \mathrm{Bernoulli}\big( z_{s,m,t}\,p_{s,m,j,t} \big),
\]
where $p_{s,m,j,t}$ is the detection probability for species $s$ at site $m$, occasion $j$ in period $t$. We refer to $\psi$, $\phi$, $\zeta$, and $p$ as the initial occupancy, persistence, colonisation, and detection components of the model, respectively.

\subsection{Joint likelihood}
\begin{equation}
\begin{aligned}
L(\psi,\phi,\zeta,p; y, z)
&= \prod_{s=1}^S \prod_{m=1}^M \Bigg\{ \psi_{s,m,1}^{\,z_{s,m,1}} 
(1-\psi_{s,m,1})^{1-z_{s,m,1}}
\prod_{t=2}^T \Big[ (\phi_{s,m,t-1}^{\,z_{s,m,t}} 
(1-\phi_{s,m,t-1})^{1-z_{s,m,t}} )^{z_{s,m,t-1}} \\
&\qquad (\zeta_{s,m,t-1}^{\,z_{s,m,t}} 
(1-\zeta_{s,m,t-1})^{1-z_{s,m,t}} )^{1-z_{s,m,t-1}} \Big]
\prod_{t=1}^T \prod_{j=1}^{J_{m,t}} \big( p_{s,m,j,t}^{\,y_{s,m,j,t}} 
(1-p_{s,m,j,t})^{1-y_{s,m,j,t}} \big)^{z_{s,m,t}} \Bigg\}.
\label{eq:likelihood}
\end{aligned}
\end{equation}
where $\psi_s = \{ \psi_{s,m,1}: m = 1, \ldots,M \}$, 
$\phi_s = \{ \phi_{s,m,t}: m = 1, \ldots,M, t = 1,\ldots, (T-1) \}$, 
$\zeta_s = \{ \zeta_{s,m,t}: m = 1, \ldots,M, t = 1,\ldots, (T-1) \}$ 
and $p_s = \{ p_{s,m,j,t}: m = 1, \ldots,M, j= 1, \ldots, J_{m,t}, 
t = 1,\ldots, T \}$ for $s = 1, \ldots, S$. 

\subsection{Logistic regressions with Bayesian variable selection}
\label{subsec:BVS_priors}

For each component $\xi \in \{\psi, \phi, \zeta, p\}$, species-specific probabilities $\xi_s$ are linked to covariates through a logistic regression framework with Bayesian variable selection (BVS). Consider $d_1$ continuous covariates and $d_2$ categorical covariates, where the $k$-th categorical factor has $L_k$ dummy levels relative to a baseline class. We define two key model dimensions:
\begin{itemize}
    \item $D_\gamma^\xi = d_1 + d_2$, the total number of candidate covariate groups, and
    \item $D_\beta^\xi = d_1 + \sum_{k=1}^{d_2} L_k$, the total number of linear predictor parameters.
\end{itemize}
We define a mapping function $g(\iota) \in \{1, \ldots, D_\gamma^\xi\}$ that links each parameter index $\iota \in \{1, \ldots, D_\beta^\xi\}$ to its corresponding selection group. Inclusion indicators are collected in a $D_\gamma^\xi$-dimensional binary vector $\gamma_s^\xi$, where $\gamma_{s, \ell}^\xi = 1$ if covariate group $\ell$ is included for species $s$, and $0$ otherwise. The number of included covariate groups for species $s$ is $d_s^\xi = \sum_{\ell=1}^{D_\gamma^\xi} \gamma_{s, \ell}^\xi$, while the total number of included regression parameters is $r_s^\xi = \sum_{\iota=1}^{D_\beta^\xi} \gamma_{s, g(\iota)}^\xi$. For $i = 1, \ldots, n_s^{\xi}$:
\begin{equation*}
\text{logit}(\xi_{s,i}) = \eta^{\xi}_{s,i} = X_{s,i}^{\xi}\nu_{s}^{\xi},
\end{equation*}
where $\nu^{\xi}_{s}=(\mu^{\xi}_s,\beta^{\xi}_s)^\top$ is a vector of length $r^{\xi}_s+1$ containing the species intercept $\mu^{\xi}_s$ and the regression coefficients $\beta^{\xi}_s$ for included parameters, and $X^{\xi}_{s}$ is the corresponding $n^{\xi}_s \times (r^{\xi}_s+1)$ design matrix (with a leading column of ones for the intercept). Specifically, $n^{\xi}_s$ corresponds to site indices $m$ for $\psi$, site--period pairs $(m,t)$ with $z_{s,m,t-1}=1$ for $\phi$, site--period pairs $(m,t)$ with $z_{s,m,t-1}=0$ for $\zeta$, and site--occasion--period triples $(m,j,t)$ with $z_{s,m,t}=1$ for $p$. Continuous variables are centred and standardised. A categorical covariate with $L_\ell+1$ levels forms a group of $L_\ell$ 
dummy-coded parameters relative to a reference level, and a single inclusion 
indicator $\gamma^\xi_{s,\ell}$ governs all $L_\ell$ associated entries of 
$\beta^\xi_s$ jointly; consequently $D_\beta^\xi > D_\gamma^\xi$ whenever at 
least one categorical covariate has more than two levels.

\paragraph{Priors}
We employ Beta--Bernoulli priors on inclusion indicators following the suggestion of \citep{ley2009effect}:
\[
 \gamma^{\xi}_{s,\ell} \sim \mathrm{Bernoulli}(\tau^{\xi}_s), \qquad
 \tau^{\xi}_s \sim \mathrm{Beta}(1,h^\xi), \qquad 
 h^\xi = \frac{D_\gamma^\xi - \bar d^\xi}{\bar d^\xi},
\]
for covariate selection group $\ell \in \{1, \ldots, D_\gamma^\xi\}$, where $\bar d^{\xi}$ reflects prior beliefs about the number of included covariate groups. We assign a Multivariate Normal prior to the linear predictor coefficients $\nu^{\xi}_s$, treating them as random effects arising from a shared community-level distribution:
\[
\nu^{\xi}_s\mid\gamma^{\xi}_s \sim \text{Multivariate Normal}
(\alpha^{\xi}_{\gamma^{\xi}_s},\Sigma^{\xi}_{\gamma^{\xi}_s}),
\]
where $\alpha^{\xi}_{\gamma^{\xi}_s}$ and $\Sigma^{\xi}_{\gamma^{\xi}_s}$ denote
the subvector and submatrix corresponding to the intercept and the included
covariate groups indicated by $\gamma^{\xi}_s$. Selection operates at the level
of the covariate group, so $\gamma^{\xi}_{s,\ell}=1$ selects every parameter in
$\mathcal{I}_\ell = \{\iota : g(\iota) = \ell\}$ and all dummy levels of a
categorical covariate enter or leave the model together. These are derived from
the full community-level mean vector $\alpha^{\xi} = (\alpha^\xi_0, \alpha^\xi_1,
\ldots, \alpha^\xi_{D_\beta^\xi})^\top$ and block-diagonal covariance matrix
\[
\Sigma^{\xi} = \mathrm{blockdiag}\big(\sigma^2_{\xi,0},\, \sigma^2_{\xi,1} C_1,\,
\ldots,\, \sigma^2_{\xi,D_\gamma^\xi} C_{D_\gamma^\xi}\big),
\]
with one variance parameter per covariate group and $C_\ell$ the diagonal block
of $C^\xi$ corresponding to group $\ell$, so that the species-level prior shares
the structure of the community-level prior and is likewise invariant to the
choice of reference level. The index $0$ denotes the community-level
hyperparameters for the species-specific intercepts. We assign Normal priors to
the community-level mean components, separating the intercept mean
($\alpha_0^\xi$) from the regression coefficient means
($\alpha_\beta^\xi = (\alpha_1^\xi, \ldots, \alpha_{D_\beta^\xi}^\xi)^\top$):
\[
\alpha_{0}^{\xi} \sim \text{Normal}(\mu_0^{\xi}, \Delta^{\xi}_{\alpha}), \quad
\alpha_{\beta}^{\xi} \sim \text{Multivariate Normal}
(0_{D_\beta^{\xi}}, \Delta_{\beta}^{\xi}C^{\xi}),
\]
where $0_{D_\beta^{\xi}}$ is a $(D_\beta^{\xi} \times 1)$ vector of zeros. The
hyperparameters $\Delta^{\xi}_{\alpha}$ and $\Delta^{\xi}_{\beta}$ control the
prior variance of the community-level intercept and regression coefficients
respectively, and $C^{\xi}$ is a structural covariance matrix for the
community-level mean regression coefficients:
\[
C^{\xi} = \begin{bmatrix}
    I_{d_1} & 0 &\dots  & 0 \\
    0  & \tfrac{1}{2}\big(\mathbf{1}_{L_1}\mathbf{1}_{L_1}^\top + I_{L_1}\big)
       & \dots & 0 \\
    \vdots & \vdots & \ddots & \vdots\\
    0 & 0 & \dots
      & \tfrac{1}{2}\big(\mathbf{1}_{L_{d_2}}\mathbf{1}_{L_{d_2}}^\top
        + I_{L_{d_2}}\big)
\end{bmatrix},
\]
where $\mathbf{1}_k$ is a $k\times 1$ vector of ones, $I_k$ the identity matrix,
and the zero blocks impose prior independence between covariate groups. Each
categorical block is the prior induced on the level contrasts when the underlying
level effects are exchangeable, which ensures identifiability and renders the
prior invariant to the choice of reference level; the same structure is inherited
by $\Sigma^{\xi}$ above. We assign independent inverse Gamma priors to the
community variance parameters, $\sigma^2_{\xi,0} \sim
\text{IG}(a^{\xi}_0, b^{\xi}_0)$ and $\sigma^2_{\xi,\ell} \sim
\text{IG}(a^{\xi}_{\beta}, b^{\xi}_{\beta})$ for
$\ell \in \{1, \ldots, D^{\xi}_{\gamma}\}$, one per covariate group. When $S=1$
the model reduces to the same structure without the community-level layer, with
$\alpha^{\xi}$ and $\Sigma^{\xi}$ treated as fixed hyperparameters; since the
default $\Sigma^{\xi} = \mathrm{blockdiag}(\Delta^\xi_\alpha,
\Delta^\xi_\beta C^\xi)$ carries the same block structure, the invariance
property holds in both the single- and multi-species specifications.

\paragraph{Default hyperparameter values}
\label{sec:hyperparams}
The Beta--Bernoulli prior on inclusion indicators uses $\bar{d}^\xi = 2$ 
if $D_\gamma^\xi > 2$ and $\bar{d}^\xi = 1$ otherwise, reflecting a prior 
expectation of at most a small number of relevant covariate groups relative 
to the candidate set. For the community-level hyperpriors, we set 
$\mu_0^\xi = 0.5$, corresponding to a prior median occupancy probability 
slightly above 0.5 on the probability scale, which provides mild 
regularization away from extremely low baseline occurrence. We set the 
prior variances for the community mean to $\Delta^\xi_\alpha = 2.72$ for 
the intercept and $\Delta^\xi_\beta = 0.25$ for the covariate effects. 
The Inverse-Gamma priors on the community variances use $a^\xi_0 = b^\xi_0 = 10$ 
for the intercept and $a^{\xi}_{\beta}= 4, b^{\xi}_{\beta}= 0.75$ for the covariate effects. 
Importantly, when $S=1$, the model simplifies by fixing $\alpha^{\xi} = (\mu^{\xi}_0, 0_{D_\beta^\xi}^\top)^\top$ 
and $\Sigma^{\xi} = \text{blockdiag}(\Delta^{\xi}_{\alpha}, \Delta_{\beta}^{\xi}C^{\xi})$. 
These values were chosen to be weakly informative on the logit scale 
while placing negligible prior mass on implausibly large covariate effects.

\paragraph{Posterior target}

We employ Bayesian inference using Markov chain Monte Carlo methods where $z_{s,m,t}$ are treated as latent variables. For simplicity, let $\nu^{\xi} = \{\nu^{\xi}_s\}_{s=1}^S, \gamma^{\xi} = \{\gamma^{\xi}_s\}_{s=1}^S $ such that $\nu = (\nu^{\psi}, \nu^{\phi}, \nu^{\zeta}, \nu^p)$ and $\gamma = (\gamma^{\psi}, \gamma^{\phi}, \gamma^{\zeta}, \gamma^p)$. Let $\alpha =(\alpha^{\psi}, \alpha^{\phi}, \alpha^{\zeta}, \alpha^{p})$ and $\sigma^2 = (\sigma^2_{\psi}, \sigma^2_{\phi}, \sigma^2_{\zeta}, \sigma^2_p )$. The posterior distribution over all unknowns is

\begin{align}
    f(\nu, \alpha, \sigma^2, \gamma, z \mid y) &\propto L(\psi,\phi,\zeta,p; y,z) f(\nu \mid \alpha, \sigma^2, \gamma) f(\alpha) f(\sigma^2) f(\gamma) \nonumber\\
    &\propto \prod_{s=1}^S \prod_{m=1}^M \bigg\{ \frac{\exp(\eta^{\psi}_{s,m})^{z_{s,m,1}}}{1+ \exp(\eta_{s,m}^{\psi})}\prod_{t=2}^T \bigg( \bigg[ \frac{\exp(\eta_{s,m,t-1}^{\phi})^{z_{s,m,t}}}{1+\exp(\eta_{s,m,t-1}^{\phi})} \bigg]^{z_{s,m,t-1}} \bigg[ \frac{\exp(\eta_{s,m,t-1}^{\zeta})^{z_{s,m,t}}}{1+\exp(\eta_{s,m,t-1}^{\zeta})} \bigg]^{1-z_{s,m,t-1}} \bigg) \nonumber \\ 
    &\; \quad \prod_{t=1}^T\prod_{j=1}^{J_{m,t}} \bigg[ \frac{\exp(\eta^{p}_{s,m,j,t})^{y_{s,m,j,t}} }{1+\exp(\eta^{p}_{s,m,j,t})} \bigg]^{z_{s,m,t}} \bigg\} f(\nu \mid \alpha, \sigma^2, \gamma) f(\alpha) f(\sigma^2) f(\gamma),
    \label{eq:posterior}
\end{align}

where 

\begin{equation*}
    f(\nu \mid \alpha, \sigma^2,\gamma) \propto \prod_{\xi \in \{\psi,\phi, \zeta, p\}} \prod_{s=1}^S |\Sigma^{\xi}_{\gamma^{\xi}_s}|^{-1/2}\exp \bigg[ -\frac{1}{2} (\nu^{\xi}_s - \alpha^{\xi}_{\gamma^{\xi}_s})^\intercal (\Sigma^{\xi}_{\gamma^{\xi}_s})^{-1} (\nu^{\xi}_s - \alpha^{\xi}_{\gamma^{\xi}_s}) \bigg],
\end{equation*}

\begin{equation*}
    f(\alpha) \propto \prod_{\xi \in \{\psi,\phi, \zeta, p\}} \exp \bigg[ -\frac{1}{2} \bigg\{ \frac{(\alpha^{\xi}_{0}- \mu^{\xi}_0)^2}{\Delta^{\xi}_{\alpha}} + \frac{ \alpha_{\beta}^{\xi\intercal} (C^{\xi})^{-1}\alpha_{\beta}^{\xi} }{\Delta^{\xi}_{\beta}} \bigg\} \bigg],
\end{equation*}

\begin{equation*}
    f(\sigma^2) \propto \prod_{\xi \in \{\psi,\phi, \zeta, p\}} (\sigma^2_{\xi, 0})^{-(a^{\xi}_{0}+1)} \exp \left(-\frac{b^{\xi}_{0}}{\sigma^2_{\xi, 0}} \right)\prod_{\ell=1}^{D^{\xi}_{\gamma}} (\sigma^2_{\xi, \ell})^{-(a^{\xi}_{\beta}+1)} \exp \left(-\frac{b^{\xi}_{\beta}}{\sigma^2_{\xi, \ell}} \right),
\end{equation*}

and 

\begin{equation*}
    f(\gamma) \propto \prod_{\xi \in \{\psi,\phi, \zeta, p\}} \prod_{s=1}^S \frac{D^{\xi}_{\gamma} - \bar{d}^{\xi}}{\bar{d}^{\xi}} \frac{\Gamma(1+ d^{\xi}_{s}) \Gamma( D^{\xi}_{\gamma} - d^{\xi}_{s} + h^{\xi})}{\Gamma(D^{\xi}_{\gamma}+1 + h^{\xi})},
\end{equation*}

The inclusion probability $\tau^{\xi}_s$ is marginalized analytically, yielding the Beta--Bernoulli marginal prior on $\gamma^{\xi}_s$ given above.

\section{Pólya-Gamma data augmentation}
\label{sec:pg}

\subsection{Identity}
The key identity underpinning Pólya-Gamma (PG) augmentation 
\citep{polson2013bayesian} is: for $b > 0$,
\begin{equation}
\frac{\exp(x)^a}{(1+\exp(x))^b} = 2^{-b} \exp(\kappa x)
\int_0^\infty \exp(-\omega x^2/2)\, f(\omega)\,\mathrm{d}\omega,
\label{eq:PGid}
\end{equation}
where $\kappa = a - b/2$ and $f(\omega)$ denotes the density of a Pólya–Gamma ($\mathrm{PG})$ distribution with parameters $b$ and $0$, denoted $\omega \sim \mathrm{PG}(b, 0)$.


\subsection{Applying PG data augmentation}

The Bernoulli likelihood under a logistic parameterization for observation $i$ is given by

\[
\Pr(w_i \mid \eta_i) = \frac{\exp(\eta_i)^{w_i}}{1+\exp(\eta_i)}, \qquad w_i \in \{0,1\}.
\]

Applying Eq.~\ref{eq:PGid} with $a=w_i$, $b=1$, and $\kappa_i = w_i - \tfrac{1}{2}$ gives:
\[
\frac{\exp(\eta_i)^{w_i}}{1+\exp(\eta_i)} = 2^{-1}\exp(\kappa_i \eta_i)\int_0^\infty \exp\Big(-\frac{\omega_i (\eta_i)^2}{2}\Big)f_\mathrm{PG}(\omega_i)\,d\omega_i,
\]
where $\omega_i \sim \text{PG}(1,0)$.

\paragraph{Example: Initial occupancy ($\psi$).}
The likelihood term $\psi_{s,m,1}^{\,z_{s,m,1}} (1-\psi_{s,m,1})^{1-z_{s,m,1}}$ is written as:

\[
\psi_{s,m,1}^{\,z_{s,m,1}} (1-\psi_{s,m,1})^{1-z_{s,m,1}} = \frac{\exp(\eta_{s,m}^{\psi})^{z_{s,m,1}}}{1+\exp(\eta_{s,m}^{\psi})} \propto \int_0^\infty \exp\Big(-\frac{\omega_{s,m}^{\psi} (\eta_{s,m}^{\psi})^2}{2} + \kappa_{s,m}^{\psi} \eta_{s,m}^{\psi}\Big)f(\omega_{s,m}^{\psi})\,d\omega_{s,m}^{\psi},
\]

with $\kappa_{s,m}^{\psi} = z_{s,m,1} - \tfrac{1}{2}$ and $\omega_{s,m}^{\psi} \sim \text{PG}(1,0)$.

\paragraph{Generalization.}
Similar expansions apply for persistence ($\phi$), colonisation ($\zeta$), and detection ($p$), conditional on occupancy states. Introducing PG latent variables for all logistic components transforms the likelihood into a product of Gaussian kernels in $\eta^{\xi}_s$ given $\omega^{\xi}_s$. This reparameterization enables conjugacy with Normal priors on regression effects, leading to closed-form Gaussian full conditionals and efficient marginalization. The resulting PG-augmented posterior is given next.

\subsection{Extended PG-augmented posterior (general case)}
Applying Eq.~\eqref{eq:PGid} to each Bernoulli factor in Eq.~\eqref{eq:posterior} yields an augmented posterior of the form
\begin{equation}
\begin{aligned}
&f(\nu,\alpha,\sigma^2,\gamma, \omega, z\mid y) \propto 
\prod_{s=1}^S \prod_{m=1}^M \Bigg\{\underbrace{2^{-1} \exp\!\Big( -\tfrac{1}{2}\omega^{\psi}_{s,m} (\eta^{\psi}_{s,m})^2 + \kappa^{\psi}_{s,m} \eta^{\psi}_{s,m} \Big) f\!(\omega^{\psi}_{s,m})}_{\text{Initial occupancy}} \\
&\quad \times \prod_{t=2}^T \Big[ \underbrace{\big(2^{-1} \exp\!\Big( -\tfrac{1}{2}\omega^{\phi}_{s,m,t-1} (\eta^{\phi}_{s,m,t-1})^2 + \kappa^{\phi}_{s,m,t-1} \eta^{\phi}_{s,m,t-1} \Big) f\!(\omega^{\phi}_{s,m,t-1})\big)^{z_{s,m,t-1}}}_{\text{Persistence}} \\
&\qquad \times \underbrace{\big(2^{-1} \exp\!\Big( -\tfrac{1}{2}\omega^{\zeta}_{s,m,t-1} (\eta^{\zeta}_{s,m,t-1})^2 + \kappa^{\zeta}_{s,m,t-1} \eta^{\zeta}_{s,m,t-1} \Big) f\!(\omega^{\zeta}_{s,m,t-1})\big)^{1-z_{s,m,t-1}}}_{\text{Colonization}} \Big] \\
&\quad \times \prod_{t=1}^T \prod_{j=1}^{J_{m,t}} \underbrace{\big(2^{-1} \exp\!\Big( -\tfrac{1}{2}\omega^{p}_{s,m,j,t} (\eta^{p}_{s,m,j,t})^2 + \kappa^{p}_{s,m,j,t} \eta^{p}_{s,m,j,t} \Big) f\!(\omega^{p}_{s,m,j,t})\big)^{z_{s,m,t}}}_{\text{Detection}}\Bigg\}
\times f(\nu\mid \alpha,\sigma^2,\gamma) f(\alpha) f(\sigma^2) f(\gamma),
\end{aligned}
\label{eq:PGposterior}
\end{equation}
where
\[
 \kappa^{\psi}_{s,m} = z_{s,m,1}-\tfrac{1}{2}, \quad
 \kappa^{\phi}_{s,m,t-1} = z_{s,m,t}-\tfrac{1}{2}, \quad
 \kappa^{\zeta}_{s,m,t-1} = z_{s,m,t}-\tfrac{1}{2}, \quad
 \kappa^{p}_{s,m,j,t} = y_{s,m,j,t}-\tfrac{1}{2}.
\]
The PG latents are only defined on the rows entering each logistic subproblem. For $\psi$, PG latent variables are
defined for all sites, for \(\phi\) when $z_{s,m,t-1}=1$, for \(\zeta\) when $z_{s,m,t-1}=0$, and for \(p\) when $z_{s,m,t}=1$.

\subsection{From the augmented posterior to conjugate Gibbs updates}
\label{sec:pg-to-updates}

Conditioned on the PG latents, each logistic component becomes a Gaussian kernel in the linear predictor. For species $s$ and component $\xi$, let
$\Omega^{\xi}_s\;=\;\mathrm{diag}(\omega^{\xi}_{s,1}, \ldots,\omega^{\xi}_{s,n^{\xi}_s} \big)$ and $\kappa^{\xi}_s = (\kappa^{\xi}_{s,1}, \ldots,\kappa^{\xi}_{s, n^{\xi}_s})^\top$ for notational convenience.

Conditioned on the PG latent variables, each logistic likelihood contribution is Gaussian in the linear predictor (Eq.~\eqref{eq:PGposterior}). Consequently, the conditional log-likelihood is quadratic in $\nu^{\xi}_s$, yielding a conjugate multivariate Normal full conditional under the Gaussian prior:

\begin{equation}
    \nu^{\xi}_s\mid \text{rest}\;\sim\; \mathrm{Multivariate\; Normal}\big((Q^{\xi}_s)^{-1}m^{\xi}_s,\,(Q^{\xi}_s)^{-1}\big).
\label{eq:pg-fullcond}
\end{equation}
where
\[
Q^{\xi}_s
\,=\,
X^{\xi\top}_s\Omega^{\xi}_sX^{\xi}_s + (\Sigma^{\xi}_{\gamma^{\xi}_s})^{-1},
\qquad
m^{\xi}_s
\,=\,
X^{\xi\top}_s\kappa^{\xi}_s + (\Sigma^{\xi}_{\gamma^{\xi}_s})^{-1}\alpha^{\xi}_{\gamma^{\xi}_s},
\]

As \eqref{eq:pg-fullcond} is Gaussian, we can integrate out $\nu^{\xi}_s$ in closed form, yielding the PG-augmented marginal likelihood of $\gamma^{\xi}_s$:
\begin{equation}
    L\big(\gamma^{\xi}_s\big)
\propto
\frac{\big|(\Sigma^{\xi}_{\gamma^{\xi}_s})^{-1}\big|^{1/2}}{\big|X^{\xi\top}_s\Omega^{\xi}_sX^{\xi}_s+(\Sigma^{\xi}_{\gamma^{\xi}_s})^{-1}\big|^{1/2}}
\exp\!\left\{-\tfrac{1}{2}\left[\alpha^{\xi\top}_{\gamma^{\xi}_s}(\Sigma^{\xi}_{\gamma^{\xi}_s})^{-1}\alpha^{\xi}_{\gamma^{\xi}_s}
- m^{\xi\top}_s(Q^{\xi}_s)^{-1}m^{\xi}_s\right]\right\}.
\label{eq:pg-marg-lik}
\end{equation}

This closed form eliminates the need for trans-dimensional sampling and enables efficient Bayesian variable selection using simple Metropolis--Hastings add--delete--swap proposals \citep{brown1998multivariate, griffin2020modelling}.

\section{MCMC algorithm}
\label{sec:mcmc}

At each iteration, for each species $s$ and each component $\xi \in \{\psi,\phi,\zeta,p\}$:

\subsection{Update inclusion indicators ($\gamma^{\xi}_s$)}
\label{sec:mcmc_gamma}

We update $\gamma^{\xi}_s$ using a standard Add--Delete--Swap Metropolis--Hastings sampler. Note that the species intercept is permanently included in all models, so variable selection updates are performed exclusively on the $D_\gamma^\xi$ candidate covariate groups ($\ell \in \{1, \ldots, D_\gamma^\xi\}$). At each iteration of this sampler, one of three possible moves is proposed for $\gamma^{\xi}_s$. Let $c^{\xi}_s$ denote the proposed inclusion vector:

\begin{itemize}
\item \textit{Add}: An excluded covariate group $\ell$ with $\gamma^{\xi}_{s,\ell} = 0$ is randomly selected and included ($c^{\xi}_{s,\ell} = 1$), leaving all other entries unchanged.

\item \textit{Delete}: An included covariate group $\ell$ with $\gamma^{\xi}_{s,\ell} = 1$ is randomly selected and removed ($c^{\xi}_{s,\ell} = 0$), leaving all other entries unchanged.

\item \textit{Swap}: One excluded covariate group $\ell$ ($\gamma^{\xi}_{s,\ell} = 0$) and one included covariate group $q$ ($\gamma^{\xi}_{s,q} = 1$) are randomly selected; their states are swapped ($c^{\xi}_{s,\ell} = 1, c^{\xi}_{s,q} = 0$), leaving all other entries unchanged.
\end{itemize}

Only feasible moves are proposed: Add moves are proposed only when $d^{\xi}_s < D_\gamma^\xi$, Delete moves only when $d^{\xi}_s > 0$, and Swap moves only when $0 < d^{\xi}_s < D_\gamma^\xi$. The proposed model $c^{\xi}_s$ is accepted with probability $\min(1, A)$, where $A$ depends on the move type:
\[
A = \begin{cases}
\dfrac{L(c^{\xi}_s)}{L(\gamma^{\xi}_s)}\, 
\dfrac{D_\gamma^{\xi}-d^{\xi}_s}
     {D_\gamma^{\xi}-d^{\xi}_s-1+(D_\gamma^{\xi}-\bar{d}^{\xi})/\bar{d}^{\xi}} 
& \text{Add}, \\[1.5ex]
\dfrac{L(c^{\xi}_s)}{L(\gamma^{\xi}_s)}\, 
\dfrac{D_\gamma^{\xi}-d^{\xi}_s+(D_\gamma^{\xi}-\bar{d}^{\xi})/\bar{d}^{\xi}}
     {D_\gamma^{\xi}-d^{\xi}_s+1} 
& \text{Delete}, \\[1.5ex]
\dfrac{L(c^{\xi}_s)}{L(\gamma^{\xi}_s)} 
& \text{Swap},
\end{cases}
\]
where $L(\gamma^{\xi}_s)$ denotes the marginal likelihood \eqref{eq:pg-marg-lik} evaluated at the current inclusion set.

\subsection{Update regression coefficients ($\nu^{\xi_s}$)}
Draw from the conjugate Gaussian full conditional \eqref{eq:pg-fullcond}:
\[
\nu^{\xi}_s \mid \text{rest}
\sim \mathrm{Multivariate\; Normal}\big((Q^{\xi}_s)^{-1}m^{\xi}_s,\,(Q^{\xi}_s)^{-1}\big)
\]

\subsection{Update community parameters ($\alpha^\xi$, $\sigma^2_{\xi}$)}
\label{sec:mcmc_com}

Because species-specific regression coefficients are subject to variable
selection, community-level parameters are updated conditionally on the subset of
species for which a given covariate group is currently included. Let
$\mathcal{I}_\ell = \{\iota: g(\iota) =\ell \}$ denote the set of linear predictor parameters belonging to
covariate group $\ell$. The set of species for which group $\ell$ is included is 
$\mathcal{A}^\xi_\ell = \{s : \gamma^\xi_{s,\ell} = 1\}$, with cardinality 
$|\mathcal{A}^\xi_\ell|$ denoting the number of such species. For the intercept 
($\ell = 0$), all species are permanently included, so $\mathcal{A}^\xi_0 = 
\{1, \ldots, S\}$, $|\mathcal{A}^\xi_0| = S$, and $L_0 = 1$.

The species-level prior covariance is
$\Sigma^\xi = \mathrm{blockdiag}\big( \sigma^2_{\xi,0},\, \sigma^2_{\xi,1} C_1,\,
\ldots,\, \sigma^2_{\xi,D_\gamma^\xi} C_{D_\gamma^\xi} \big)$, with one variance
parameter per covariate group and
$C_\ell = \tfrac{1}{2}\big( \mathbf{1}_{L_\ell}\mathbf{1}_{L_\ell}^\top +
\mathbf{I}_{L_\ell} \big)$,
which reduces to a scalar when $L_\ell = 1$. This structure renders the prior
invariant to the choice of reference level for categorical covariates
(Web Appendix~\ref{subsec:BVS_priors}), and its inverse is available in closed form,
\begin{equation*}
C_\ell^{-1} = 2\Big( \mathbf{I}_{L_\ell} -
\tfrac{1}{L_\ell+1}\mathbf{1}_{L_\ell}\mathbf{1}_{L_\ell}^\top \Big)
\end{equation*}
so no numerical inversion is required in either update below. The determinant is
likewise available in closed form: $C_\ell$ has eigenvalue
$\tfrac{1}{2}(L_\ell+1)$ once and $\tfrac{1}{2}$ with multiplicity $L_\ell - 1$,
so $|C_\ell| = (L_\ell+1)/2^{L_\ell}$ and
\begin{equation*}
\big| \Sigma^{\xi}_{\gamma^{\xi}_s} \big|
= \sigma^{2}_{\xi,0} \prod_{\ell \,:\, \gamma^{\xi}_{s,\ell}=1}
\big( \sigma^{2}_{\xi,\ell} \big)^{L_\ell} \, |C_\ell| ,
\end{equation*}
which enters the marginal likelihood \eqref{eq:pg-marg-lik} evaluated at every
add--delete--swap proposal.

\paragraph{Community means ($\alpha^\xi$).}
Because $C^\xi$ introduces off-diagonal correlations across the dummy levels of a
categorical covariate, both in the prior on $\alpha^\xi$ and in the species-level
covariance $\Sigma^\xi$, the components of $\alpha^\xi$ cannot be updated
independently. We update the full vector
$\alpha^\xi = (\alpha^\xi_0, \alpha^\xi_1, \ldots,
\alpha^\xi_{D_\beta^\xi})^\top$ in a single multivariate conjugate block update.

Let $A^\xi = (\mu^\xi_0, 0_{D_\beta^\xi})^\top$ and
$B^\xi = \mathrm{blockdiag}(\Delta^\xi_\alpha, \Delta^\xi_\beta C^\xi)$ denote
the prior mean vector and covariance matrix, with prior precision
$\mathrm{P}_0 = (B^\xi)^{-1}$. The full conditional is
\begin{equation*}
\alpha^{\xi} \mid \text{rest} \sim \mathrm{Multivariate\; Normal}\left(
\mathrm{M}_{\text{post}}^\xi,\, (\mathrm{P}_{\text{post}}^\xi)^{-1} \right),
\end{equation*}
where the contribution of each covariate group enters as a block rather than as a
diagonal element. Writing $[\,\cdot\,]_{\mathcal{I}_\ell}$ for the submatrix or
subvector indexed by $\mathcal{I}_\ell$,
\begin{align*}
\big[ \mathrm{P}_{\text{post}}^\xi \big]_{\mathcal{I}_\ell \times \mathcal{I}_\ell}
&= \big[ \mathrm{P}_0 \big]_{\mathcal{I}_\ell \times \mathcal{I}_\ell}
 + \frac{|\mathcal{A}^\xi_\ell|}{\sigma^2_{\xi,\ell}}\, C_\ell^{-1}, \\
\big[ \mathrm{v}_{\text{data}}^\xi \big]_{\mathcal{I}_\ell}
&= \frac{1}{\sigma^2_{\xi,\ell}}\, C_\ell^{-1}
 \sum_{s \in \mathcal{A}^\xi_\ell} \nu^\xi_{s,\ell}, \\
\mathrm{M}_{\text{post}}^\xi
&= (\mathrm{P}_{\text{post}}^\xi)^{-1}
 \left( \mathrm{P}_0 A^\xi + \mathrm{v}_{\text{data}}^\xi \right),
\end{align*}
with all off-block entries of $\mathrm{P}_{\text{post}}^\xi$ inherited unchanged
from $\mathrm{P}_0$, and where $\nu^\xi_{s,\ell}$ collects the coefficients of
species $s$ belonging to group $\ell$. When $L_\ell = 1$ this reduces to the
scalar contributions $|\mathcal{A}^\xi_\ell| / \sigma^2_{\xi,\ell}$ and
$\sigma^{-2}_{\xi,\ell} \sum_{s} \beta^\xi_{s,\ell}$.

When $|\mathcal{A}^\xi_\ell| = 0$ the data precision and information both vanish
and the update collapses onto the structured prior $\mathrm{P}_0$, preserving the
prior correlations among the dummy levels of unselected groups.

\paragraph{Community variances ($\sigma^2_{\xi,\ell}$).}
There is one variance parameter per covariate group rather than per linear
predictor parameter. With independent priors
$\sigma^{2}_{\xi,0} \sim \mathrm{IG}(a_0^\xi, b_0^\xi)$ for the intercept and
$\sigma^{2}_{\xi,\ell} \sim \mathrm{IG}(a_\beta^\xi, b_\beta^\xi)$ for
$\ell \in \{1, \ldots, D_\gamma^\xi\}$, each variance pools information across
its included species subset $\mathcal{A}^\xi_\ell$. Writing
$(a_{\xi,\ell}, b_{\xi,\ell}) = (a_0^\xi, b_0^\xi)$ when $\ell = 0$ and
$(a_\beta^\xi, b_\beta^\xi)$ otherwise, when $|\mathcal{A}^\xi_\ell| > 0$,
\begin{equation*}
\sigma^{2}_{\xi,\ell} \mid \text{rest} \sim \mathrm{IG}\!\left(
a_{\xi,\ell} + \frac{L_\ell\, |\mathcal{A}^\xi_\ell|}{2},\
b_{\xi,\ell} + \frac{1}{2} \sum_{s \in \mathcal{A}^\xi_\ell}
\big( \nu^{\xi}_{s,\ell} - \alpha^{\xi}_{\ell} \big)^\top C_\ell^{-1}
\big( \nu^{\xi}_{s,\ell} - \alpha^{\xi}_{\ell} \big)
\right).
\end{equation*}
Each included species contributes $L_\ell$ dimensions to group $\ell$, hence the
factor $L_\ell$ in the shape parameter, and the sum of squares is replaced by a
quadratic form in $C_\ell^{-1}$. For $L_\ell = 1$, $C_\ell^{-1} = 1$ and the
update reduces to the univariate form. If $|\mathcal{A}^\xi_\ell| = 0$ the
conditional collapses to the hyperprior,
$\sigma^{2}_{\xi,\ell} \sim \mathrm{IG}(a_{\xi,\ell}, b_{\xi,\ell})$.


\subsection{Update occupancy states ($z_{s,m,t}$)}
\label{sec:mcmc_z}

If a species is detected at least once at site $m$ during period $t$ ($\sum_{j=1}^{J_{m,t}} y_{s,m,j,t} > 0$), its latent occupancy state is known deterministically: $z_{s,m,t} = 1$. 

For site--period combinations with zero detections ($\sum_{j=1}^{J_{m,t}} y_{s,m,j,t} = 0$), we sample $z_{s,m,t} \sim \mathrm{Bernoulli}(q_{s,m,t})$, where
\[
q_{s,m,t} = \Pr(z_{s,m,t} = 1 \mid \text{rest}) = \frac{A_{s,m,t}}{A_{s,m,t} + B_{s,m,t}}.
\]
Here, $A_{s,m,t}$ and $B_{s,m,t}$ represent the unnormalized posterior probabilities for $z_{s,m,t} = 1$ and $z_{s,m,t} = 0$, respectively. Let 
\[
\bar{p}_{s,m,t} = \prod_{j=1}^{J_{m,t}} (1 - \bar{p}_{s,m,j,t})
\]
denote the probability that species $s$ escapes detection across all $J_{m,t}$ visits to site $m$ in period $t$ given $z_{s,m,t} = 1$.

The expressions for $A_{s,m,t}$ and $B_{s,m,t}$ depend on whether period $t$ is the initial, intermediate, or final survey period:

\begin{itemize}
    \item \textbf{Initial period ($t = 1$):}
    \begin{align*}
    A_{s,m,1} &= \bar{p}_{s,m,1} \cdot \psi_{s,m,1} \cdot \left[ \phi_{s,m,1}^{z_{s,m,2}} (1 - \phi_{s,m,1})^{1 - z_{s,m,2}} \right], \\[1ex]
    B_{s,m,1} &= 1 \cdot (1 - \psi_{s,m,1}) \cdot \left[ \zeta_{s,m,1}^{z_{s,m,2}} (1 - \zeta_{s,m,1})^{1 - z_{s,m,2}} \right].
    \end{align*}

    \item \textbf{Intermediate periods ($1 < t < T$):}
    \begin{align*}
    A_{s,m,t} &= \bar{p}_{s,m,t} \cdot \left[ z_{s,m,t-1}\phi_{s,m,t-1} + (1 - z_{s,m,t-1})\zeta_{s,m,t-1} \right] \cdot \left[ \phi_{s,m,t}^{z_{s,m,t+1}} (1 - \phi_{s,m,t})^{1 - z_{s,m,t+1}} \right], \\[1ex]
    B_{s,m,t} &= 1 \cdot \left[ z_{s,m,t-1}(1 - \phi_{s,m,t-1}) + (1 - z_{s,m,t-1})(1 - \zeta_{s,m,t-1}) \right] \cdot \left[ \zeta_{s,m,t}^{z_{s,m,t+1}} (1 - \zeta_{s,m,t})^{1 - z_{s,m,t+1}} \right].
    \end{align*}

    \item \textbf{Final period ($t = T$):}
    \begin{align*}
    A_{s,m,T} &= \bar{p}_{s,m,T} \cdot \left[ z_{s,m,T-1}\phi_{s,m,T-1} + (1 - z_{s,m,T-1})\zeta_{s,m,T-1} \right], \\[1ex]
    B_{s,m,T} &= 1 \cdot \left[ z_{s,m,T-1}(1 - \phi_{s,m,T-1}) + (1 - z_{s,m,T-1})(1 - \zeta_{s,m,T-1}) \right].
    \end{align*}
\end{itemize}

\subsection{Update PG latent variables $(\omega^{\xi}_s)$}

The auxiliary PG variables are updated from their full conditionals $\mathrm{PG}(1,\eta^{\xi}_s)$ using efficient samplers.
For $i = 1, \ldots, n^{\xi}_s$, draw
\[
\omega^{\xi}_{s,i} \mid \eta^{\xi}_{s,i} \sim \mathrm{PG}(1,\, \eta^{\xi}_{s,i}).
\]

\noindent \cite{polson2013bayesian} provided efficient algorithms for simulating PG random variables.









\section{Simulation study settings}
\label{sec:sim_design}

\subsection{Candidate covariates}
The same ten candidate covariates were used in all three occupancy model structures considered: five 
continuous and five categorical (Table~\ref{data_sim_dist}). Categorical 
covariates were represented by treatment-coded dummy variables relative to their 
first level, so that the ten covariate groups correspond to 
$D_\gamma^\xi = 10$ inclusion indicators but $D_\beta^\xi = 14$ linear predictor 
parameters: covariate 7 contributes three dummies, covariates 8 and 10 two each, 
and covariates 6 and 9 one each. Inclusion indicators operate at the level of the 
covariate group, so all levels of a categorical covariate enter or leave the model 
together (Section 2.1). 

\begin{table}[H]
\centering
\begin{tabular}{ccc|ccc}
\hline
Variable & Range & Distribution & Variable & Range & Distribution \\
\hline
1 & $ (-1.73,1.73) $ & $\frac{\sqrt{3}}{2}\text{U}(-2,2) $ & 6 & $\{0,1\} $ & Bern$(0.8) $ \\
2 & $ (-1.73,1.73) $ & $ \frac{\sqrt{3}}{3}\text{U}(-3,3)$ & 7 & $\{1,2,3,4\} $ & Mu$(0.1,0.1,0.4,0.4) $ \\
3 & $ (-\infty, \infty) $ & $ \text{N}(0,1)$ & 8 & $ \{1,2,3\}$ & Mu$(0.3,0.3,0.4) $ \\
4 & $ (-\infty, \infty) $ & $  \text{N}(0,1)$ & 9 & $\{0,1\}  $ & Bern$(0.4) $ \\
5 & $(-\infty, \infty) $ & $ \text{N}(0,1)$ & 10 & $ \{1,2,3\}$ & Mu$(0.1,0.3, 0.6)$ \\
 \hline
\end{tabular}
\caption{Distributions of covariates in the simulated data. Covariates 1--5 are 
continuous and 6--10 categorical. Covariates 1 and 2 are scaled uniform variables 
with unit variance.}
\label{data_sim_dist}
\end{table}

\subsection{True variable importance (tVI)}
\label{sec:tvi}

True variable importance (tVI) quantifies the contribution of each covariate to
variation in the response, relative to the other covariates. Let
$\ell = 1,\ldots,D_\gamma^\xi$ index covariate groups, with group $\ell$
comprising the parameter set $\mathcal{I}_\ell$, so that
$\sum_\ell |\mathcal{I}_\ell| = D_\beta^\xi$. For a continuous covariate
$|\mathcal{I}_\ell| = 1$; for a categorical
covariate, $|\mathcal{I}_\ell| = L_\ell$, the number of dummy-coded parameters
relative to a reference level. The intercept is excluded throughout,
contributing no variance. Writing $i = 1,\ldots,n^\xi$ for the observational
units of component $\xi$, the linear predictor is
\begin{equation*}
    \eta_i = \sum_{\ell=1}^{D_\gamma^\xi} \sum_{j \in \mathcal{I}_\ell}
    X_{i,j}\,\beta_j ,
\end{equation*}
and a covariate is considered important if it explains a large proportion of the
variation in the log-odds across observational units. The variance of the linear
predictor is
\begin{align*}
\mathrm{Var}(\eta) &= \mathrm{Var}(X\beta) \\
&= \sum_{j} \beta_j^2\,\mathrm{Var}(X_j)
 + 2 \sum_{j > j'} \beta_j \beta_{j'}\,\mathrm{Cov}(X_j, X_{j'}).
\end{align*}
When the covariate groups are mutually independent the between-group cross-terms
vanish and the variance decomposes additively across groups,
$\mathrm{Var}(\eta) = \sum_\ell \mathrm{Var}_\ell$, where $\mathrm{Var}_\ell$
denotes the contribution of group $\ell$. For a continuous covariate this is
simply $\mathrm{Var}_\ell = \beta_\ell^2\,\mathrm{Var}(X_\ell)$. Variable
importance is then defined as the normalised contribution
\[
\mathrm{tVI}_\ell = \frac{\mathrm{Var}_\ell}{\sum_{m} \mathrm{Var}_{m}},
\]
which measures each group's contribution to variability in $\eta$ on the
log-odds scale, reflecting both effect size and covariate variability, and is
directly comparable across continuous and categorical covariates. Covariate
variances are computed empirically from the simulated covariates rather than
analytically from the distributions in Table~\ref{data_sim_dist}, so reported
values are subject to small sampling differences between replicates.

It remains to define $\mathrm{Var}_\ell$ for categorical covariates, whose dummy
variables are not independent and for which the within-group dependence must
therefore be retained. Let a categorical covariate group $\ell$ be represented
by dummy variables $Z_{ic}$, $c = 1,\ldots,L_\ell$, with coefficient vector
$\boldsymbol{\beta}_\ell = (\beta_{\ell 1},\ldots,\beta_{\ell L_\ell})^\top$.
Its contribution to the linear predictor is
\[
\eta_i^{(\ell)} = \sum_{c=1}^{L_\ell} Z_{ic}\,\beta_{\ell c},
\]
and its total variance contribution is
\[
\mathrm{Var}_\ell
= \mathrm{Var}\!\left( \sum_{c=1}^{L_{\ell}} Z_c \beta_{\ell c} \right)
= \boldsymbol{\beta}_\ell^\top \boldsymbol{\Sigma}_Z \boldsymbol{\beta}_\ell ,
\]
where $\boldsymbol{\Sigma}_Z = \mathrm{Var}(\boldsymbol{Z})$. We define the
covariance-aware variance contribution of dummy $c$ as
\[
\mathrm{Var}_{\ell c}
= \beta_{\ell c}^2\,\mathrm{Var}(Z_c)
+ \sum_{d \neq c} \beta_{\ell c}\beta_{\ell d}\,\mathrm{Cov}(Z_c, Z_d)
= \beta_{\ell c}\left(\boldsymbol{\Sigma}_Z \boldsymbol{\beta}_\ell\right)_c ,
\]
so that by construction $\sum_{c=1}^{C-1} \mathrm{Var}_{\ell c} =
\mathrm{Var}_\ell$. The dummy-level importance is placed on the same scale as the
group-level importances,
\[
\mathrm{tVI}_{\ell c} = \frac{\mathrm{Var}_{\ell c}}{\sum_{m} \mathrm{Var}_{m}},
\]
the denominator again running over all covariate groups, so that
$\sum_{c} \mathrm{tVI}_{\ell c} = \mathrm{tVI}_\ell$ and dummy-level importances
are directly comparable with those of continuous covariates. Group-level
importances order the covariates in the selection frequency figures, since
inclusion indicators operate at the level of the covariate group, whereas
dummy-level importances order the RMSE and $\mathrm{PCI}_0$ figures, which report
one entry per linear predictor parameter.

For multinomial dummy coding, $\boldsymbol{\Sigma}_Z = \mathrm{diag}(p) -
pp^\top$ with $p = (p_1,\ldots,p_{L_\ell})^\top$ the level probabilities, and the
above simplifies to
\[
\mathrm{Var}_{\ell c} = p_c\,\beta_{\ell c}\bigl(\beta_{\ell c} -
\bar{\beta}_\ell\bigr), \qquad
\bar{\beta}_\ell = \sum_{d} p_d \beta_{\ell d},
\]
so that $\mathrm{Var}_\ell$ is the variance of the level effect across the
distribution of levels, with the baseline coded as zero. This makes the
properties of the decomposition explicit. The group-level contribution
$\mathrm{Var}_\ell$ is invariant to the choice of baseline level, since altering
the reference level changes $\eta_i^{(\ell)}$ only by an additive constant. The
dummy-level allocation $\mathrm{Var}_{\ell c}$ is not invariant, as a different
baseline yields a different set of dummy variables and hence a different
partition of the same total, and should be read relative to the stated coding.
Furthermore, $\mathrm{Var}_{\ell c}$ is negative precisely when $\beta_{\ell c}$
lies strictly between $0$ and $\bar{\beta}_\ell$; it is a signed allocation of
the group total rather than a variance in its own right, and only
$\mathrm{Var}_\ell$ is guaranteed non-negative.

The formulation applies directly to the occupancy component $\psi$, whose
observational units are the sites. For the detection and demographic components
$p$, $\phi$ and $\zeta$, the units contributing to the likelihood are restricted
by the latent occupancy states (Section 2.1). We compute
$\mathrm{Var}(X_\ell)$ over the full covariate distribution rather than over
these restricted subsets, so that variable importance is a property of the
data-generating design and does not depend on a realised occupancy pattern; it
should be interpreted accordingly.

In the multi-species model, coefficients are species-specific and variable
importance is therefore computed per species and summarised across species by the
median. For a set of species $\mathcal{S}$, the group contribution
$\mathrm{Var}_\ell$ is replaced by
$\tilde{v}_\ell = \mathrm{median}_{s \in \mathcal{S}}\,
\mathrm{Var}_\ell(\boldsymbol{\beta}_s)$ and normalised as before, so that
$\mathrm{tVI}_\ell$ describes the contribution of the typical species in
$\mathcal{S}$ rather than the average contribution across the community. Because
non-zero coefficients were assigned to a randomly selected subset of species for
each linear predictor parameter, a covariate group with a non-zero effect for
fewer than half the species in $\mathcal{S}$ has a median contribution of exactly
zero. A reported $\mathrm{tVI}$ of zero therefore indicates that the majority of
species in the group are unaffected by that covariate, not that the covariate is
null: it may still have substantial effects for the minority of species that are
affected, and those species contribute to the selection frequencies reported for
it. Since the species groups have different coefficient matrices,
$\mathrm{tVI}$ is specific to the group of species considered.

\subsection{Performance metrics}
Performance was summarised by three quantities, computed across replicates for 
each design. Selection frequency is the percentage of replicates in which 
a covariate group was identified as active, that is, with posterior inclusion 
probability at least $0.5$ (the median probability model of 
Section 2.1). RMSE is the root mean square error of 
posterior means relative to the true coefficient, computed per linear predictor 
parameter and conditional on that parameter's group having been selected. 
$\mathrm{PCI}_0$ is the proportion of $95\%$ posterior credible intervals 
containing zero, again computed per parameter conditional on selection. For 
parameters whose true coefficient is zero, a low selection frequency and a high 
$\mathrm{PCI}_0$ are the desirable outcomes; for parameters with a non-zero 
coefficient, the reverse.

Posterior means are taken over iterations in which the covariate group is
included, so they estimate the coefficient conditional on inclusion. For the
multi-species model, these measures are computed for each species and
summarised by the median across species, separately for species with zero and
non-zero true effects; a species has a non-zero effect for a categorical
covariate if any of its levels has a non-zero coefficient.

\subsection{Single-species settings }
\label{sec:sim_single}
For the single-species, single-season static occupancy models (SSOM), data were generated for $M \in \{200, 500\}$ sites with 
$J \in \{2, 5\}$ sampling occasions per site. For the single-species, multiple-season dynamic occupancy models (SDOM), the same site and 
occasion configurations were used with $T \in \{5, 10\}$ survey periods. Each configuration was replicated 100 times.

For the high baseline setting we used
\begin{align*}
    \eta^{\psi}_{i}  &= 1.8 +0.4X_{i,1} + 0.5X_{i,3} -0.6X_{i,5} -0.7X_{i,6} + 0.25\text{I}(X_{i,8=2}) +0.65\text{I}(X_{i,8=3})\\
    \\
    \eta^{\phi}_{i}  &= 1.3 -0.4X_{i,1} + 0.87X_{i,2} + 0.5X_{i,3} -0.6X_{i,5} +0.7X_{i,6} - 0.75\text{I}(X_{i,7=2}) +0.1\text{I}(X_{i,7=3}) \\ &+0.2 \text{I}(X_{i,7=4}) - 0.33\text{I}(X_{i,{10}=2}) + 0.22\text{I}(X_{i,{10}=3}) \\
    \\
     \eta^{\zeta}_{i}  &= 1 -0.7X_{i,1} + 0.65X_{i,3} -0.33X_{i,4} -0.2X_{i,5} + 0.8X_{i,6} + 0.71\text{I}(X_{i,8=2}) -0.25\text{I}(X_{i,8=3}) \\ & + X_{i,9}
      \\
      \\
     \eta^{p}_{i}  &= 1.8 +  0.25X_{i,2} + 0.75X_{i,3} -0.1X_{i,5} - 0.2X_{i,6} + 0.84\text{I}(X_{i,7=2}) -0.05\text{I}(X_{i,7=3}) \\ &+0.12\text{I}(X_{i,7=4})- 0.75\text{I}(X_{i,{10}=2}) + 0.12\text{I}(X_{i,{10}=3}) \\
\end{align*}

For the low baseline setting the same coefficients were used with intercepts 
changed to $-0.25$, $-1$, $-1.5$ and $-0.25$ for $\psi$, $\phi$, $\zeta$ and $p$ 
respectively. Covariates with zero coefficients are therefore $2,4,7,9,10$ for 
$\psi$; $4,8,9$ for $\phi$; $2,7,10$ for $\zeta$; and $1,4,8,9$ for $p$. In the 
figures, these are the covariates to the right of the dotted vertical rule, for 
which selection frequency estimates the false positive rate; in the tables below, 
inclusion indicators marked with $^{*}$ denote the corresponding parameters.

\subsection{Multi-species setting (MSOM)}
\label{sec:sim_multiple}
Data were generated for a community of $N = 30$ species at $M \in \{200, 500\}$ 
sites with $J \in \{2, 5\}$ occasions. Species were divided at random in equal numbers into high and low baseline 
occupancy groups, with species-specific intercepts drawn as 
$\mathrm{logit}\{\mathrm{U}(0.6, 0.9)\}$ and 
$\mathrm{logit}\{\mathrm{U}(0.2, 0.5)\}$ respectively. The high baseline 
detection group was then formed by sampling eight species from the high occupancy 
group and seven from the low occupancy group, with detection intercepts drawn 
from the same two ranges. This stratified assignment guarantees that each 
detection group contains approximately equal numbers of species from each 
occupancy group, rather than achieving such balance only in expectation as 
independent assignment would. The realised cross-tabulation contains 8, 7, 7 and 
8 species in the four combinations of baseline occupancy and detection, so the 
two factors are close to orthogonal. The comparison between baseline groups for 
one component is therefore not confounded by the baseline probability of the 
other.

Species-level heterogeneity in covariate effects was introduced by selecting, for 
each linear predictor parameter independently, a random subset of 20 of the 30 
species to receive a non-zero coefficient, the remaining 10 receiving zero. 
Non-zero coefficients were drawn from the uniform distributions in 
Web Table~\ref{tab:msom_ranges}, and the realised values are given in 
Web Tables~\ref{tab:msom_betaz} and~\ref{tab:msom_betap}. Because subsets were drawn 
per parameter rather than per covariate group, a species has a non-zero effect on 
a categorical covariate group if any of that group's levels received a non-zero 
coefficient; consequently the number of species with no effect on a group is 
smaller for categorical than for continuous covariates, and is zero for covariates 
7 and 10. The consequences of this for the reporting of selection frequency and 
false positive rates are discussed in Web Appendix~\ref{subsec:msom_fpr}.

\begin{table}[H]
\centering
\begin{tabular}{clcc}
\hline
Covariate & Parameter & Occupancy ($\psi$) & Detection ($p$) \\
\hline
1  & V1  & $\mathrm{U}(0.30, 0.60)$   & $\mathrm{U}(0.15, 0.30)$ \\
2  & V2  & $\mathrm{U}(-0.50, -0.30)$ & $\mathrm{U}(-0.50, -0.30)$ \\
3  & V3  & $\mathrm{U}(0.20, 0.50)$   & $\mathrm{U}(0.35, 1.10)$ \\
4  & V4  & $\mathrm{U}(0.30, 0.60)$   & $\mathrm{U}(-0.60, -0.20)$ \\
5  & V5  & $\mathrm{U}(-0.90, -0.30)$ & $\mathrm{U}(0.05, 0.20)$ \\
6  & V6  & $\mathrm{U}(-1.05, -0.35)$ & $\mathrm{U}(-0.30, -0.10)$ \\
7  & V7  & $\mathrm{U}(0.25, 0.50)$   & $\mathrm{U}(-0.50, -0.25)$ \\
7  & V8  & $\mathrm{U}(-0.60, -0.30)$ & $\mathrm{U}(0.50, 1.00)$ \\
7  & V9  & $\mathrm{U}(0.25, 0.60)$   & $\mathrm{U}(0.05, 0.40)$ \\
8  & V10 & $\mathrm{U}(0.30, 0.70)$   & $\mathrm{U}(0.05, 0.30)$ \\
8  & V11 & $\mathrm{U}(-0.80, -0.20)$ & $\mathrm{U}(-0.80, -0.20)$ \\
9  & V12 & $\mathrm{U}(-1.00, -0.50)$ & $\mathrm{U}(0.50, 1.50)$ \\
10 & V13 & $\mathrm{U}(0.20, 0.50)$   & $\mathrm{U}(-0.50, -0.30)$ \\
10 & V14 & $\mathrm{U}(-0.60, -0.35)$ & $\mathrm{U}(0.35, 0.70)$ \\
\hline
\end{tabular}
\caption{Distributions from which non-zero species-specific coefficients were 
drawn in the MSOM. Parameters V1--V14 are the linear predictor parameters; 
covariates 7, 8 and 10 are categorical and contribute several parameters each, 
grouped under a single inclusion indicator.}
\label{tab:msom_ranges}
\end{table}

\begin{table}[H]
\centering
\begin{adjustbox}{max width=\textwidth}
\begin{tabular}{rlllllllllllllll}
  \toprule
Species & Int & V1 & V2 & V3 & V4 & V5 & V6 & V7 & V8 & V9 & V10 & V11 & V12 & V13 & V14 \\ 
  \midrule
  1 & -0.92 & -- & -0.48 & -- & 0.38 & -0.82 & -- & 0.40 & -0.56 & -- & -- & -- & -0.88 & 0.49 & -- \\ 
    2 & -0.98 & 0.46 & -0.42 & 0.32 & -- & -0.63 & -0.82 & 0.47 & -0.43 & 0.40 & -- & -0.48 & -0.92 & -- & -- \\ 
    3 & 1.16 & -- & -0.48 & 0.23 & 0.48 & -- & -0.43 & 0.28 & -- & 0.26 & 0.55 & -0.45 & -0.96 & -- & -0.36 \\ 
    4 & -1.30 & 0.52 & -0.30 & -- & 0.52 & -0.77 & -0.77 & 0.42 & -- & 0.37 & -- & -0.55 & -0.67 & 0.34 & -0.37 \\ 
    5 & 1.77 & -- & -0.45 & 0.41 & -- & -- & -- & 0.42 & -0.44 & 0.43 & -- & -- & -0.91 & 0.30 & -0.39 \\ 
    6 & 0.90 & 0.60 & -- & 0.47 & 0.56 & -0.36 & -1.04 & 0.38 & -- & 0.44 & 0.39 & -0.66 & -0.64 & 0.38 & -- \\ 
    7 & -0.15 & 0.37 & -0.49 & 0.28 & -- & -- & -0.52 & -- & -0.33 & 0.51 & 0.62 & -0.34 & -0.82 & 0.21 & -0.50 \\ 
    8 & -1.10 & -- & -- & 0.29 & 0.41 & -- & -0.60 & 0.36 & -0.53 & 0.29 & -- & -0.51 & -0.56 & 0.40 & -0.49 \\ 
    9 & -1.12 & 0.40 & -0.45 & 0.49 & 0.59 & -0.82 & -- & 0.45 & -0.44 & -- & 0.42 & -- & -- & -- & -0.47 \\ 
   10 & 0.82 & 0.46 & -0.38 & 0.44 & -- & -0.89 & -- & 0.39 & -0.52 & 0.39 & 0.57 & -- & -0.66 & 0.37 & -- \\ 
   11 & -0.27 & 0.31 & -- & -- & 0.33 & -- & -0.45 & 0.31 & -0.58 & 0.43 & 0.35 & -0.76 & -- & 0.26 & -0.49 \\ 
   12 & 0.73 & -- & -0.37 & -- & 0.47 & -0.60 & -0.79 & -- & -0.48 & 0.60 & 0.55 & -0.32 & -- & 0.29 & -0.47 \\ 
   13 & -0.48 & -- & -0.49 & 0.25 & 0.39 & -0.63 & -- & 0.31 & -- & 0.46 & 0.41 & -0.22 & -- & 0.49 & -- \\ 
   14 & -0.60 & 0.32 & -0.48 & -- & 0.58 & -- & -0.59 & -- & -0.50 & 0.51 & 0.35 & -- & -0.56 & -- & -- \\ 
   15 & -1.18 & 0.58 & -- & 0.31 & -- & -- & -0.94 & -- & -0.40 & 0.52 & -- & -0.21 & -- & -- & -- \\ 
   16 & 1.11 & -- & -0.37 & 0.48 & -- & -0.52 & -- & -- & -0.49 & 0.46 & 0.57 & -0.28 & -- & 0.44 & -0.47 \\ 
   17 & -0.37 & 0.59 & -0.48 & 0.31 & 0.32 & -0.47 & -0.50 & -- & -0.39 & -- & -- & -0.24 & -0.58 & -- & -0.57 \\ 
   18 & 0.60 & 0.31 & -- & 0.24 & -- & -0.38 & -1.04 & -- & -0.34 & -- & 0.59 & -0.35 & -0.52 & 0.41 & -0.51 \\ 
   19 & 0.72 & 0.37 & -0.40 & 0.32 & 0.58 & -0.87 & -- & -- & -0.55 & 0.45 & 0.30 & -0.31 & -0.69 & 0.20 & -- \\ 
   20 & 0.57 & -- & -0.48 & 0.45 & 0.45 & -0.63 & -0.98 & -- & -- & -- & 0.62 & -0.66 & -0.66 & -- & -0.49 \\ 
   21 & 0.75 & 0.34 & -- & 0.35 & -- & -0.66 & -0.96 & 0.31 & -0.58 & 0.55 & 0.35 & -- & -0.66 & -- & -0.45 \\ 
   22 & -0.74 & 0.31 & -- & -- & 0.41 & -0.48 & -0.81 & 0.49 & -- & 0.53 & -- & -- & -0.78 & 0.32 & -0.52 \\ 
   23 & 1.59 & 0.54 & -- & 0.34 & 0.38 & -- & -0.52 & 0.30 & -0.35 & -- & 0.44 & -0.45 & -0.75 & -- & -0.40 \\ 
   24 & 1.07 & 0.45 & -0.50 & 0.27 & -- & -0.76 & -0.58 & 0.48 & -0.31 & -- & 0.33 & -0.78 & -0.87 & 0.42 & -- \\ 
   25 & -1.31 & 0.57 & -- & -- & 0.59 & -- & -- & 0.29 & -0.52 & 0.27 & -- & -0.67 & -- & 0.37 & -0.58 \\ 
   26 & -0.78 & 0.40 & -- & -- & -- & -- & -0.40 & 0.35 & -- & 0.30 & 0.40 & -- & -0.80 & 0.38 & -- \\ 
   27 & 1.36 & -- & -0.40 & -- & 0.48 & -0.33 & -0.76 & -- & -0.55 & 0.36 & 0.62 & -- & -- & -- & -0.43 \\ 
   28 & -1.06 & 0.44 & -0.48 & 0.40 & 0.36 & -0.48 & -- & 0.40 & -- & -- & -- & -0.77 & -0.83 & 0.27 & -0.48 \\ 
   29 & 2.04 & 0.46 & -0.34 & 0.23 & 0.38 & -0.81 & -- & 0.46 & -- & -- & 0.54 & -0.53 & -- & 0.29 & -0.36 \\ 
   30 & 0.81 & -- & -0.44 & -- & 0.36 & -0.73 & -0.37 & 0.38 & -- & -- & 0.64 & -- & -- & 0.24 & -0.45 \\ 
   \bottomrule
\end{tabular}
\end{adjustbox}
\caption{Species-specific coefficients $\beta^{\psi}_s$ used to generate the MSOM
simulation data. Entries shown as -- are structural zeros, indicating that the
species has no effect on that parameter. Parameters V1--V14 are the linear
predictor parameters of Table~\ref{tab:msom_ranges}; V1--V5 correspond to the
five continuous covariates, V6 and V12 to the binary covariates, and
V7--V9, V10--V11 and V13--V14 to the levels of the three multi-level categorical
covariates. Non-zero values were drawn from the distributions in
Web Table~\ref{tab:msom_ranges}.}
\label{tab:msom_betaz}
\end{table}

\begin{table}[H]
\centering
\begin{adjustbox}{max width=\textwidth}
\begin{tabular}{rlllllllllllllll}
  \toprule
Species & Int & V1 & V2 & V3 & V4 & V5 & V6 & V7 & V8 & V9 & V10 & V11 & V12 & V13 & V14 \\ 
  \midrule
  1 & -0.40 & 0.19 & -0.42 & 0.54 & -0.34 & 0.20 & -0.19 & -0.42 & 0.53 & -- & -- & -0.61 & 0.63 & -- & 0.68 \\ 
    2 & 1.37 & 0.19 & -- & -- & -0.49 & 0.11 & -0.29 & -0.50 & -- & -- & 0.18 & -0.74 & 0.78 & -0.43 & 0.48 \\ 
    3 & -0.83 & 0.22 & -0.46 & 0.83 & -- & -- & -0.17 & -- & 0.86 & 0.05 & 0.19 & -0.61 & 1.02 & -0.40 & 0.52 \\ 
    4 & 2.10 & 0.24 & -0.38 & 0.88 & -0.53 & 0.07 & -0.27 & -- & -- & -- & 0.20 & -0.55 & 1.37 & -0.33 & -- \\ 
    5 & -0.11 & 0.16 & -0.43 & 0.56 & -0.56 & -- & -- & -0.26 & 0.69 & 0.23 & 0.13 & -0.67 & -- & -0.49 & 0.64 \\ 
    6 & 1.06 & -- & -- & 0.63 & -0.28 & 0.16 & -0.21 & -0.49 & 0.85 & 0.23 & -- & -- & 0.64 & -0.35 & 0.67 \\ 
    7 & -0.21 & 0.22 & -0.31 & -- & -0.24 & -- & -- & -0.28 & 0.62 & 0.38 & 0.12 & -0.48 & 0.56 & -0.35 & -- \\ 
    8 & -0.08 & 0.17 & -0.35 & -- & -0.37 & 0.19 & -0.21 & -0.32 & 0.91 & 0.13 & 0.27 & -0.63 & 0.95 & -0.49 & 0.68 \\ 
    9 & 0.99 & 0.15 & -- & 0.48 & -0.50 & -- & -0.12 & -0.42 & 0.59 & -- & 0.25 & -- & 0.88 & -0.40 & 0.56 \\ 
   10 & 1.54 & 0.27 & -- & 0.52 & -0.23 & 0.15 & -0.21 & -- & 0.97 & 0.09 & 0.20 & -0.76 & 0.96 & -- & 0.49 \\ 
   11 & -0.76 & 0.24 & -0.36 & 0.49 & -- & 0.13 & -- & -- & -- & -- & 0.22 & -- & 1.12 & -0.38 & 0.65 \\ 
   12 & -0.16 & -- & -0.50 & 0.57 & -0.43 & 0.11 & -0.27 & -- & -- & -- & 0.07 & -0.72 & 0.58 & -0.43 & -- \\ 
   13 & -0.31 & -- & -- & -- & -0.25 & 0.10 & -0.10 & -0.27 & 0.75 & 0.17 & 0.20 & -- & 0.71 & -- & 0.65 \\ 
   14 & -1.09 & 0.28 & -- & -- & -0.48 & 0.07 & -- & -0.43 & -- & -- & -- & -- & -- & -- & -- \\ 
   15 & 0.89 & -- & -- & 0.88 & -- & 0.08 & -0.17 & -0.26 & -- & -- & 0.21 & -0.55 & -- & -0.39 & 0.68 \\ 
   16 & 0.67 & -- & -0.46 & -- & -- & 0.17 & -0.18 & -0.44 & 0.70 & 0.34 & 0.19 & -0.26 & -- & -0.39 & 0.37 \\ 
   17 & 0.43 & 0.28 & -0.33 & 0.40 & -- & 0.14 & -- & -0.46 & 0.58 & -- & 0.13 & -0.74 & -- & -- & 0.42 \\ 
   18 & 1.05 & -- & -0.49 & 0.65 & -0.31 & 0.11 & -0.23 & -- & 0.98 & 0.31 & -- & -- & 1.35 & -- & -- \\ 
   19 & 0.91 & 0.20 & -0.40 & 0.48 & -0.55 & 0.12 & -- & -0.42 & 0.83 & 0.32 & -- & -0.51 & 0.82 & -- & 0.67 \\ 
   20 & 1.76 & 0.26 & -- & -- & -0.45 & -- & -0.25 & -0.29 & 0.59 & 0.34 & 0.26 & -- & -- & -0.47 & 0.68 \\ 
   21 & -0.37 & 0.18 & -0.46 & 0.38 & -- & -- & -- & -- & 0.53 & 0.25 & 0.23 & -- & 0.61 & -0.45 & -- \\ 
   22 & 0.76 & 0.28 & -- & 0.76 & -0.27 & -- & -- & -0.38 & -- & 0.32 & -- & -0.56 & -- & -- & 0.43 \\ 
   23 & -1.32 & -- & -- & 0.74 & -- & 0.11 & -0.11 & -0.28 & 0.76 & 0.20 & -- & -0.35 & -- & -0.41 & 0.63 \\ 
   24 & 0.62 & -- & -0.39 & -- & -0.21 & -- & -0.29 & -- & 0.99 & 0.07 & 0.27 & -0.25 & 0.96 & -0.39 & -- \\ 
   25 & -0.33 & 0.18 & -0.36 & 0.71 & -0.33 & 0.12 & -0.13 & -- & -- & 0.36 & -- & -- & 0.62 & -0.48 & 0.64 \\ 
   26 & -1.22 & 0.24 & -0.33 & 0.55 & -- & 0.10 & -0.18 & -0.26 & 0.81 & 0.39 & 0.21 & -- & 0.68 & -0.45 & -- \\ 
   27 & 2.11 & -- & -0.41 & -- & -- & -- & -- & -0.48 & -- & 0.16 & 0.24 & -0.61 & 1.36 & -- & 0.35 \\ 
   28 & 1.31 & 0.20 & -0.37 & -- & -0.21 & 0.08 & -0.11 & -0.46 & 0.81 & 0.32 & -- & -0.42 & -- & -0.49 & 0.49 \\ 
   29 & -0.23 & -- & -0.43 & 1.06 & -- & 0.13 & -0.27 & -0.36 & -- & 0.13 & 0.06 & -0.30 & 0.87 & -0.41 & -- \\ 
   30 & -0.75 & 0.28 & -0.31 & 0.38 & -0.39 & -- & -- & -- & 0.57 & -- & -- & -0.67 & -- & -- & -- \\ 
   \bottomrule
\end{tabular}
\end{adjustbox}
\caption{Species-specific coefficients $\beta^{p}_s$ used to generate the MSOM
simulation data. Entries shown as -- are structural zeros, indicating that the
species has no effect on that parameter. Parameters V1--V14 are the linear
predictor parameters of Table~\ref{tab:msom_ranges}; V1--V5 correspond to the
five continuous covariates, V6 and V12 to the binary covariates, and
V7--V9, V10--V11 and V13--V14 to the levels of the three multi-level categorical
covariates. Non-zero values were drawn from the distributions in
Web Table~\ref{tab:msom_ranges}.}
\label{tab:msom_betap}
\end{table}

\section{Simulation results}

Detailed results for every model, model component, sampling design and baseline
regime are provided in the file \texttt{simulation\_results.csv}, which reports,
for each covariate group and linear predictor parameter, the selection frequency,
the interquartile range of the posterior inclusion probability, and the root mean
square error, coverage and $\mathrm{PCI}_0$ defined in
Section~\ref{sec:sim_design}, together with the number of replicates on which
each estimation measure is based. For the multi-species model, results are given
separately for species with zero and non-zero true effects as medians across
species, and recovery of the community-level means is reported as bias, root
mean square error and coverage. A data dictionary describing every column
accompanies the file.

\subsection{Single-species, single season static occupancy model (SSOM)}
\label{subsec:sim_SSOM}

\begin{figure}[H]
\centering
\includegraphics[width=\textwidth]{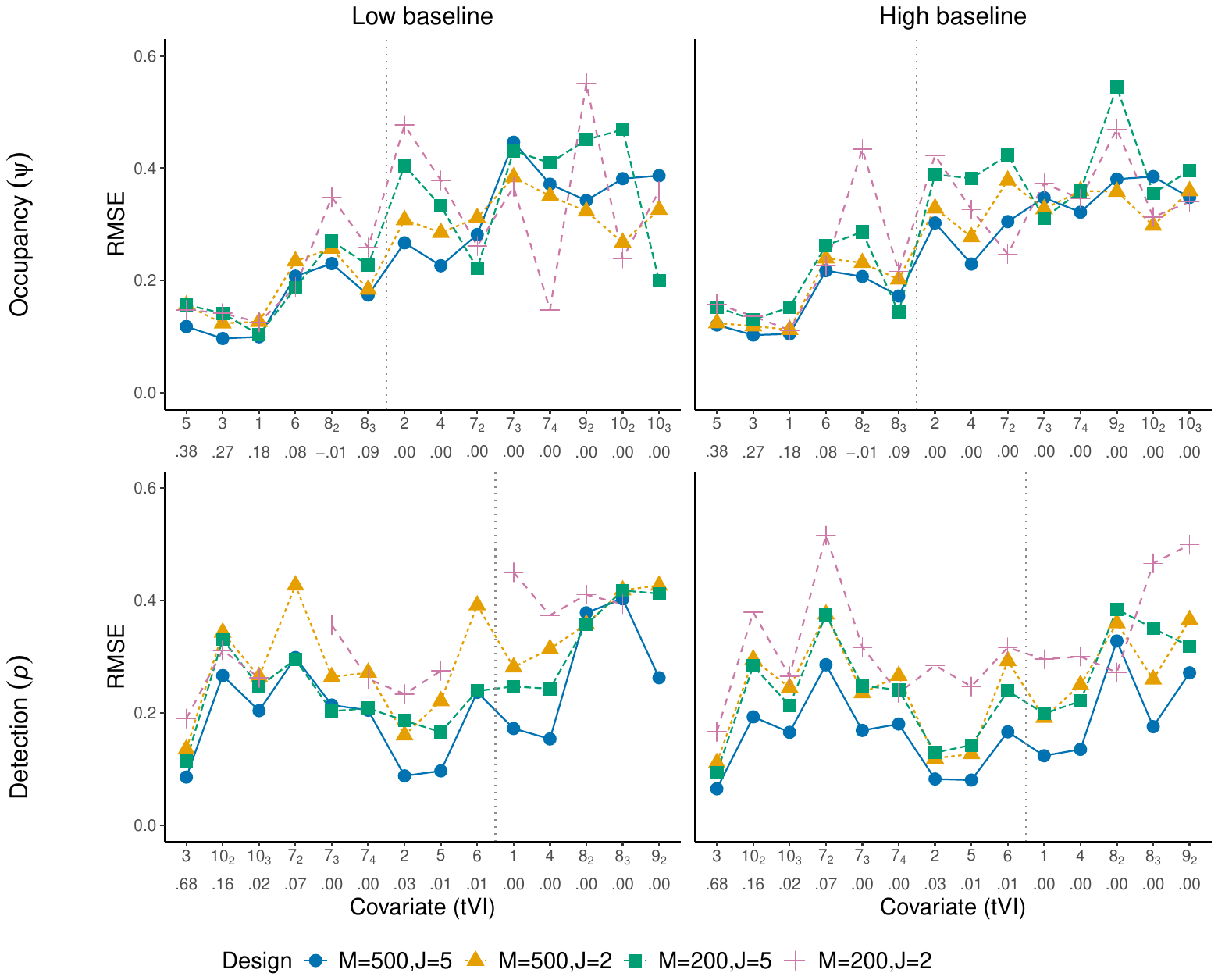}
\caption{Root mean square error (RMSE) for the occupancy ($\psi$, top row) and 
detection ($p$, bottom row) components of the single-species single-season 
occupancy model, conditional on posterior inclusion probability $\geq 0.5$. 
Columns correspond to low (left) and high (right) baseline probability regimes. 
Colour, plotting symbol and line type distinguish sample size configurations, 
with $M$ sites and $J$ sampling occasions per site. Covariates are labelled by 
number, with true variable importance (tVI) shown beneath, and are ordered by 
decreasing tVI; because tVI is component-specific, the ordering differs between 
rows. Entries are reported at the level of the individual linear predictor 
parameter, so that the levels of a categorical covariate appear separately; the 
corresponding dummy-level tVI is a signed allocation of the covariate group's 
total contribution and may be negative (Web Appendix~\ref{sec:tvi}). The dotted 
vertical rule separates covariates with non-zero effects from null covariates, 
for which RMSE is computed only over the replicates in which they were 
spuriously selected.}
\label{fig:SOM_RMSE}
\end{figure}

\begin{figure}[H]
\centering
\includegraphics[width=\textwidth]{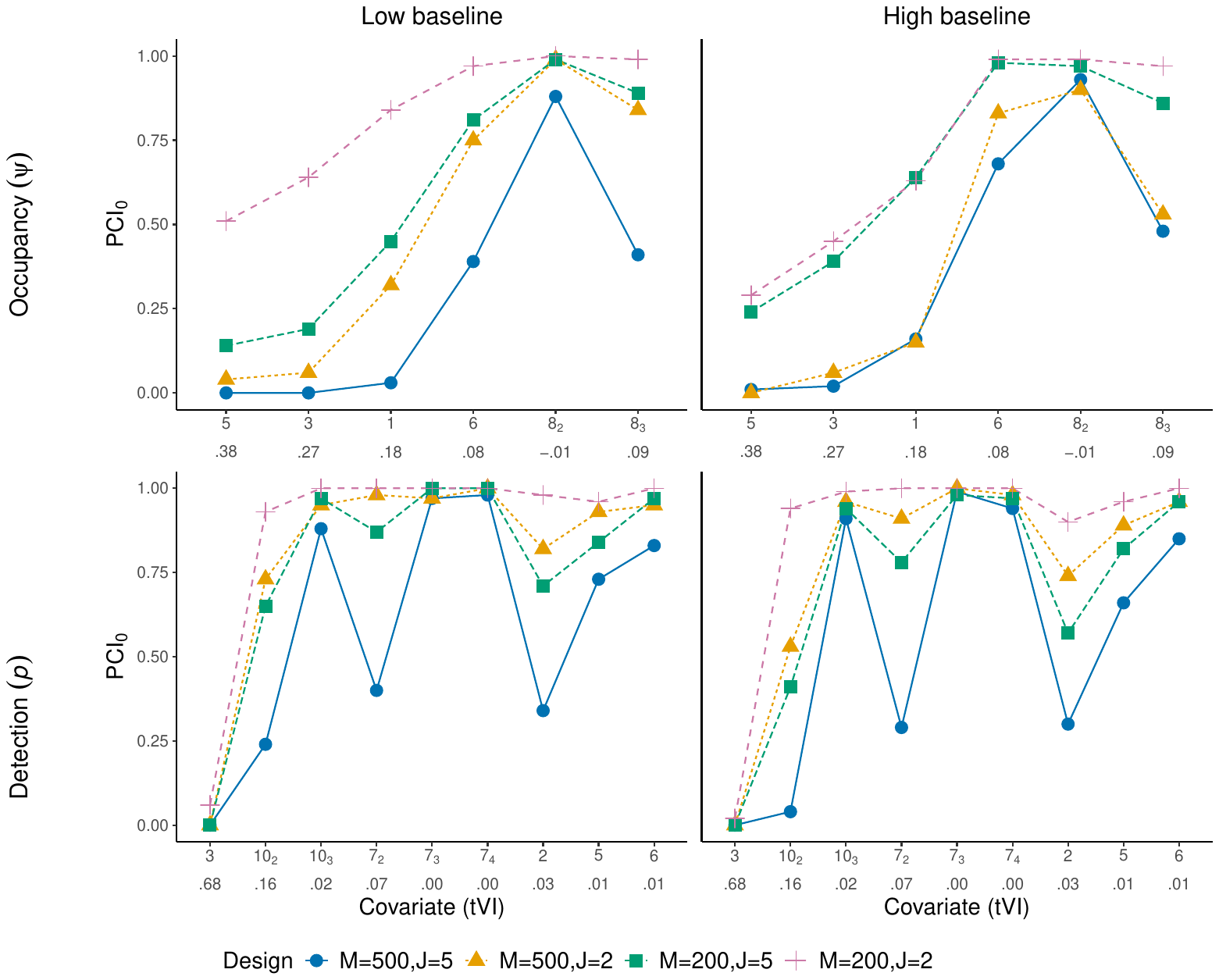}
\caption{Proportion of $95\%$ posterior credible intervals containing zero ($\mathrm{PCI}_0$), conditional on posterior inclusion probability $\geq 0.5$ for the occupancy ($\psi$, top row) and 
detection ($p$, bottom row) components of the single-species single-season 
occupancy model. 
Columns correspond to low (left) and high (right) baseline probability regimes. 
Colour, plotting symbol and line type distinguish sample size configurations, 
with $M$ sites and $J$ sampling occasions per site. Covariates are labelled by 
number, with true variable importance (tVI) shown beneath, and are ordered by 
decreasing tVI; because tVI is component-specific, the ordering differs between 
rows. Entries are reported at the level of the individual linear predictor 
parameter, so that the levels of a categorical covariate appear separately; the 
corresponding dummy-level tVI is a signed allocation of the covariate group's 
total contribution and may be negative (Web Appendix~\ref{sec:tvi}). }
\label{fig:SOM_PCI0}
\end{figure}

\subsection{Single-species, multiple season dynamic occupancy model (SDOM)}

\begin{figure}[H]
\centering
\includegraphics[width=0.85\textwidth,height=0.78\textheight,keepaspectratio]{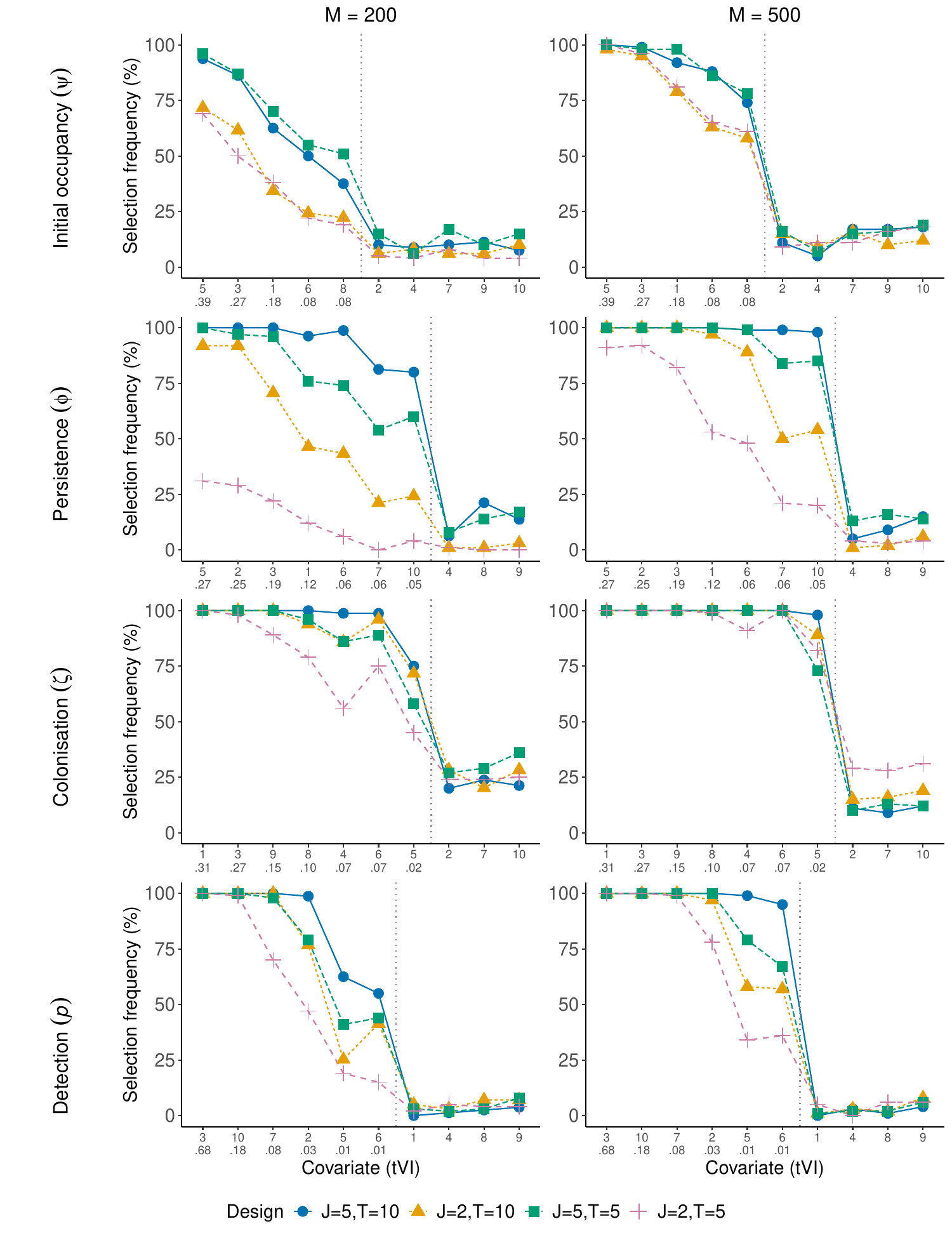}
\caption{Selection frequency for the initial occupancy ($\psi$), persistence 
($\phi$), colonisation ($\zeta$) and detection ($p$) components of the 
single-species dynamic occupancy model under the low baseline probability 
regime. Rows correspond to model components and columns to the number of sites, 
$M = 200$ (left) and $M = 500$ (right); colour, plotting symbol and line type 
distinguish the number of sampling occasions per site ($J$) and survey periods 
($T$). All panels share a common vertical scale. Definitions and labelling 
conventions are as in Figure 1.}
\label{fig:SDOM_PIP_low}
\end{figure}

\begin{figure}[H]
\centering
\includegraphics[width=0.75\textwidth]{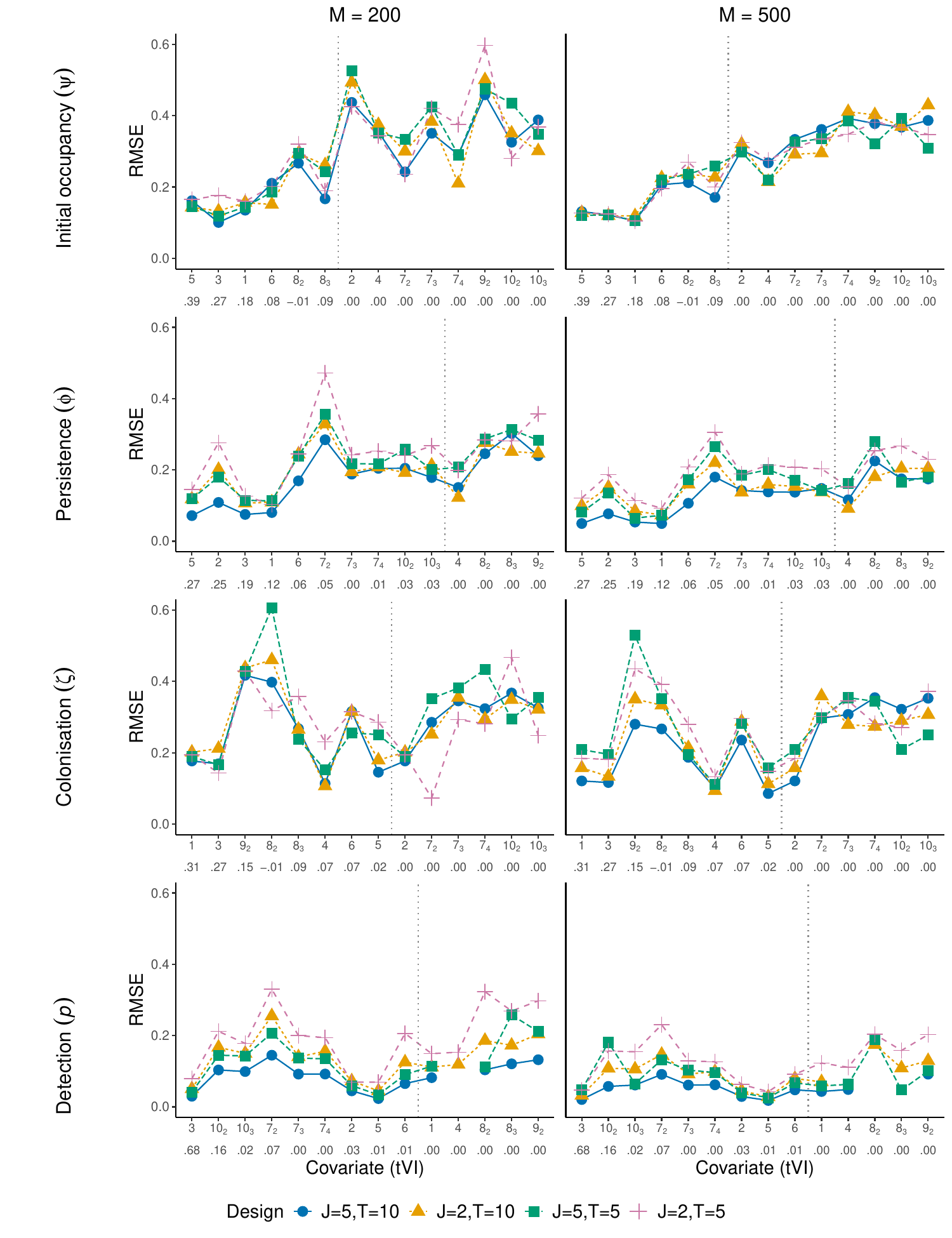}
\caption{Root mean square error (RMSE) for initial occupancy ($\psi$), persistence 
($\phi$), colonisation ($\zeta$) and detection ($p$) components of the 
single-species dynamic occupancy model under the high baseline probability 
regime, conditional on posterior inclusion probability $\geq 0.5$. Rows correspond to model components and columns to the number of sites, 
$M = 200$ (left) and $M = 500$ (right); colour, plotting symbol and line type 
distinguish the number of sampling occasions per site ($J$) and survey periods 
($T$). Covariates are labelled by 
number, with true variable importance (tVI) shown beneath, and are ordered by 
decreasing tVI; because tVI is component-specific, the ordering differs between 
rows. Entries are reported at the level of the individual linear predictor 
parameter, so that the levels of a categorical covariate appear separately; the 
corresponding dummy-level tVI is a signed allocation of the covariate group's 
total contribution and may be negative (Web Appendix~\ref{sec:tvi}). The dotted 
vertical rule separates covariates with non-zero effects from null covariates, 
for which RMSE is computed only over the replicates in which they were 
spuriously selected.}
\label{fig:SDOM_rmse_high}
\end{figure}

\begin{figure}[H]
\centering
\includegraphics[width=0.75\textwidth]{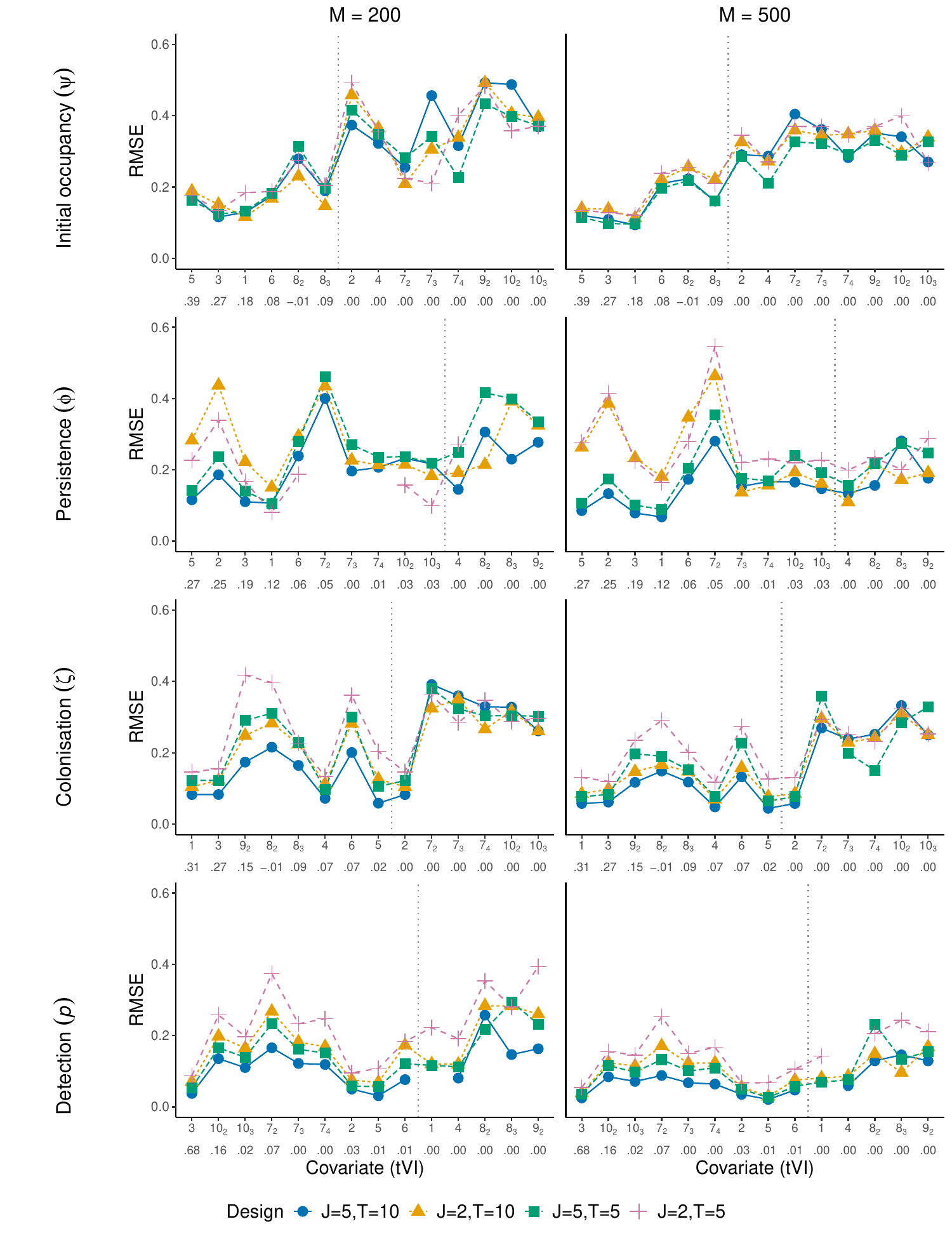}
\caption{Root mean square error (RMSE) for initial occupancy ($\psi$), persistence 
($\phi$), colonisation ($\zeta$) and detection ($p$) components of the 
single-species dynamic occupancy model under the low baseline probability 
regime, conditional on posterior inclusion probability $\geq 0.5$. Rows correspond to model components and columns to the number of sites, 
$M = 200$ (left) and $M = 500$ (right); colour, plotting symbol and line type 
distinguish the number of sampling occasions per site ($J$) and survey periods 
($T$). Covariates are labelled by 
number, with true variable importance (tVI) shown beneath, and are ordered by 
decreasing tVI; because tVI is component-specific, the ordering differs between 
rows. Entries are reported at the level of the individual linear predictor 
parameter, so that the levels of a categorical covariate appear separately; the 
corresponding dummy-level tVI is a signed allocation of the covariate group's 
total contribution and may be negative (Web Appendix~\ref{sec:tvi}). The dotted 
vertical rule separates covariates with non-zero effects from null covariates, 
for which RMSE is computed only over the replicates in which they were 
spuriously selected.}
\label{fig:SDOM_rmse_low}
\end{figure}

\begin{figure}[H]
\centering
\includegraphics[width=0.75\textwidth]{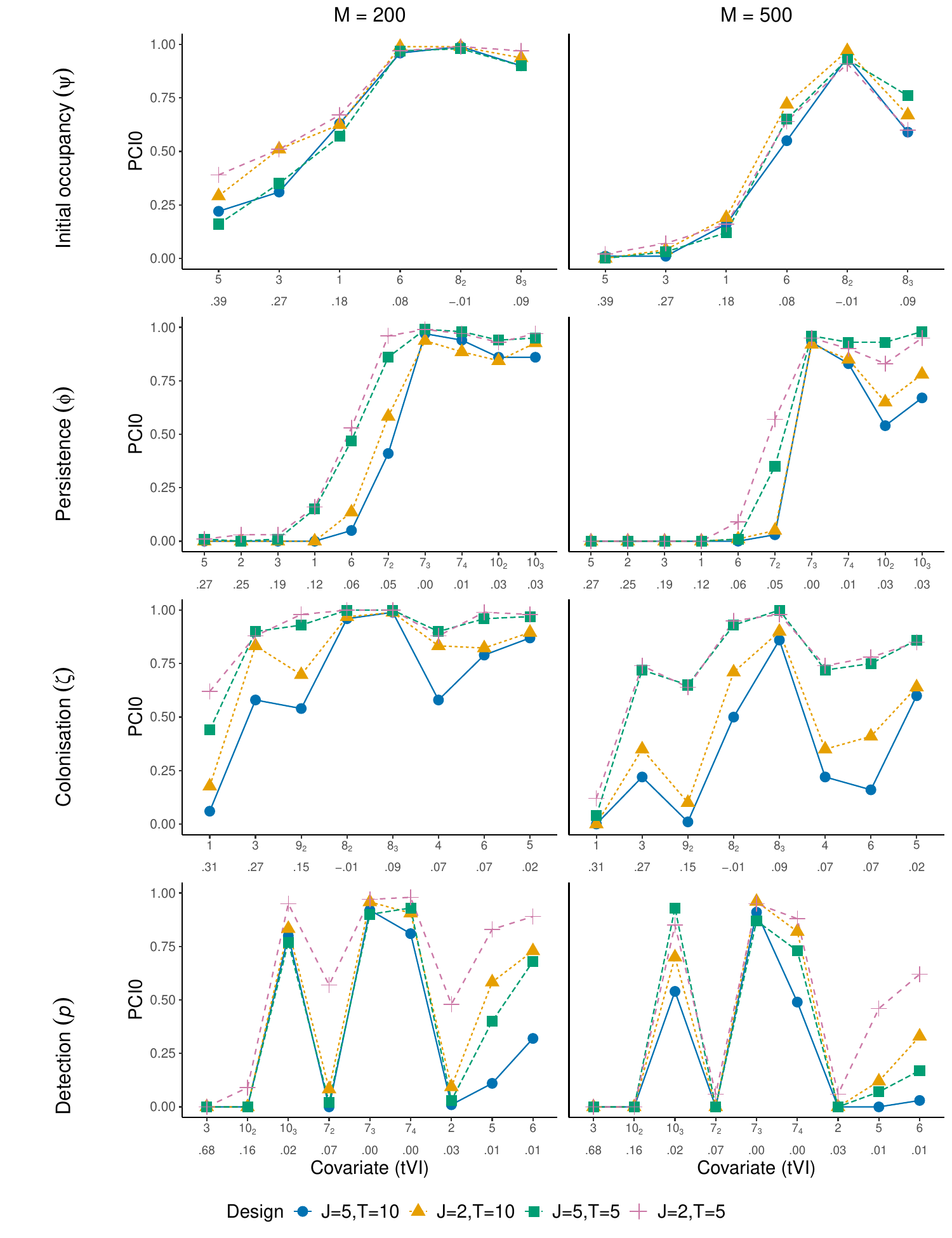}
\caption{Proportion of $95\%$ posterior credible intervals containing zero ($\mathrm{PCI}_0$), conditional on posterior inclusion probability $\geq 0.5$ for initial occupancy ($\psi$), persistence 
($\phi$), colonisation ($\zeta$) and detection ($p$) components of the 
single-species dynamic occupancy model under the high baseline probability 
regime. Rows correspond to model components and columns to the number of sites, 
$M = 200$ (left) and $M = 500$ (right); colour, plotting symbol and line type 
distinguish the number of sampling occasions per site ($J$) and survey periods 
($T$). Covariates are labelled by 
number, with true variable importance (tVI) shown beneath, and are ordered by 
decreasing tVI; because tVI is component-specific, the ordering differs between 
rows. Entries are reported at the level of the individual linear predictor 
parameter, so that the levels of a categorical covariate appear separately; the 
corresponding dummy-level tVI is a signed allocation of the covariate group's 
total contribution and may be negative (Web Appendix~\ref{sec:tvi}). The dotted 
vertical rule separates covariates with non-zero effects from null covariates, 
for which RMSE is computed only over the replicates in which they were 
spuriously selected.}
\label{fig:SDOM_pci0_high}
\end{figure}

\begin{figure}[H]
\centering
\includegraphics[width=0.75\textwidth]{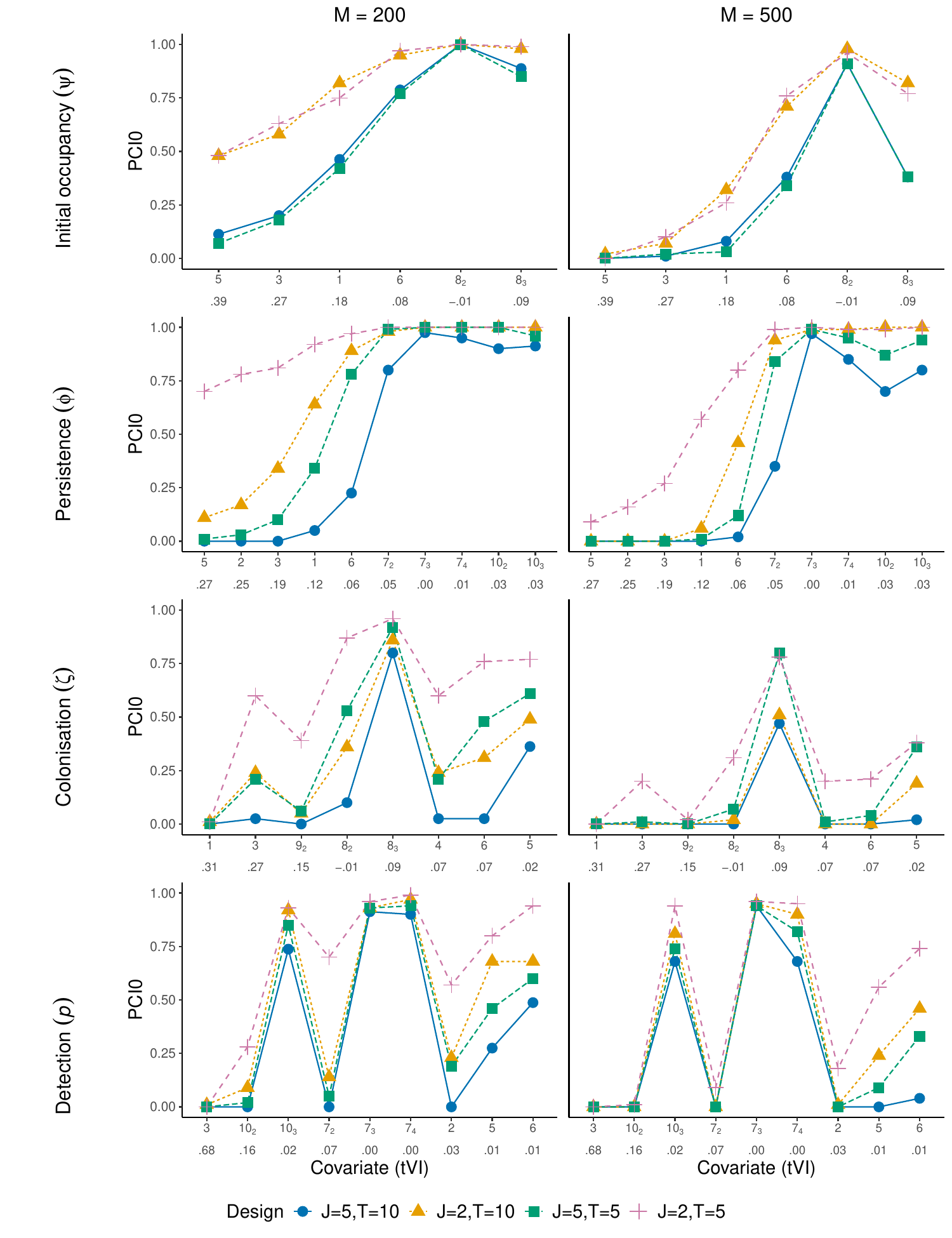}
\caption{Proportion of $95\%$ posterior credible intervals containing zero ($\mathrm{PCI}_0$), conditional on posterior inclusion probability $\geq 0.5$ for initial occupancy ($\psi$), persistence 
($\phi$), colonisation ($\zeta$) and detection ($p$) components of the 
single-species dynamic occupancy model under the low baseline probability 
regime. Rows correspond to model components and columns to the number of sites, 
$M = 200$ (left) and $M = 500$ (right); colour, plotting symbol and line type 
distinguish the number of sampling occasions per site ($J$) and survey periods 
($T$). Covariates are labelled by 
number, with true variable importance (tVI) shown beneath, and are ordered by 
decreasing tVI; because tVI is component-specific, the ordering differs between 
rows. Entries are reported at the level of the individual linear predictor 
parameter, so that the levels of a categorical covariate appear separately; the 
corresponding dummy-level tVI is a signed allocation of the covariate group's 
total contribution and may be negative (Web Appendix~\ref{sec:tvi}). The dotted 
vertical rule separates covariates with non-zero effects from null covariates, 
for which RMSE is computed only over the replicates in which they were 
spuriously selected.}
\label{fig:SDOM_pci0_low}
\end{figure}

\subsection{Multiple-species, single season static occupancy model (MSOM)}
\label{sec:msom}

\begin{figure}[H]
\centering
\includegraphics[width=0.9\textwidth]{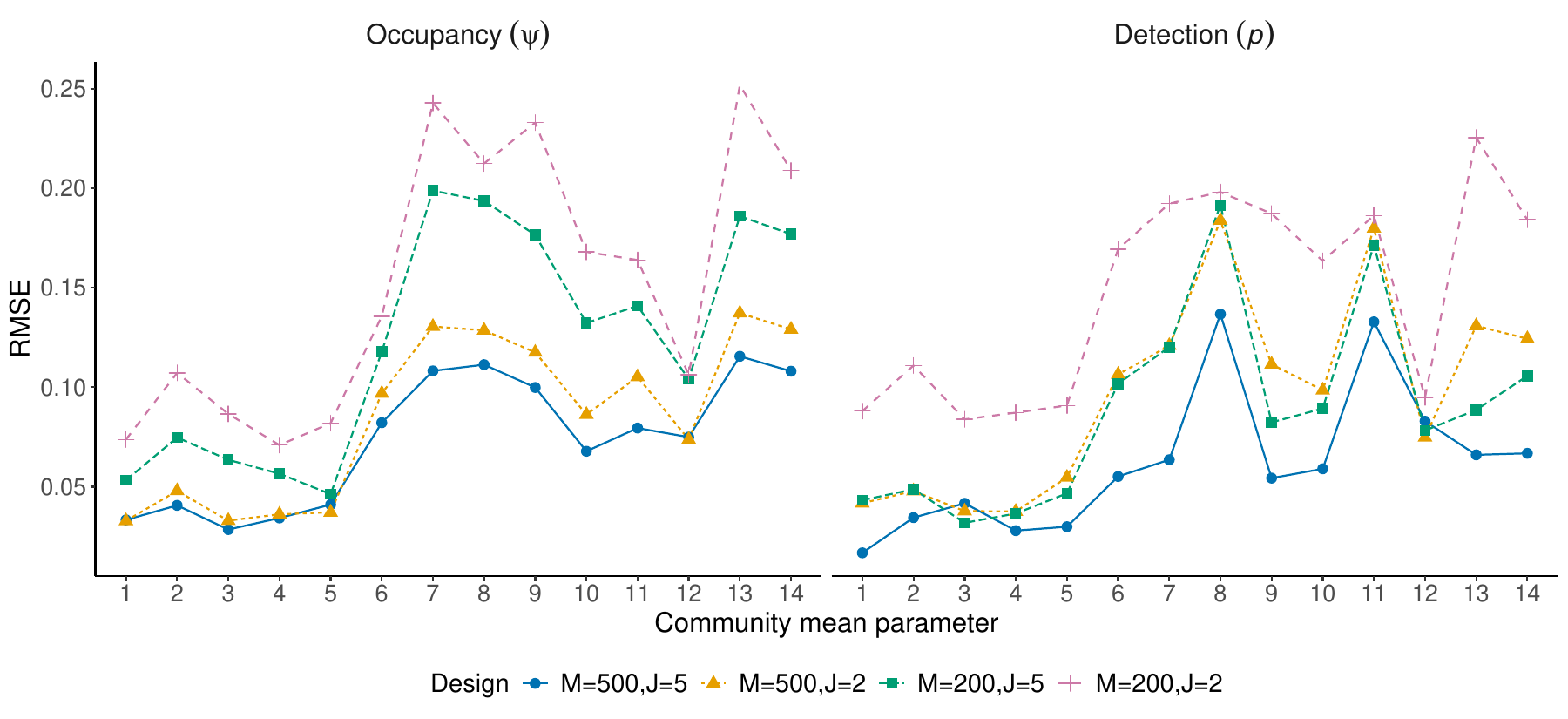}
\caption{Root mean square error (RMSE) of the posterior mean of the
community-level mean coefficients $\alpha^{\xi}$ for occupancy ($\psi$, left)
and detection ($p$, right) in the multi-species model, under the four sampling
designs, computed over all replicates. The true value of each community mean is
the mean of the species-specific coefficients over species for which the
corresponding covariate group has a non-zero effect; intercepts are omitted.
Parameters are numbered as in Web Table~\ref{tab:msom_ranges}: 1--5 correspond
to the continuous covariates 1--5, 6 and 12 to the binary covariates 6 and 9,
and 7--9, 10--11 and 13--14 to the non-reference levels of the categorical
covariates 7, 8 and 10. }
\label{fig:comm_mean_rmse}
\label{fig:MSOM_comm_mean}
\end{figure}

The community-level mean $\alpha^\xi_j$ is informed only by species for which the corresponding covariate group is included ($\gamma^\xi_{s,\ell}=1$). We therefore define the true community mean for parameter $j$ as the mean of $\beta^\xi_{s,j}$ over species for which group $g(j)$ has a non-zero effect. For a categorical covariate, a species counts as affected if any of its levels has a non-zero coefficient, so the true mean includes species whose coefficient for a particular level is zero. Because these species tend to have weaker effects for the group and are selected less often, posterior community means for categorical parameters lie between this target and the mean of the non-zero coefficients, and their bias is mostly away from zero (Web Figure~\ref{fig:MSOM_comm_mean}). Weighting the true coefficients by species' posterior inclusion probabilities reproduces the estimates closely (within 0.015 for detection and 0.04 for occupancy at $M=500$, $J=5$), indicating that this reflects the definition of the target rather than estimation error.

\begin{figure}[H]
\centering
\includegraphics[width=\textwidth]{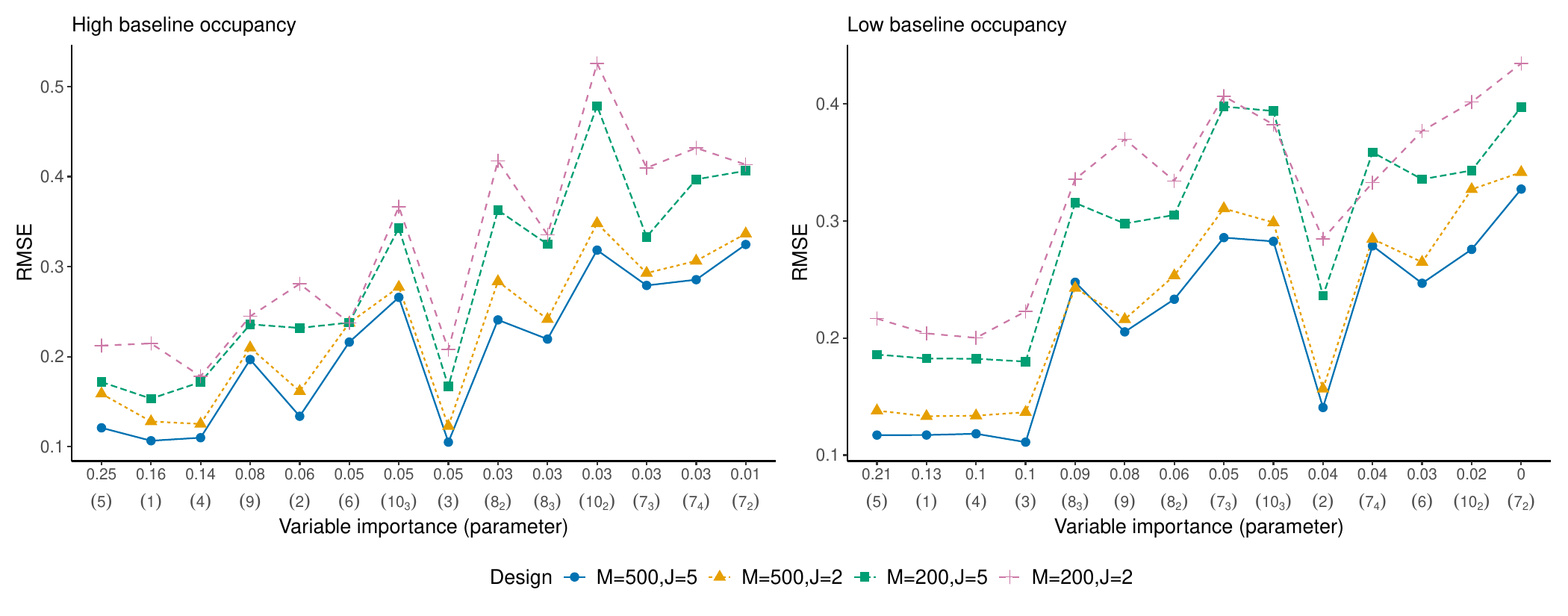}
\caption{Root mean square error (RMSE) of the posterior mean of species-specific
occupancy coefficients in the multi-species model, for species with high (left)
and low (right) baseline occupancy, under the four sampling designs. For each
species, RMSE is computed over the replicates in which the corresponding
covariate group was selected (posterior inclusion probability $\geq 0.5$), and
the median across species with a non-zero true coefficient is shown. Parameters
are ordered by decreasing dummy-level true variable importance (tVI), shown
above each parameter label; subscripts denote levels of categorical covariates
relative to the reference level. tVI is computed for the species in each panel
(Web Appendix~\ref{sec:tvi}).}
\label{fig:MSOM_rmse_psi}
\end{figure}

\begin{figure}[H]
\centering
\includegraphics[width=\textwidth]{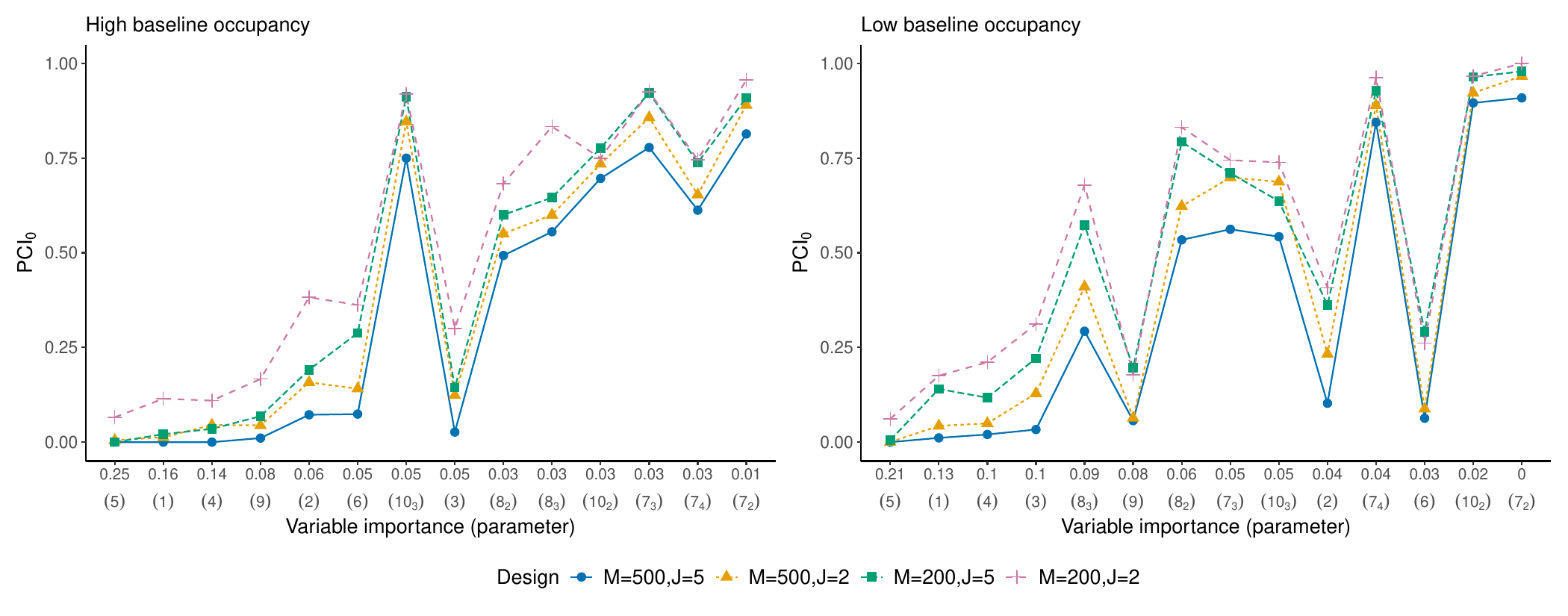}
\caption{Proportion of $95\%$ posterior credible intervals containing zero
($\mathrm{PCI}_0$) for species-specific occupancy coefficients in the
multi-species model, for species with high (left) and low (right) baseline
occupancy, under the four sampling designs. For each species, $\mathrm{PCI}_0$
is computed over the replicates in which the corresponding covariate group was
selected, and the median across species with a non-zero true coefficient is
shown; lower values indicate that selected effects are more often distinguished
from zero. Parameters are ordered and labelled as in Web
Figure~\ref{fig:MSOM_rmse_psi}.}
\label{fig:MSOM_psi_pcio}
\end{figure}

\begin{figure}[H]
\centering
\includegraphics[width=\textwidth]{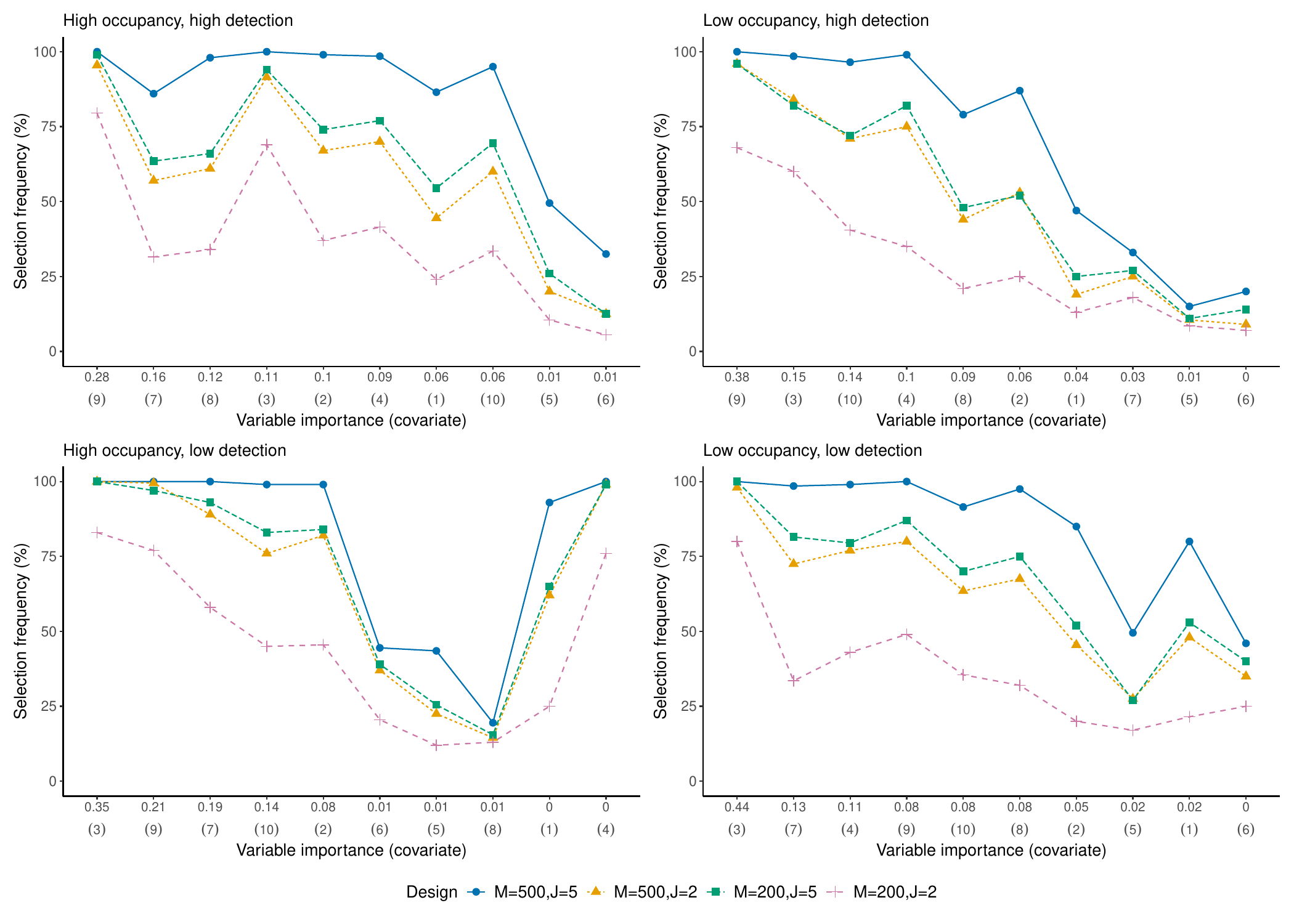}
\caption{Selection frequency (percentage of replicates with posterior inclusion
probability $\geq 0.5$) of covariate groups for species-specific detection in
the multi-species model, for the four combinations of baseline occupancy and
baseline detection, under the four sampling designs. Each point is the median
across species for which the covariate has a non-zero effect. Covariates are
ordered by decreasing group-level true variable importance (tVI), shown above
each covariate label and computed for the species in each panel; false positive
rates are reported in Web Table~\ref{tab:msom_fpr}.}
\label{fig:MSOM_sel_p}
\end{figure}

\begin{figure}[H]
\centering
\includegraphics[width=\textwidth]{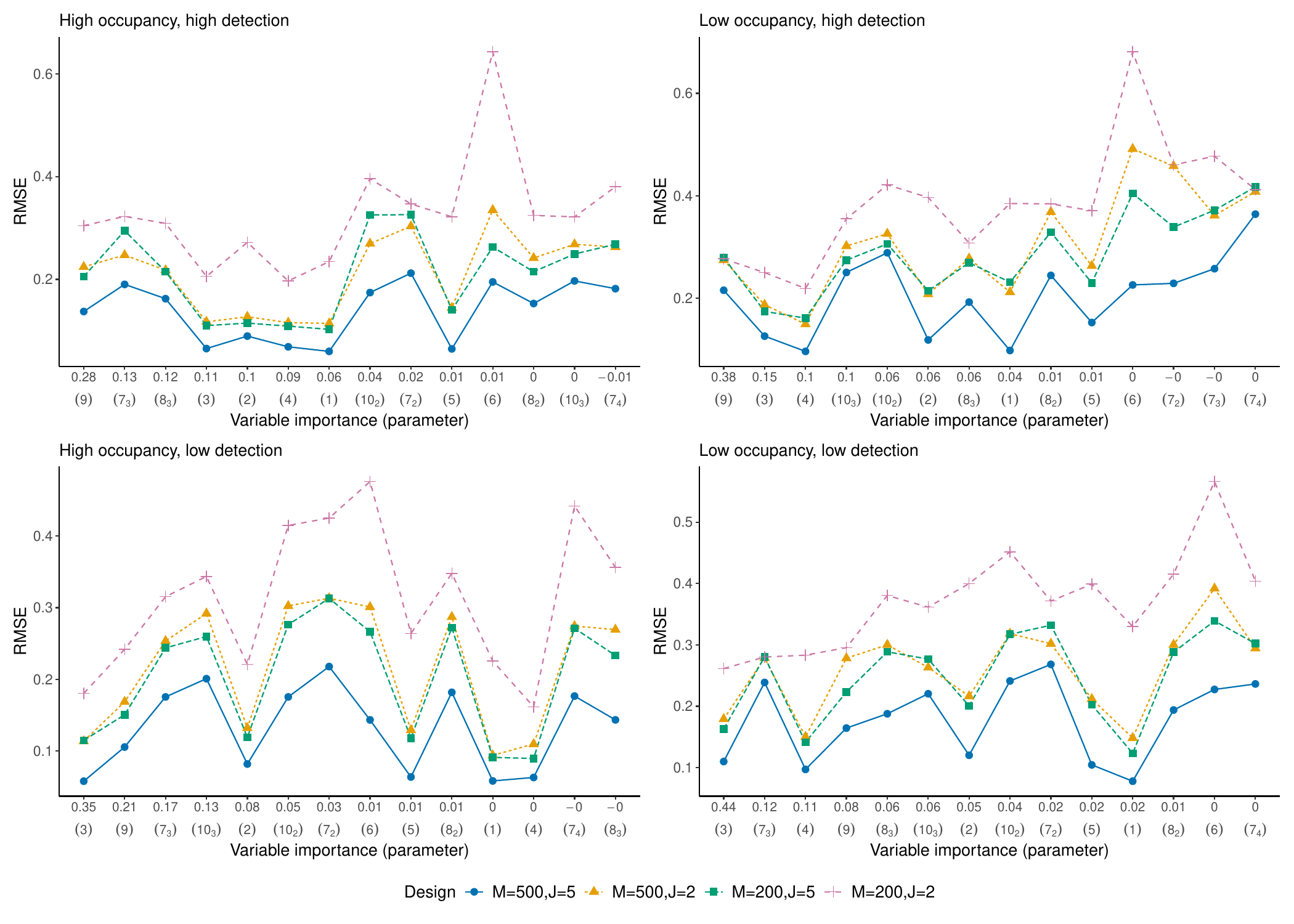}
\caption{Root mean square error (RMSE) of the posterior mean of species-specific
detection coefficients in the multi-species model, for the four combinations of
baseline occupancy and baseline detection, under the four sampling designs. For
each species, RMSE is computed over the replicates in which the corresponding
covariate group was selected, and the median across species with a non-zero
true coefficient is shown. Parameters are ordered by decreasing dummy-level true
variable importance (tVI), shown above each parameter label and computed for the
species in each panel; subscripts denote levels of categorical covariates.}
\label{fig:MSOM_rmse_p}
\end{figure}

\begin{figure}[H]
\centering
\includegraphics[width=\textwidth]{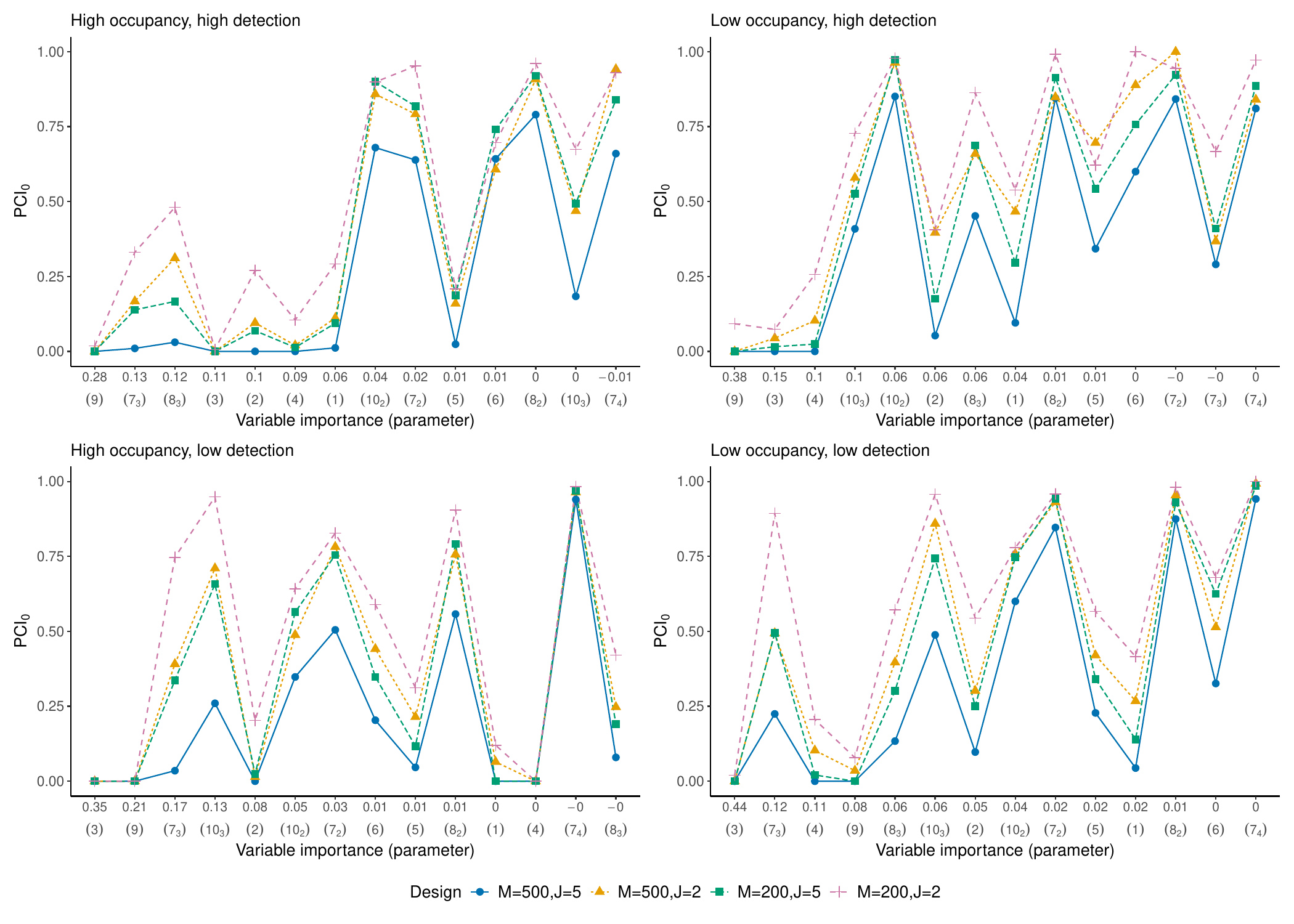}
\caption{Proportion of $95\%$ posterior credible intervals containing zero
($\mathrm{PCI}_0$) for species-specific detection coefficients in the
multi-species model, for the four combinations of baseline occupancy and
baseline detection, under the four sampling designs. For each species,
$\mathrm{PCI}_0$ is computed over the replicates in which the corresponding
covariate group was selected, and the median across species with a non-zero
true coefficient is shown. Parameters are ordered and labelled as in Web
Figure~\ref{fig:MSOM_rmse_p}.}
\label{fig:MSOM_p_pcio}
\end{figure}

\subsubsection{False positive rates in the multi-species single-season occupancy model (MSOM)}
\label{subsec:msom_fpr}

In the MSOM simulation, non-zero coefficients were assigned to a randomly 
selected subset of species independently for each linear predictor parameter. 
Whether a covariate has a true effect is therefore a property of the 
species--covariate pair rather than of the covariate alone, and a false positive 
is the identification of a covariate as active for a species that has no effect 
on it. The number of species with no effect on a given covariate group varies 
across groups, and is zero for categorical covariates whose levels were drawn 
independently (Section~3), so per-covariate false positive rates are not 
estimable for all covariates. We therefore pool across all species--covariate 
combinations with no true effect, reporting the percentage of 
species--replicate combinations in which such a covariate was nevertheless 
identified as active.

\paragraph{Selection is conservative for species with no effect.}
False positive rates did not exceed $11.6\%$ for occupancy or $7.2\%$ for 
detection in any design (Web Table~\ref{tab:msom_fpr}). Rates were higher for 
species with low baseline probabilities than for those with high baseline 
probabilities, at $9.1$--$11.6\%$ against $5.0$--$6.8\%$ for occupancy and 
$5.4$--$7.2\%$ against $4.3$--$5.1\%$ for detection, consistent with the weaker 
information available for species that are rarely present or rarely detected.

\paragraph{Differences between designs are small and not consistent in direction.}
Comparing designs within paired bootstrap resamples of the pooled 
species--covariate combinations, increasing the number of occasions from 
$J=2$ to $J=5$ raised the occupancy false positive rate under high baseline 
occupancy by $1.37$ percentage points ($95\%$ bootstrap interval 
$(0.79, 1.99)$) and the detection false positive rate under low baseline 
detection by $0.90$ points ($(0.04, 1.90)$). Increasing the number of sites from 
$M=200$ to $M=500$ instead lowered the occupancy false positive rate under low 
baseline occupancy, by $1.32$ points ($(-2.33, -0.28)$). No other contrast was 
distinguishable from zero. All differences are below $1.5$ percentage points, 
and none brings the pooled rate close to the median probability threshold.

Because all four designs are evaluated on the same set of species--covariate 
combinations, pairing them within each bootstrap resample estimates the 
differences between designs more precisely than a comparison of their marginal 
intervals would suggest.

\begin{table}[H]
\centering
\caption{False positive rates (\%) for the multi-species single-season occupancy 
model, pooled across all species--covariate combinations with no true effect. 
Entries are the percentage of species--replicate combinations in which such a 
covariate was identified as active (posterior inclusion probability $\geq 0.5$). 
Columns correspond to species with low and high baseline occupancy ($\psi$) or 
detection ($p$) probabilities. The number of pooled species--covariate 
combinations is 38 and 41 for $\psi$ (low, high) and 42 and 35 for $p$ (low, high).}
\label{tab:msom_fpr}
\begin{tabular}{lcccc}
\hline
 & \multicolumn{2}{c}{Occupancy ($\psi$)} & \multicolumn{2}{c}{Detection ($p$)} \\
\cline{2-3}\cline{4-5}
Design & Low & High & Low & High \\
\hline
$M=500$, $J=5$ & 9.1  & 6.8 & 7.2 & 5.1 \\
$M=500$, $J=2$ & 10.4 & 5.8 & 7.0 & 5.0 \\
$M=200$, $J=5$ & 11.6 & 6.7 & 7.0 & 5.1 \\
$M=200$, $J=2$ & 10.5 & 5.0 & 5.4 & 4.3 \\
\hline
\end{tabular}
\end{table}

\section{Case studies}
\label{sec:case_studies}

\subsection{MCMC settings}
\label{subsec:case_MCMC}

\begin{table}[H]
\centering
\caption{Markov chain Monte Carlo settings and computation time for the three 
case studies (SSOM: Northern spotted owl; SDOM: Eurasian skylark; MSOM: tropical 
mammal community). Total time is wall-clock time across all chains on a 2024 
MacBook Pro (Apple M4 Max, 48\,GB RAM), and per-iteration time is the total time 
divided by the number of iterations and the number of chains.}
\label{tab:mcmc_settings}
\begin{tabular}{lccccrr}
\hline
Model & Iterations & Burn-in & Thinning & Chains & Total time (s) & Per-iteration (ms) \\
\hline
SSOM & 25{,}000  & 10{,}000  & 5  & 2 & 13.5    & 0.27 \\
SDOM & 50{,}000  & 25{,}000  & 5  & 2 & 328.6   & 3.28  \\
MSOM & 300{,}000 & 200{,}000 & 20 & 4 & 14{,}386.54  & 11.98 \\
\hline
\end{tabular}
\end{table}

\subsection{SSOM -- Northern spotted owls}
\label{subsec:case_SSOM}

\begin{table}[H]
\centering
\caption{Bayesian Variable selection Northern spotted owls results.  PIP denotes posterior inclusion probability, Mean is the posterior mean and 95\% PCI is the 95\% Posterior credible interval.}
\begin{tabular}{llrrr}
  \hline
Parameter & Variable & PIP & Mean & 95\% PCI \\ 
  \hline
Initial Occupancy & Intercept & 1.000 & 0.420 & (0.081,0.766) \\ 
   & BAOW & 0.348 & 0.162 & (-0.477,0.832) \\ 
   & Edge & 0.223 & -0.017 & (-0.337,0.297) \\ 
   \hline
  Detection & Intercept & 1.000 & 0.970 & (0.707,1.229) \\ 
   & BAOW & 1.000 & -1.168 & (-1.578,-0.751) \\ 
   & Edge & 0.649 & 0.097 & (-0.099,0.299) \\ 
   & Time-night & 0.962 & -0.483 & (-0.863,-0.115) \\ 
   \hline
\end{tabular}
\end{table}

\begin{figure}[H]
    \centering    \includegraphics[width=0.75\linewidth]{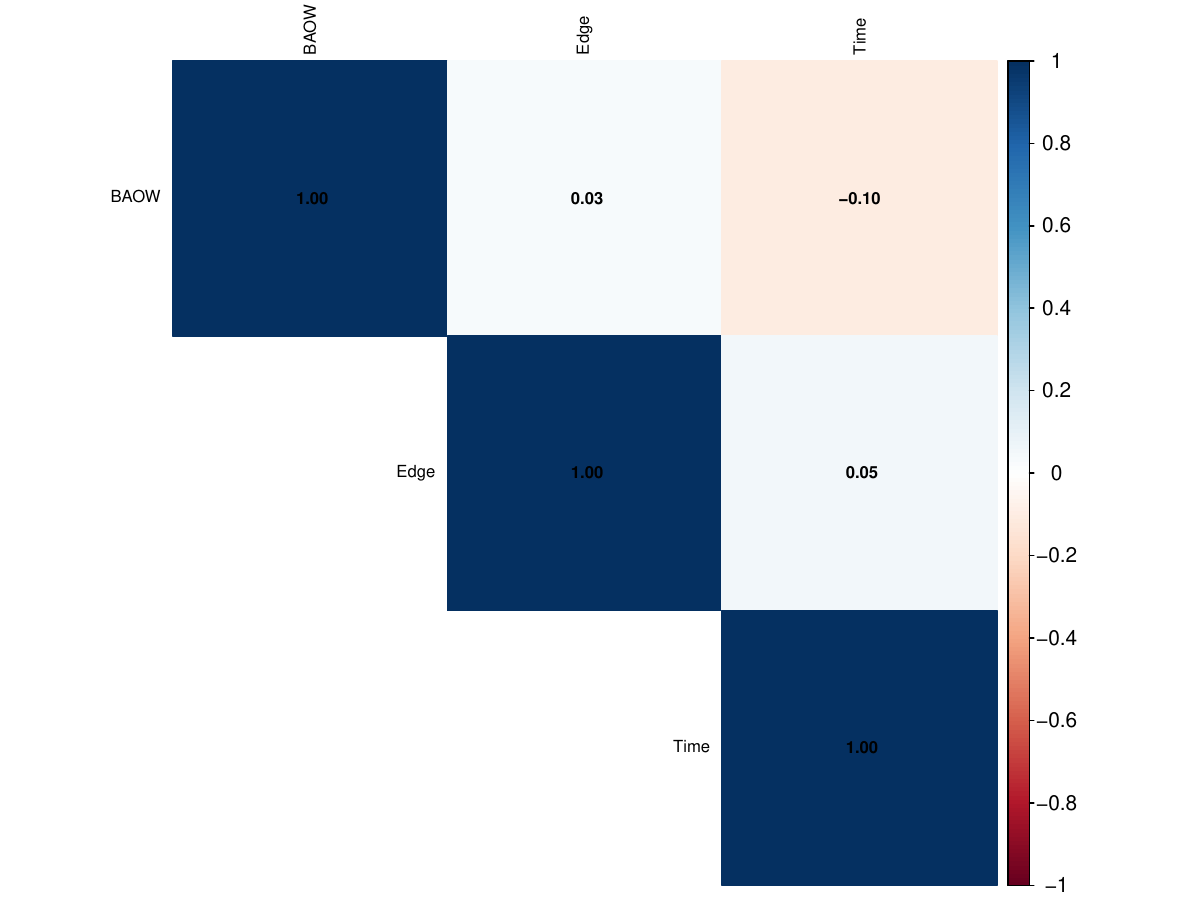}
    \caption{Correlation between explanatory variables used for the Northern spotted owls.}
    \label{MSOM_TMpsi_DF)}
\end{figure}



\subsection{SDOM -- Eurasian skylark}
\label{subsec:case_SDOM}

\begin{table}[H]
\centering
\caption{Land cover classes and corresponding variable names}
\begin{tabular}{lll}
\hline
\textbf{Type of class} & \textbf{Numbers \& names} & \textbf{Variable name} \\
\hline

Settlement and urban areas &
5. Recreational \& cemeteries
& LC5 \\

Agricultural areas &
6. Orchard, vineyard and horticulture areas
& LC6 \\

Agricultural areas &
7. Arable land
& LC7 \\

Agricultural areas &
8. Meadows, farm pastures
& LC8 \\

Agricultural areas &
9. Alpine agricultural areas
& LC9 \\

Wooded areas &
10. Forest (except brush forest)
& LC10 \\

Wooded areas &
11. Brush forest
& LC11 \\

Wooded areas &
12. Woods
& LC12 \\

Unproductive areas &
\begin{tabular}[t]{@{}l@{}}
13. Lakes \\
14. Rivers \\
15. Unproductive vegetation \\
16. Bare land \\
17. Glaciers/snow
\end{tabular}
& LC13\_17 \\

\hline
\end{tabular}
\label{tab:landcover_classes}
\end{table}

\begin{table}[H]
\centering
\caption{Dynamic covariates included in the analysis}
\begin{tabular}{ll}
\hline
\textbf{Variable} & \textbf{Description} \\
\hline

bio4  & Temperature seasonality \\

bio5  & Maximum temperature of the warmest month \\

bio12 & Yearly annual precipitation \\

bio14 & Precipitation in the driest month \\

bio15 & Precipitation seasonality \\

sd\_ndvi & Standard deviation of NDVI\\

\hline
\end{tabular}
\label{tab:climatic_covariates}
\end{table}

\begin{figure}[H]
    \centering    \includegraphics[width=0.75\linewidth]{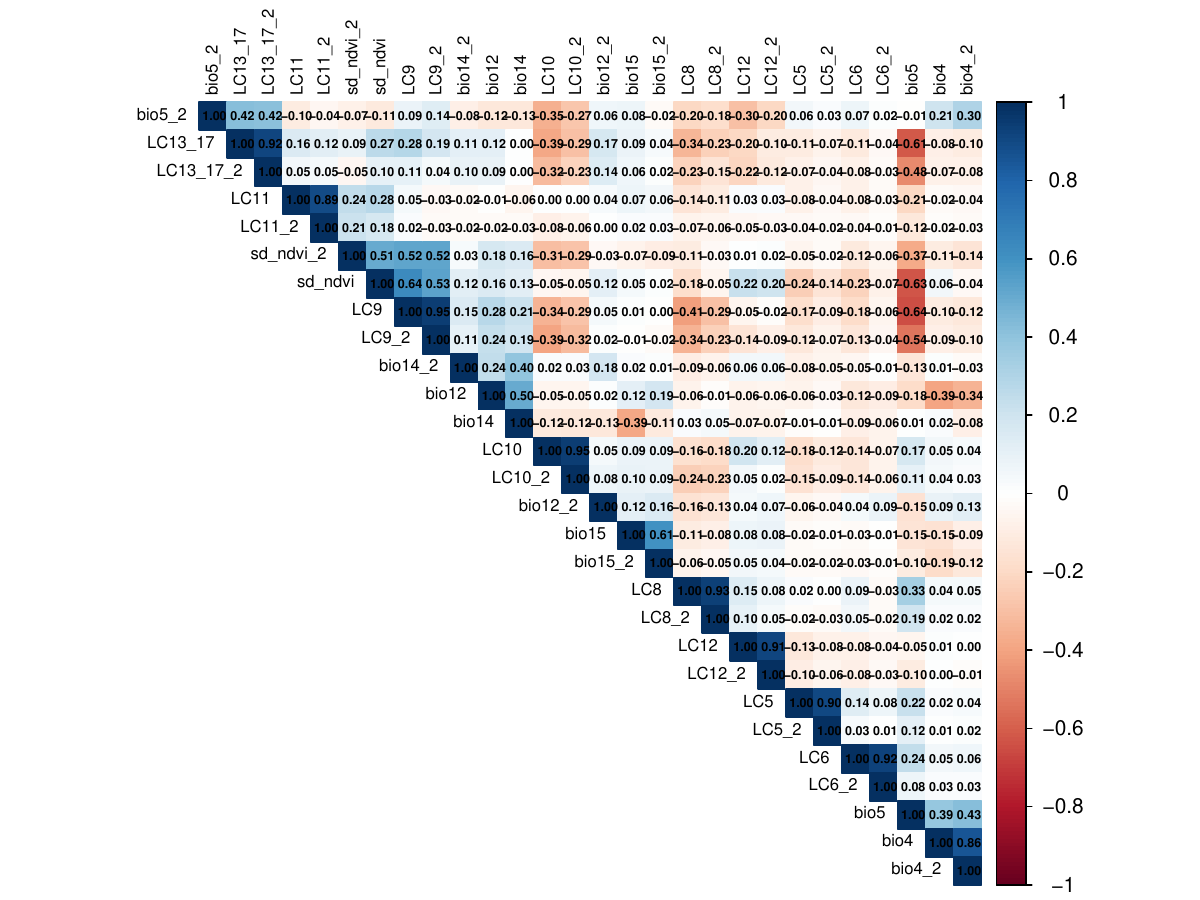}
    \caption{Correlation between explanatory variables used for the Eurasian skylark.}
    \label{MSOM_TMpsi_DF)}
\end{figure}

\subsubsection{Pre-selected covariates for the Eurasian skylark analysis}
\label{subsubsec:case_SDOM_pre}

The candidate set comprised six dynamic covariates --- temperature seasonality
(bio4), maximum temperature of the warmest month (bio5), annual precipitation
(bio12), precipitation of the driest month (bio14), precipitation seasonality
(bio15), and the standard deviation of NDVI within a cell (sd\_ndvi), a measure
of within-cell vegetation heterogeneity --- together with eight static land cover
covariates, each giving the proportion of a 1-km$^2$ cell in a given class.
Quadratic terms were included for all 14 covariates on the initial occupancy,
colonisation and extinction components, giving 28 candidate terms per component.
Detection was modelled as a function of survey date, its quadratic term,
elevation, and the interactions of elevation with both date terms.

\citet{briscoe2021can} selected covariates in two stages. Each of the 14
covariates was first fitted individually, with its linear and quadratic terms,
and the four with the lowest AIC were retained; every combination of these four
covariates across the initial occupancy, colonisation and extinction components
was then fitted, and the model with the lowest AIC selected. The covariates
retained are listed in Table~\ref{tab:preselected}. Four covariates
were retained in total, all land cover classes apart from sd\_ndvi, and each
entered with its quadratic term. No bioclimatic covariate was retained on any
component. Including intercepts, the resulting model has 25 parameters: five for
initial occupancy, seven each for colonisation and extinction, and six for
detection.

\begin{table}[H]
\centering
\caption{Covariates retained by \citet{briscoe2021can} following univariate AIC screening and exhaustive AIC selection. Each covariate entered with a linear and a quadratic term. The
detection component was not subject to selection and retained the full structure
specified by the authors.}
\label{tab:preselected}
\begin{tabular}{lll}
\hline
Component & Covariates & Parameters \\
\hline
Initial occupancy ($\psi$)  & Alpine agricultural areas (LC9), forest (LC10) & 5 \\
Colonisation ($\zeta$)      & Forest (LC10), woods (LC12), sd\_ndvi & 7 \\
Extinction ($\epsilon$)     & Alpine agricultural areas (LC9), forest (LC10), woods (LC12) & 7 \\
Detection ($p$)             & Date, date$^2$, elevation, and interactions & 6 \\
\hline
                            &                                    & 25 \\
\hline
\end{tabular}
\end{table}

For comparability with the BVS analysis, we refitted this covariate set within
the same Bayesian framework, replacing the extinction parameterisation of
\citet{briscoe2021can} with the equivalent persistence parameterisation,
$\phi = 1 - \epsilon$. All inclusion indicators were fixed at one, so that no
selection was performed and the model conditions throughout on the covariate set
chosen by AIC. Prior distributions on the regression coefficients matched those
used for the BVS model (Web Appendix~\ref{sec:hyperparams}). The sampler was run for 50{,}000
iterations across two chains, with the first 25{,}000 iterations of each
discarded as burn-in and thinning of five, retaining 10{,}000 posterior draws ---
the same number retained for the BVS model.

\subsubsection{BVS results}
\label{subsubsec:case_SDOM_BVS}

\begin{longtable}{llrrl}
\caption{Bayesian variable selection Eurasian skylark results. PIP denotes 
posterior inclusion probability, Mean is the posterior mean and 95\% PCI is the 
95\% posterior credible interval. \_sq denotes quadratic effects.}
\label{tab:skylark_full} \\
  \hline
Parameter & Predictor & PIP & Mean & 95\% PCI \\ 
  \hline
Initial Occupancy & Intercept & 1.000 & -1.071 & (-1.733,-0.382) \\ 
   & bio4 & 0.137 & -0.203 & (-0.92,0.489) \\ 
   & bio5 & 0.206 & 0.286 & (-0.184,0.708) \\ 
   & bio12 & 0.189 & -0.210 & (-0.547,0.112) \\ 
   & bio14 & 0.115 & -0.171 & (-0.616,0.206) \\ 
   & bio15 & 0.072 & -0.052 & (-0.429,0.357) \\ 
   & sd\_ndvi & 0.120 & -0.170 & (-0.547,0.193) \\ 
   & LC5 & 0.058 & 0.007 & (-0.356,0.325) \\ 
   & LC6 & 0.568 & -0.598 & (-1.352,0.152) \\ 
   & LC8 & 0.158 & -0.202 & (-0.566,0.143) \\ 
   & LC9 & 0.080 & -0.079 & (-0.517,0.396) \\ 
   & LC10 & 1.000 & -1.055 & (-1.45,-0.675) \\ 
   & LC11 & 0.091 & -0.061 & (-0.419,0.452) \\ 
   & LC12 & 0.260 & -0.273 & (-0.618,0.123) \\ 
   & LC13\_17 & 0.773 & -0.717 & (-1.285,0.001) \\ 
   & bio4\_sq & 0.126 & 0.248 & (-0.336,0.893) \\ 
   & bio5\_sq & 0.089 & -0.086 & (-0.507,0.284) \\ 
   & bio12\_sq & 0.092 & -0.101 & (-0.278,0.045) \\ 
   & bio14\_sq & 0.064 & 0.069 & (-0.166,0.301) \\ 
   & bio15\_sq & 0.091 & -0.106 & (-0.294,0.082) \\ 
   & sd\_ndvi\_sq & 0.066 & 0.082 & (-0.303,0.403) \\ 
   & LC5\_sq & 0.009 & 0.008 & (-0.04,0.052) \\ 
   & LC6\_sq & 0.508 & -0.371 & (-1.226,0.056) \\ 
   & LC8\_sq & 0.031 & 0.025 & (-0.148,0.284) \\ 
   & LC9\_sq & 0.055 & 0.060 & (-0.147,0.444) \\ 
   & LC10\_sq & 0.110 & -0.120 & (-0.531,0.245) \\ 
   & LC11\_sq & 0.049 & -0.065 & (-0.221,0.031) \\ 
   & LC12\_sq & 0.218 & -0.158 & (-0.446,0.034) \\ 
   & LC13\_17\_sq & 0.351 & -0.244 & (-0.793,0.106) \\ 
   \hline
  Persistence & Intercept & 1.000 & 1.906 & (1.286,2.589) \\ 
   & bio4 & 0.119 & 0.110 & (-0.124,0.347) \\ 
   & bio5 & 0.337 & 0.264 & (-0.132,0.816) \\ 
   & bio12 & 0.101 & -0.133 & (-0.413,0.189) \\ 
   & bio14 & 0.140 & -0.162 & (-0.433,0.096) \\ 
   & bio15 & 0.138 & 0.143 & (-0.123,0.402) \\ 
   & sd\_ndvi & 0.132 & 0.133 & (-0.234,0.477) \\ 
   & LC5 & 0.052 & 0.046 & (-0.283,0.263) \\ 
   & LC6 & 0.843 & -0.925 & (-1.598,-0.197) \\ 
   & LC8 & 0.113 & -0.107 & (-0.382,0.131) \\ 
   & LC9 & 0.120 & -0.008 & (-0.65,0.513) \\ 
   & LC10 & 0.359 & -0.282 & (-0.636,0.081) \\ 
   & LC11 & 0.132 & -0.162 & (-0.589,0.256) \\ 
   & LC12 & 0.329 & -0.306 & (-0.748,0.177) \\ 
   & LC13\_17 & 0.878 & -0.670 & (-1.131,-0.165) \\ 
   & bio4\_sq & 0.048 & -0.019 & (-0.214,0.163) \\ 
   & bio5\_sq & 0.061 & 0.032 & (-0.271,0.28) \\ 
   & bio12\_sq & 0.044 & 0.003 & (-0.142,0.183) \\ 
   & bio14\_sq & 0.069 & -0.090 & (-0.262,0.038) \\ 
   & bio15\_sq & 0.025 & -0.008 & (-0.101,0.106) \\ 
   & sd\_ndvi\_sq & 0.074 & -0.049 & (-0.391,0.253) \\ 
   & LC5\_sq & 0.026 & 0.016 & (-0.005,0.056) \\ 
   & LC6\_sq & 0.265 & -0.352 & (-1.099,0.314) \\ 
   & LC8\_sq & 0.041 & -0.034 & (-0.155,0.104) \\ 
   & LC9\_sq & 0.237 & 0.144 & (-0.064,0.466) \\ 
   & LC10\_sq & 0.482 & -0.400 & (-0.879,0.015) \\ 
   & LC11\_sq & 0.066 & -0.085 & (-0.239,0.049) \\ 
   & LC12\_sq & 0.816 & -0.399 & (-0.685,-0.117) \\ 
   & LC13\_17\_sq & 0.131 & -0.151 & (-0.575,0.258) \\ 
   \hline
  Colonization & Intercept & 1.000 & -3.206 & (-3.625,-2.781) \\ 
   & bio4 & 0.040 & -0.040 & (-0.218,0.199) \\ 
   & bio5 & 0.249 & 0.161 & (-0.14,0.511) \\ 
   & bio12 & 0.157 & -0.134 & (-0.388,0.069) \\ 
   & bio14 & 0.044 & -0.052 & (-0.262,0.151) \\ 
   & bio15 & 0.054 & -0.077 & (-0.289,0.17) \\ 
   & sd\_ndvi & 0.067 & -0.104 & (-0.303,0.124) \\ 
   & LC5 & 0.041 & -0.071 & (-0.275,0.195) \\ 
   & LC6 & 0.100 & -0.090 & (-0.396,0.096) \\ 
   & LC8 & 0.033 & -0.021 & (-0.288,0.184) \\ 
   & LC9 & 0.043 & -0.051 & (-0.243,0.198) \\ 
   & LC10 & 0.994 & -0.699 & (-1.055,-0.349) \\ 
   & LC11 & 0.037 & -0.041 & (-0.202,0.158) \\ 
   & LC12 & 0.053 & 0.054 & (-0.127,0.242) \\ 
   & LC13\_17 & 0.380 & -0.221 & (-0.651,0.139) \\ 
   & bio4\_sq & 0.068 & -0.071 & (-0.227,0.083) \\ 
   & bio5\_sq & 0.042 & 0.035 & (-0.159,0.189) \\ 
   & bio12\_sq & 0.110 & -0.058 & (-0.271,0.046) \\ 
   & bio14\_sq & 0.021 & 0.003 & (-0.126,0.115) \\ 
   & bio15\_sq & 0.062 & -0.050 & (-0.201,0.039) \\ 
   & sd\_ndvi\_sq & 0.075 & 0.077 & (-0.199,0.321) \\ 
   & LC5\_sq & 0.015 & -0.017 & (-0.076,0.03) \\ 
   & LC6\_sq & 0.051 & -0.020 & (-0.148,0.006) \\ 
   & LC8\_sq & 0.016 & -0.041 & (-0.127,0.049) \\ 
   & LC9\_sq & 0.035 & -0.043 & (-0.215,0.122) \\ 
   & LC10\_sq & 0.037 & 0.000 & (-0.223,0.225) \\ 
   & LC11\_sq & 0.020 & -0.014 & (-0.05,0.016) \\ 
   & LC12\_sq & 0.018 & -0.014 & (-0.093,0.055)\\ 
   & LC13\_17\_sq & 0.284 & -0.083 &(-0.313,0.076) \\ 
   \hline
    Detection & Intercept & 1.000 & 1.615 & (1.412,1.828) \\ 
   & Date & 0.987 & 0.464 & (0.186,0.756) \\ 
   & $\text{Date}^2$ & 0.225 & -0.073 & (-0.247,0.094) \\ 
   & Elevation & 0.725 & -0.258 & (-0.511,-0.013) \\ 
   & Date:Elevation & 0.220 & -0.005 & (-0.232,0.262) \\ 
   & Date:$\text{Elevation}^2$ & 0.165 & 0.029 & (-0.143,0.215) \\ 
   \hline
\end{longtable}

\subsubsection{AUC calculation}
\label{subsubsec:auc_calc}

Predictive performance for the Eurasian skylark case study is summarised by the
area under the receiver operating characteristic curve (AUC), computed separately
for each survey period in the hold-out window. Notation follows \ref{sec:methods}; because this is an SDOM ($S=1$) we suppress the species
subscript $s$ throughout. Sites are indexed by $m=1,\ldots,M$ with $M=267$,
survey periods by $t=1,\ldots,T$ with $T=14$ (2000--2013), and occasions within
period $t$ by $j=1,\ldots,J_{m,t}$ with $J_{m,t}\le 3$. Periods
$t=1,\ldots,10$ (2000--2009) constitute the training window; the model is fitted
to those periods only, and performance is evaluated on
$\mathcal{T}^{\mathrm{val}}=\{11,12,13,14\}$ (2010--2013). Posterior draws
retained after burn-in and thinning are indexed by $k=1,\ldots,K$, pooled across
chains, with each draw comprising the inclusion indicators
$\gamma^{(k)}=(\gamma^{\psi(k)},\gamma^{\phi(k)},\gamma^{\zeta(k)},\gamma^{p(k)})$
and the corresponding active coefficient vectors
$\nu^{(k)}=(\nu^{\psi(k)},\nu^{\phi(k)},\nu^{\zeta(k)},\nu^{p(k)})$.
For a component $\xi\in\{\psi,\phi,\zeta,p\}$ we write
$X^{\xi}_{m,t}(\gamma^{\xi(k)})$ for the row of the full candidate design matrix
corresponding to site $m$ and period $t$, restricted to the intercept and those
linear predictor parameters active under $\gamma^{\xi(k)}$, so that
$X^{\xi}_{m,t}(\gamma^{\xi(k)})\,\nu^{\xi(k)}$ is the linear predictor of
Web Appendix ~\ref{subsec:BVS_priors} evaluated at draw $k$.

Because the response available for validation is the observed detection history
rather than the latent occupancy state $z_{m,t}$, AUC is computed against an
observed detection indicator. It therefore measures the ability of the fitted
model to discriminate, among the sites surveyed in a given period, those at which
the species was detected from those at which it was not, and so reflects the
joint occurrence and detection process of Equation~\eqref{eq:likelihood} given
the realised survey effort. The same procedure is applied to the BVS model and to
the model using the covariate set pre-selected by \cite{briscoe2021can} (we refer to this as the pre-selected model), so that
the two are directly comparable.

\paragraph{Projection of occupancy.} At each draw $k$, site-level occupancy
probabilities are propagated forward from the first training period by replacing
the latent states $z_{m,t}$ in the process model of \ref{sec:methods} with
their conditional expectations, giving a deterministic recursion on the
probability scale:
\begin{align*}
\psi^{(k)}_{m,1} &= \mathrm{logit}^{-1}\!\left\{
  X^{\psi}_{m,1}\!\left(\gamma^{\psi(k)}\right)\nu^{\psi(k)}\right\}, \\
\psi^{(k)}_{m,t} &= \psi^{(k)}_{m,t-1}\,\phi^{(k)}_{m,t-1}
  + \bigl(1-\psi^{(k)}_{m,t-1}\bigr)\,\zeta^{(k)}_{m,t-1},
  \qquad t=2,\ldots,T,
\end{align*}
where $\phi^{(k)}_{m,t-1}=\mathrm{logit}^{-1}\{X^{\phi}_{m,t-1}
(\gamma^{\phi(k)})\nu^{\phi(k)}\}$ and $\zeta^{(k)}_{m,t-1}=
\mathrm{logit}^{-1}\{X^{\zeta}_{m,t-1}(\gamma^{\zeta(k)})\nu^{\zeta(k)}\}$.
Note that whereas the likelihood contributions in Web Appendix ~\ref{subsec:BVS_priors}
restrict the rows of $X^{\phi}$ and $X^{\zeta}$ to site--period pairs with
$z_{m,t-1}=1$ and $z_{m,t-1}=0$ respectively, prediction requires both linear
predictors to be evaluated at every site and every transition, since the
recursion averages over the occupancy state rather than conditioning on it. The
model refitted with the covariate set of \cite{briscoe2021can} is parameterised
in terms of extinction rather than persistence, and the same recursion is applied
with $\phi^{(k)}_{m,t-1}=1-\epsilon^{(k)}_{m,t-1}$; the two are otherwise
identical.

Two features of this recursion matter for interpreting the hold-out results.
First, it propagates expected occupancy and does not simulate the latent states
$z_{m,t}$. Second, the recursion is never updated using detections from the
hold-out periods: predictions for $t\in\mathcal{T}^{\mathrm{val}}$ are generated
from parameters estimated on $t\le 10$ together with the covariate values
observed in those later periods, and are not conditioned on the validation
observations. The hold-out AUC is therefore a genuine out-of-sample quantity.

\paragraph{Detection and the predicted quantity.} Occasion-level detection
probabilities are
$p^{(k)}_{m,j,t}=\mathrm{logit}^{-1}\{X^{p}_{m,j,t}(\gamma^{p(k)})\nu^{p(k)}\}$,
and the probability of detecting the species at least once at site $m$ in period
$t$, given presence and the realised effort, is
\[
p^{*(k)}_{m,t}=1-\prod_{j=1}^{J_{m,t}}\bigl(1-p^{(k)}_{m,j,t}\bigr),
\]
the product running only over occasions actually undertaken, so that sites with
$J_{m,t}=2$ contribute two factors. The predicted probability of observing at
least one detection is $\pi^{(k)}_{m,t}=\psi^{(k)}_{m,t}\,p^{*(k)}_{m,t}$, and
its posterior mean
\[
\bar{\pi}_{m,t}=K^{-1}\sum_{k=1}^{K}\pi^{(k)}_{m,t}
\]
is the posterior predictive probability of detection at site $m$ in period $t$.
Since $\gamma^{(k)}$ varies across draws, $\bar{\pi}_{m,t}$ averages over the
posterior distribution of models rather than conditioning on a single covariate
set; in particular, predictions are \emph{not} conditioned on the median
probability model used in Section 2 to define active covariates
and reported in Table 1. Reported active covariates and
reported predictions therefore answer different questions, the former identifying
covariates with posterior support and the latter integrating over model
uncertainty.

\paragraph{Observed response and inclusion of site--periods.} Let
$\mathcal{M}_t=\{m: J_{m,t}\ge 1\}$ denote the sites surveyed in period $t$. For
$m\in\mathcal{M}_t$ the binary response is
\[
\tilde{y}_{m,t}= \indicator\!\left\{\textstyle\sum_{j=1}^{J_{m,t}}y_{m,j,t}\ge 1\right\},
\]
equal to one if the species was detected on at least one occasion and zero if the
site was surveyed and the species never detected; $\tilde{y}_{m,t}$ is undefined
for $m\notin\mathcal{M}_t$ and those site--periods are excluded, as are any with
missing covariates. The number of contributing sites therefore varies slightly
across the hold-out window, with $|\mathcal{M}_t|=267,\,261,\,259,\,259$ for
2010--2013 respectively. Because this exclusion set is determined by survey
effort and covariate missingness, neither of which depends on $k$, it is resolved
once per period and held fixed across draws, so every draw is evaluated on an
identical set of sites. Sites are aligned to a common ordered index set at every
stage of the computation, so that rows of the design matrices, of the detection
arrays and of the predictions all refer to the same site.

\paragraph{Definition of AUC.} For period $t$ partition $\mathcal{M}_t$ into
$\mathcal{P}_t=\{m\in\mathcal{M}_t:\tilde{y}_{m,t}=1\}$ and
$\mathcal{N}_t=\mathcal{M}_t\setminus\mathcal{P}_t$. For any vector of predicted
probabilities $\pi=(\pi_m)_{m\in\mathcal{M}_t}$ we use the Mann--Whitney form of
the trapezoidal AUC,
\[
\mathrm{AUC}_t(\pi)=\frac{1}{|\mathcal{P}_t|\,|\mathcal{N}_t|}
\sum_{m\in\mathcal{P}_t}\sum_{m'\in\mathcal{N}_t}
\left\{\indicator(\pi_m>\pi_{m'})+\tfrac{1}{2}\,\indicator(\pi_m=\pi_{m'})\right\},
\]
which assigns midranks to ties and is algebraically identical to the trapezoidal
area returned by the \texttt{pROC} package \citep{robin2011proc}, with response
levels fixed at $(0,1)$ and larger $\pi_m$ taken to predict detection. Values of
$0.5$ indicate no discrimination and $1$ perfect discrimination. Periods in which
$\tilde{y}_{\cdot,t}$ is constant carry no information and are skipped; this does
not arise in the hold-out window.

\paragraph{Uncertainty in AUC.}
\label{sec:auc_ci}
Two distinct quantities can be formed from the above, and we report both. The
first is the posterior distribution of the AUC, obtained by evaluating
$\mathrm{AUC}^{(k)}_t=\mathrm{AUC}_t(\pi^{(k)}_{\cdot,t})$ at each retained draw,
which yields $K$ draws summarised in Table~\ref{AUC_skylarks} by the posterior
mean and the central 95\% posterior credible interval. These intervals propagate
uncertainty in $\nu$ and in $\gamma$ while conditioning on the realised sample of
sites, and are therefore not comparable to asymptotic confidence intervals for
the AUC, which condition on a fitted predictor and instead reflect sampling
variability in the set of sites. The second is $\mathrm{AUC}_t(\bar{\pi}_{\cdot,t})$,
the discrimination of the posterior predictive distribution itself, which is a
single number admitting no interval.

These two quantities differ systematically, with 
$\mathrm{AUC}_t(\bar{\pi}_{\cdot,t})$ larger than 
$K^{-1}\sum_k\mathrm{AUC}^{(k)}_t$ in every period and for both models. The 
reason is that averaging predictions before ranking hardens site orderings that 
individual draws leave unresolved: writing 
$q_{mm'}=\Pr(\pi_m>\pi_{m'}\mid y)$ for the posterior probability that site $m$ 
outranks site $m'$, the posterior mean AUC averages $q_{mm'}$ over all pairs of 
detected and undetected sites, whereas $\mathrm{AUC}_t(\bar{\pi}_{\cdot,t})$ 
replaces each $q_{mm'}$ by $\indicator(q_{mm'}>1/2)$. This rounding gains 
accuracy on correctly ordered ambiguous pairs and loses it on incorrectly ordered 
ones, and is therefore favourable whenever the model discriminates better than 
chance. The discrepancy measures the share of the site ranking left unresolved by 
the posterior: it was $0.019$--$0.023$ for the BVS model against 
$0.006$--$0.013$ for the pre-selected model. Since the two models were fitted 
with identical prior distributions, this difference is attributable to 
uncertainty in $\gamma$, which is absent from the pre-selected model where all 
inclusion indicators are fixed at one.

\paragraph{Comparison between models.} Because the two models occupy distinct
parameter spaces there is no joint posterior over both, and we treat their AUC
posteriors as independent. The posterior probability that the BVS model attains
the higher AUC in period $t$,
$\Pr(\Delta_t>0)$ with
$\Delta_t=\mathrm{AUC}^{\mathrm{BVS}}_t-\mathrm{AUC}^{\mathrm{pre}}_t$, is then
computed exactly over all $K^2$ pairs of draws as a Mann--Whitney statistic
between the two sets of AUC values, requiring no random pairing. Posterior means
and quantiles of $\Delta_t$ are obtained by averaging over repeated random
pairings of the two sets of draws; the joint probability that BVS attains the
higher AUC in all four hold-out periods simultaneously is computed from a single
pairing applied to all periods, which preserves the within-model dependence of
$\mathrm{AUC}^{(k)}_t$ across $t$. Treating the posteriors as independent
inflates the variance of $\Delta_t$ relative to a paired comparison, which is
why its credible intervals are wider than those of either model alone.

\paragraph{Covariate preparation.} All continuous covariates and survey dates
were centred and scaled to unit variance over the full 2000--2013 record before
the data were split into training and hold-out windows, so the standardisation
constants are common to both windows and to both models. Quadratic terms were
formed as squares of the standardised linear terms rather than by standardising
the squares. Missing standardised survey dates were set to zero, the mean of the
standardised scale; because the corresponding detections are also absent from the
likelihood, this affects neither inference nor prediction.

\paragraph{Computational settings.} Both models were fitted in \texttt{NIMBLE}
\citep{de2017programming} using the sampler of \ref{sec:mcmc},
with two chains. The BVS model was run for 75{,}000 iterations per chain with the
first 50{,}000 discarded as burn-in and thinning of 5; the pre-selected model was
run for 50{,}000 iterations per chain with the first 25{,}000 discarded and the
same thinning. Both therefore retain $K=10{,}000$ posterior draws, over which all
AUC quantities are computed. Scripts reproducing the model fits and the AUC
calculation for both models are provided in the accompanying code repository.

\begin{table}[H]
\centering
\caption{Posterior summaries of yearly AUC over the hold-out period for the BVS
model and for the model fitted to the covariate set pre-selected by
\citet{briscoe2021can} (the pre-selected model), with the posterior difference
between them, $\Delta_t = \mathrm{AUC}^{\mathrm{BVS}}_t -
\mathrm{AUC}^{\mathrm{pre}}_t$, evaluated by pairing draws from the two
posteriors. Entries are posterior means with 95\% posterior credible intervals in
brackets, obtained by evaluating the AUC at each retained posterior draw
(Web Appendix~\ref{sec:auc_ci}); $n$ is the number of sites surveyed in each year.
$\Pr(\Delta > 0)$ is the posterior probability that the BVS model attains the
higher AUC, computed over all pairs of draws from the two posteriors. The
corresponding joint probability, that BVS attains the higher AUC in all four
years, is $0.97$.}
\label{AUC_skylarks}
\begin{tabular}{cccccc}
\hline
Year & $n$ & BVS & Pre-selected & $\Delta$ & $\Pr(\Delta > 0)$ \\
\hline
2010 & 267 & $0.771\ (0.717,\, 0.803)$ & $0.723\ (0.699,\, 0.740)$ & $0.053\ (0.005,\, 0.090)$ & $0.98$ \\
2011 & 261 & $0.797\ (0.741,\, 0.829)$ & $0.746\ (0.726,\, 0.757)$ & $0.055\ (0.007,\, 0.091)$ & $0.98$ \\
2012 & 259 & $0.790\ (0.733,\, 0.821)$ & $0.737\ (0.714,\, 0.751)$ & $0.054\ (0.005,\, 0.091)$ & $0.98$ \\
2013 & 259 & $0.807\ (0.756,\, 0.843)$ & $0.741\ (0.712,\, 0.757)$ & $0.067\ (0.015,\, 0.111)$ & $0.99$ \\
\hline
\end{tabular}
\end{table}

\subsection{MSOM -- Tropical mammals}

To illustrate the potential of our framework to inform multi-species assessments, we apply the BVS algorithm to a camera trap dataset comprising detection/non-detection data for 27 medium to large-bodied mammal species ($>$ 1 kg body mass). Data were collected across a multi-use landscape in Malaysian Borneo between May and August 2015. A total of 121 camera traps were deployed within a gridded array of 1 x 1 km sampling units, designed to capture a gradient of human habitat modification, including: managed forest in an advanced stage of recovery ($>$ 10 years since cessation of logging activities); heavily-degraded forest subject to multiple logging rotations; forest fragments (0.1 - 5.9 km$^2$) and oil palm (\textit{Elaeis guineensis}) plantations. Within each sampling unit, cameras were deployed as close to the centroid as logistically possible (mean inter-trap spacing = 1.4 km), mounted at a standardised height of 30 cm above the ground and positioned along trails, clearings and other low-resistance travel routes to maximise species detections. Cameras operated continuously for a minimum period of 42 consecutive camera trap nights. Due to theft, malfunction and animal damage, survey effort varied among sampling units, with data retrieved from 119 camera traps yielding a total survey effort of 4,666 camera trap nights (mean effort per unit: 38.6 trap nights). Survey data were summarised into species-specific detection histories by binning deployment periods into 7-day temporal replicates, denoting the detection (1) or non-detection of a given species. Further details on sampling procedures are available in \cite{deere2018high}. 

The case study formed part of a broader monitoring programme aimed at assessing impact of human habitat modification on terrestrial vertebrate communities. A total of 26-site-level covariates were selected to capture pertinent environmental attributes (topography, habitat availability/structure), anthropogenic pressures (proximity to infrastructure, edge effects, population density, accessibility) management aspects (land-use, policy-relevant zonation) and sampling artifacts (deployment features and survey effort). Details on covariates are given in the supplementary materials. The same set of covariates were used to model both presence and detection.

Details on the 26 site-specific covariates used to model and perform variable selection on presence and detection is given below

\begin{itemize}
    \item land\_use: categorical covariate dictating the overall land cover in which the camera trap was deployed. Categories: Managed forest, Heavily-degraded forest, Oil palm and "Forest fragment;  
 \item deployment\_feature: the type of habitat feature targeted during deployment. 11 different types of habitat: Trail, Clearing, Forest fragment, Trail (ridge), Riparian, River, Forest clearing, Logging road, Steep embankment, Trail convergence and Oil palm;
 \item ctns: total number of camera trap nights the station was operational for;     
\item elev: elevation in metres;
\item slope: gradient of slope in degrees;
\item for\_cov: proportion of forest habitat within the immediate vicinity of the camera trap;
\item sat\_agb: satellite-derived estimates of aboveground biomass, indicative of forest structural integrity;
\item lidar\_agb: LiDAR-derived estimates of aboveground biomass;
\item lidar\_acd: LiDAR-derived estimates of carbon stocks held in trees, useful for assessments that attempt to assess the co-benefits of carbon-based environmental policies for biodiversity conservation;
\item Hcs\_4L: categorical covariate partitioning habitat by carbon content according to the High Carbon Stock Approach stratification procedures to guide land-use planning in production landscapes. A value of 1 indicates dense forest with high carbon content; 2 denotes young regenerating forest; 3 is scrub; 4 is open land. Conversion is prohibited in classes 1 \& 2 and directed to land of low carbon value (classes 3 \& 4) with minimal ecological footprint. 

\item tch: canopy height, indicative of disturbance history and forest maturity;
\item Tch\_sd: standard deviation of canopy height, indicative of overall disturbance and forest quality;  
\item ndvi: vegetation greenness, can be used as a proxy for vegetation density;
\item edge\_effect: distance from the forest edge towards the forest core. Areas closer to the forest core are less disturbed and more secure from human influences;
\item dist\_clf: distance to the nearest large contiguous forest block;
\item dist\_roads: distance to the nearest road;
\item dist\_vill: distance to the nearest settlement;
\item pop\_dens\_2015: human population density;
\item ttcsm (accessibility) :travel time cost surface model denoting the time it takes to reach a remote pixel from a settlement based on road/river access and the extent to which land cover impedes/facilitates movement;
\item hp\_sig1/2/5/15/25/50: human population pressure denoting the linear spread of human pressure from remote settlements cross a landscape based on the assumption that larger population densities exert greater pressure. Sigma value dictate distance decay, smaller values of sigma indicate localised pressure (minimal spread), higher values of sigma indicate greater demand from remote population centres (greater spread);
\item pop\_press: human population pressure  that imposes an accessibility constraint on human pressure. Composite measure that assesses the impact of a remote population on a pixel based on accessibility (travel time in hours) and population size (larger populations exert greater pressure).
\end{itemize}

\begin{figure}[H]
    \centering
    \includegraphics[scale = 1]{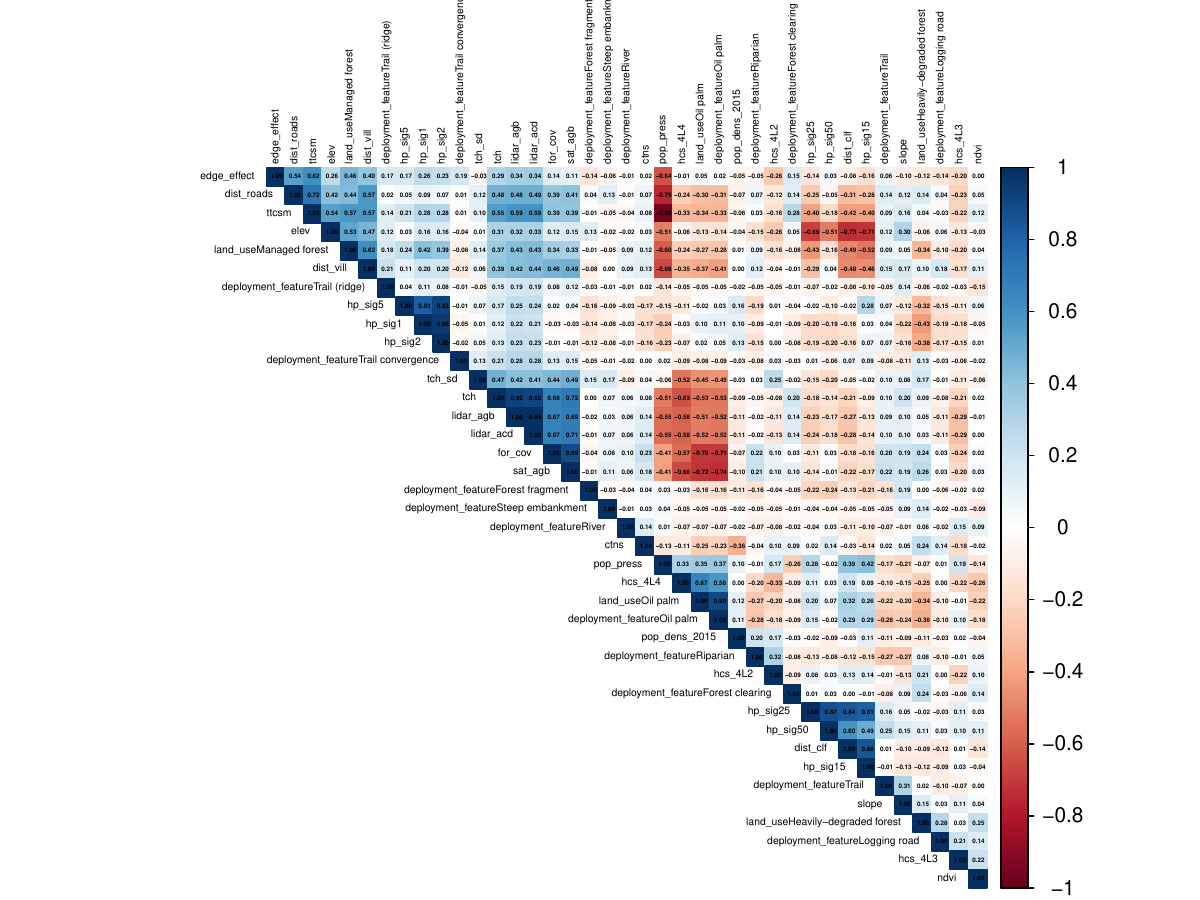}
    \caption{Correlation between explanatory variables used for the Tropical mammals.}
    \label{MSOM_TMpsi_DF)}
\end{figure}

\begin{figure}[H]
\begin{subfigure}{.5\textwidth}
  \centering
  \includegraphics[width=\linewidth]{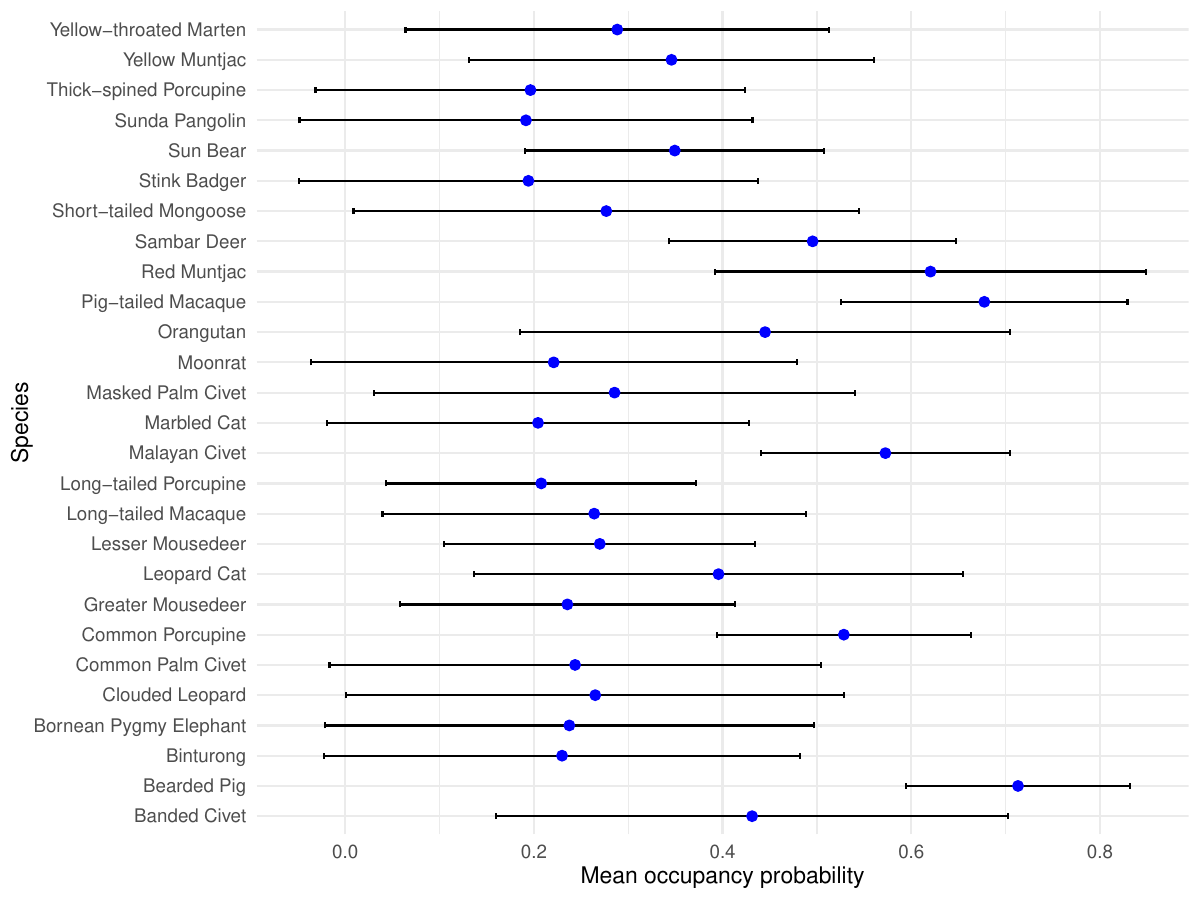}  
\end{subfigure}
\begin{subfigure}{.5\textwidth}
  \centering
  \includegraphics[width=\linewidth]{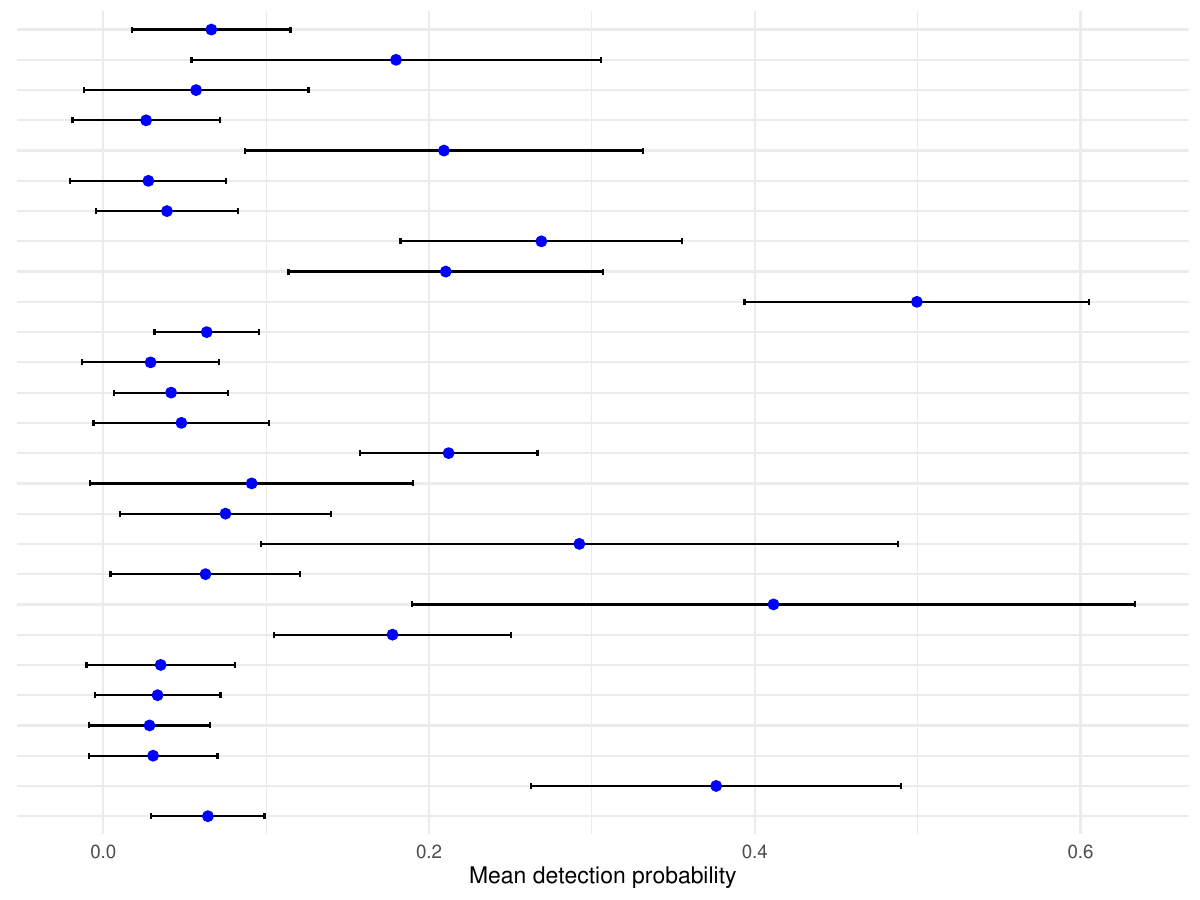}  
\end{subfigure}
\caption{Mean occupancy and detection probability for all species. The dot is the posterior mean and the bands are the 95\% posterior credible interval. }
\label{MSOM_TM_int}
\end{figure}

\begin{figure}[H]
\begin{subfigure}{.5\textwidth}
  \centering
  \includegraphics[width=\linewidth]{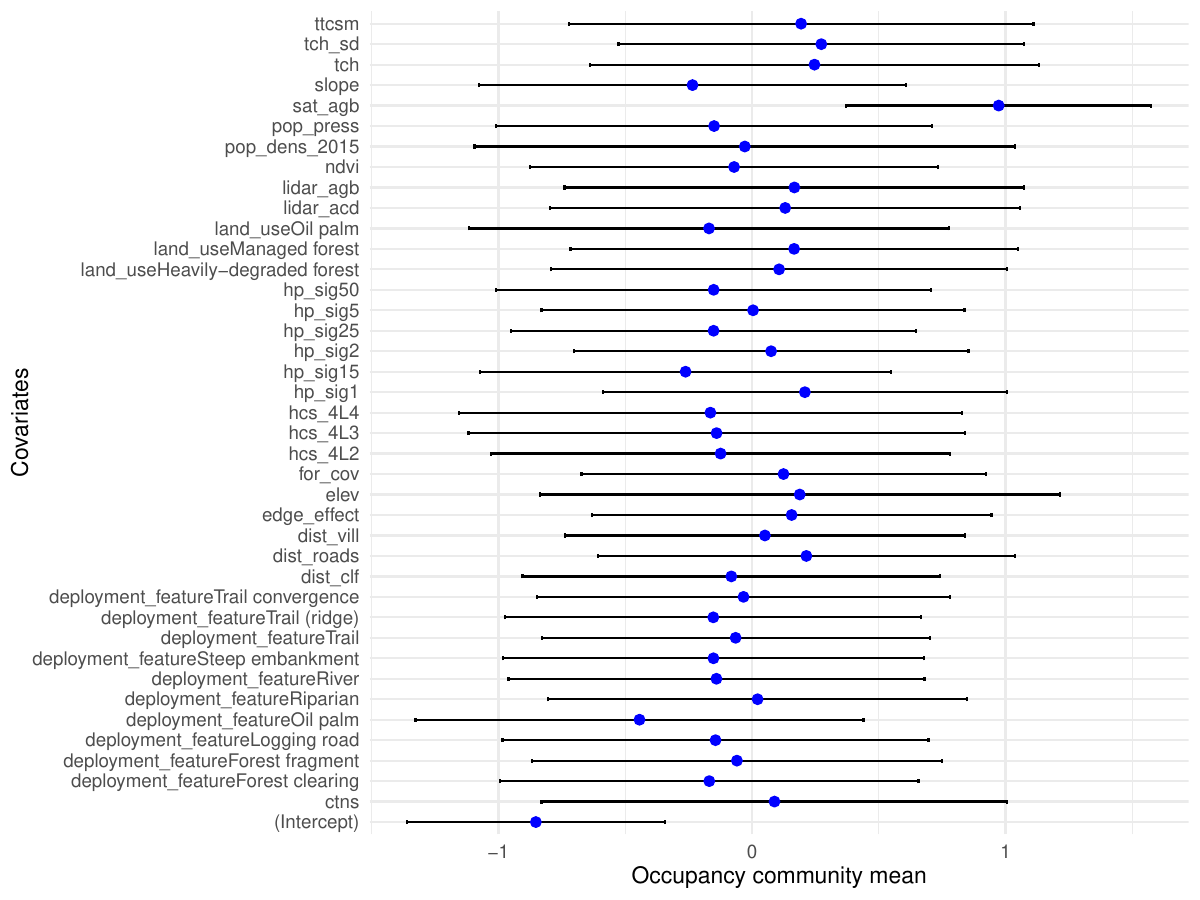}  
\end{subfigure}
\begin{subfigure}{.5\textwidth}
  \centering
  \includegraphics[width=\linewidth]{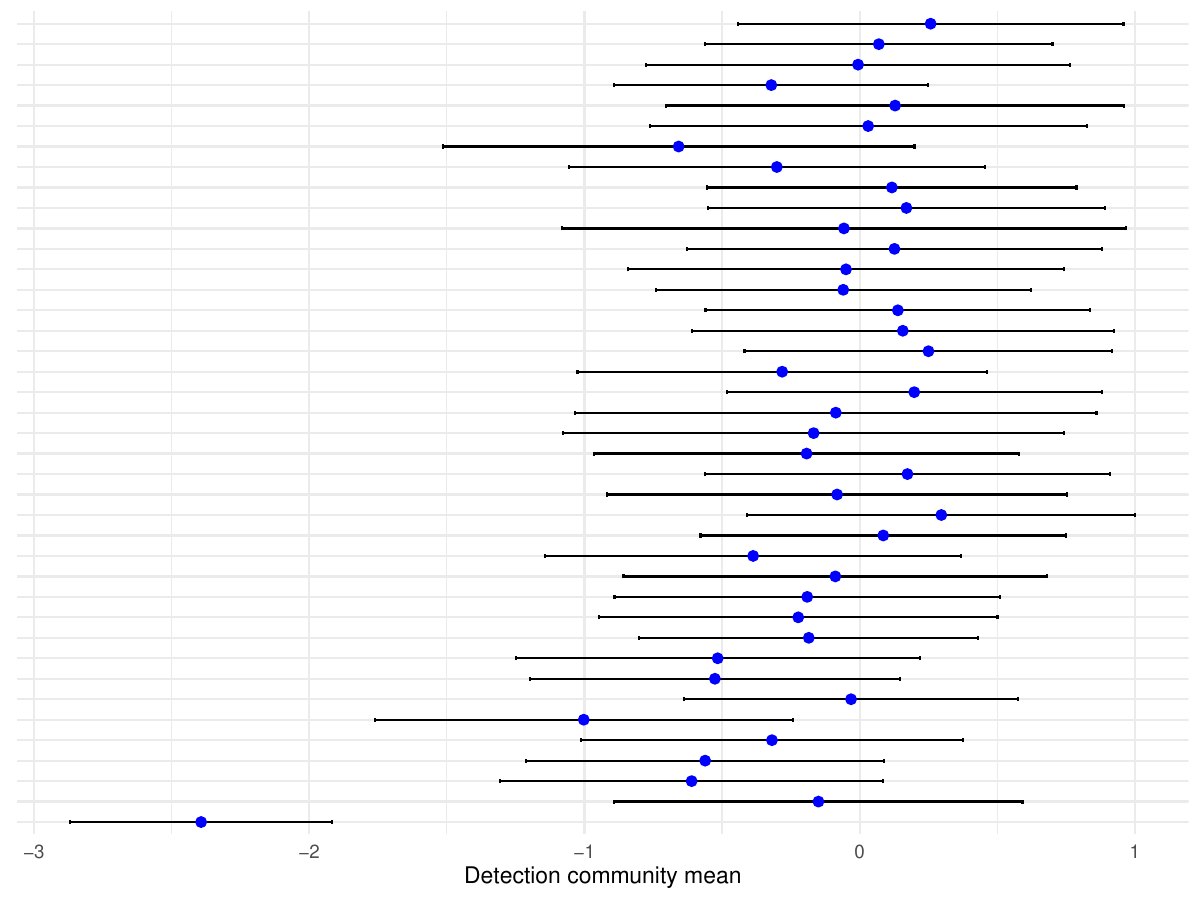}  
\end{subfigure}
\caption{Community mean occupancy and detection probability for all covariates. The dot is the posterior mean and the bands are the 95\% posterior credible interval. }
\label{MSOM_TM_cmean}
\end{figure}


\begin{table}[H]
\centering
\caption{Multi-species occupancy model (MSOM) variable selection results for occupancy probability of the tropical mammal community. Only active predictors achieving a posterior inclusion probability ($\text{PIP} \geq 0.5$) are displayed.}
\begin{adjustbox}{max width=\textwidth}
\begin{tabular}{llrlrl}
  \hline
Predictor & Species & PIP &  Mean & 95\% PCI \\ 
  \hline
Elevation & Red Muntjac & 0.553 &   0.755 & (-0.141,1.868) \\ 
  Slope & Greater Mousedeer & 0.585 &   -0.736 & (-1.938,0.143) \\ 
  Aboveground biomass (Satellite-derived) & Bearded Pig & 0.879 &   1.156 & (0.256,2.021) \\ 
   & Orangutan & 0.569 &   0.973 & (-0.025,2.641) \\ 
   & Pig-tailed Macaque & 0.903 &   1.185 & (0.301,2.012) \\ 
   \hline
\end{tabular}
\label{tbl:MSOM_psi_case_study}
\end{adjustbox}
\end{table}

\begin{table}[ht]
\centering

\end{table}

\begin{longtable}{@{}p{3.1cm} l r p{2.6cm} r l@{}}
\caption{Multi-species occupancy model (MSOM) variable selection results for
detection probability of the tropical mammal community. Only active predictors
achieving a posterior inclusion probability ($\text{PIP} \geq 0.5$) are
displayed. The $\delta$ value dictates distance decay, with smaller values of
$\delta$ indicating localised pressure.} \\
\hline
Predictor & Species & PIP & Factor Level & Mean & 95\% PCI \\
\hline
\endfirsthead
\multicolumn{6}{c}{\tablename\ \thetable{} -- continued} \\
\hline
Predictor & Species & PIP & Factor Level & Mean & 95\% PCI \\
\hline
\endhead
\hline
\endfoot
Land use & Leopard Cat & 0.512 & Heavily-degraded forest & -0.183 & (-1.405,0.956) \\ 
   &  &  & Managed forest & 0.281 & (-0.887,1.524) \\ 
   &  &  & Oil palm & 1.041 & (-0.343,2.607) \\ 
  Slope & Bearded Pig & 0.522 &  & -0.327 & (-0.693,-0.036) \\ 
   & Sun Bear & 0.604 &  & -0.550 & (-1.207,0.09) \\ 
  Aboveground biomass (Satellite-derived) & Common Porcupine & 0.549 &  & 0.544 & (-0.08,1.33) \\ 
  Vegetation greenness & Sun Bear & 0.837 &  & -1.075 & (-2.03,-0.068) \\ 
  Edge effect & Common Porcupine & 0.689 &  & -0.589 & (-1.148,-0.034) \\ 
   & Lesser Mousedeer & 0.914 &  & 1.172 & (0.192,2.411) \\ 
  Distance to the nearest road & Lesser Mousedeer & 0.640 &  & -0.757 & (-2.152,0.249) \\ 
  Human population density & Yellow Muntjac & 0.805 &  & -1.468 & (-3.117,-0.168) \\ 
  Accessibility & Common Porcupine & 0.777 &  & 0.748 & (-0.008,1.387) \\ 
  Human population pressure $(\delta = 2)$ & Pig-tailed Macaque & 0.579 &  & 0.479 & (-0.135,0.976) \\ 
  Human population pressure $(\delta = 5)$ & Lesser Mousedeer & 0.548 &  & 0.585 & (-0.198,1.432) \\ 
   & Red Muntjac & 0.536 &  & -0.469 & (-1.058,0.005) \\ 
  Human population pressure $(\delta = 25)$ & Bearded Pig & 0.734 &  & 0.716 & (-0.223,1.584) \\ 
Deployment feature & Bearded Pig & 0.976 & Forest clearing & -0.798 & (-1.768,0.142) \\ 
   &  &  & Forest fragment & -0.905 & (-1.902,0.06) \\ 
   &  &  & Logging road & 0.330 & (-0.759,1.439) \\ 
   &  &  & Oil palm & -1.744 & (-2.995,-0.47) \\ 
   &  &  & Riparian & 0.353 & (-0.414,1.128) \\ 
   &  &  & River & -0.643 & (-1.831,0.556) \\ 
   &  &  & Steep embankment & -0.768 & (-2.232,0.806) \\ 
   &  &  & Trail & 0.124 & (-0.612,0.865) \\ 
   &  &  & Trail (ridge) & 0.103 & (-1.136,1.352) \\ 
   &  &  & Trail convergence & -0.266 & (-1.441,0.895) \\ 
   & Common Porcupine & 0.547 & Forest clearing & -0.576 & (-2.162,1.048) \\ 
   &  &  & Forest fragment & 0.006 & (-0.998,0.995) \\ 
   &  &  & Logging road & -0.141 & (-1.256,0.977) \\ 
   &  &  & Oil palm & -1.027 & (-2.409,0.279) \\ 
   &  &  & Riparian & 0.604 & (-0.397,1.598) \\ 
   &  &  & River & -0.474 & (-1.98,1.183) \\ 
   &  &  & Steep embankment & -0.391 & (-1.927,1.322) \\ 
   &  &  & Trail & -0.128 & (-1.022,0.736) \\ 
   &  &  & Trail (ridge) & 0.183 & (-1.183,1.534) \\ 
   &  &  & Trail convergence & -0.026 & (-1.385,1.397) \\ 
   & Greater Mousedeer & 0.888 & Forest clearing & -1.599 & (-3.348,0.106) \\ 
   &  &  & Forest fragment & -1.604 & (-3.16,-0.138) \\ 
   &  &  & Logging road & -1.310 & (-3.043,0.398) \\ 
   &  &  & Oil palm & -2.332 & (-4.035,-0.503) \\ 
   &  &  & Riparian & -0.685 & (-1.881,0.41) \\ 
   &  &  & River & -1.518 & (-3.227,0.192) \\ 
   &  &  & Steep embankment & -1.490 & (-3.226,0.241) \\ 
   &  &  & Trail & -1.503 & (-2.791,-0.338) \\ 
   &  &  & Trail (ridge) & -1.136 & (-2.922,0.571) \\ 
   &  &  & Trail convergence & -1.159 & (-2.984,0.565) \\ 
   & Lesser Mousedeer & 0.619 & Forest clearing & -0.537 & (-2.188,1.107) \\ 
   &  &  & Forest fragment & -0.566 & (-2.071,0.949) \\ 
   &  &  & Logging road & -0.223 & (-1.822,1.432) \\ 
   &  &  & Oil palm & -1.130 & (-2.857,0.595) \\ 
   &  &  & Riparian & 0.263 & (-1.077,1.52) \\ 
   &  &  & River & -0.625 & (-2.112,0.849) \\ 
   &  &  & Steep embankment & -0.384 & (-2.002,1.28) \\ 
   &  &  & Trail & 0.524 & (-0.646,1.888) \\ 
   &  &  & Trail (ridge) & -0.049 & (-1.76,1.635) \\ 
   &  &  & Trail convergence & 0.296 & (-1.074,1.679) \\ 
   & Sambar Deer & 0.791 & Forest clearing & -0.766 & (-2.385,0.924) \\ 
   &  &  & Forest fragment & -0.603 & (-1.669,0.401) \\ 
   &  &  & Logging road & -0.506 & (-2.12,1.213) \\ 
   &  &  & Oil palm & -1.120 & (-2.644,0.621) \\ 
   &  &  & Riparian & 0.687 & (-0.062,1.481) \\ 
   &  &  & River & -0.672 & (-1.994,0.586) \\ 
   &  &  & Steep embankment & -0.555 & (-2.131,1.165) \\ 
   &  &  & Trail & -0.179 & (-1.208,0.745) \\ 
   &  &  & Trail (ridge) & -0.218 & (-1.827,1.424) \\ 
   &  &  & Trail convergence & 0.295 & (-0.877,1.456) \\ 
   & Sun Bear & 0.644 & Forest clearing & -0.964 & (-2.558,0.6) \\ 
   &  &  & Forest fragment & -1.029 & (-2.503,0.379) \\ 
   &  &  & Logging road & -0.512 & (-2.025,1.004) \\ 
   &  &  & Oil palm & -1.536 & (-3.103,-0.03) \\ 
   &  &  & Riparian & -0.211 & (-1.333,0.898) \\ 
   &  &  & River & -0.786 & (-2.303,0.682) \\ 
   &  &  & Steep embankment & -0.831 & (-2.515,0.857) \\ 
   &  &  & Trail & -0.668 & (-2.034,0.662) \\ 
   &  &  & Trail (ridge) & 0.091 & (-1.452,1.683) \\ 
   &  &  & Trail convergence & -0.490 & (-2.146,1.187) 
   \label{tbl:MSOM_p_case_study}
\end{longtable}

\subsubsection{Convergence of community-level variance parameters}
\label{sec:msom_convergence}

Convergence of the tropical mammal community model was assessed using the
rank-normalised, folded-split potential scale reduction factor and the
associated bulk and tail effective sample sizes, $\hat{R}$,
$\mathrm{ESS}_{\text{bulk}}$ and $\mathrm{ESS}_{\text{tail}}$
\citep{vehtari2021rank}, computed across four chains for all monitored
parameters. This diagnostic is more sensitive than the classical potential
scale reduction factor \citep{brooks1998general} to mixing failures confined to
either the central mass or the tails of a posterior. For the species-level inclusion
indicators ($\gamma^{\xi}_{s,\ell}$), regression coefficients
($\nu^{\xi}_{s}$), and community-level means ($\alpha^{\xi}$), $\hat{R} < 1.01$ with adequate bulk and tail ESS for the large majority of
parameters.\vspace*{0.25cm}

The community-level variances $\sigma^2_{\xi,\ell}$ of the two categorical
covariates, land use (LU; three levels) and deployment feature (DF; ten
levels), were the exception. For all four such parameters, across the occupancy
and detection components, mixing was poor: $\hat{R}$ ranged from $1.09$ to
$1.45$ and $\mathrm{ESS}_{\text{bulk}}$ from $7.8$ to $26.5$, although the
classical effective sample size exceeded $14{,}000$ in every case (Web
Table~\ref{tab:msom_convergence}). This is consistent with the small number of
species contributing to each variance update: the number of species with the
group included had a median of $3$ (95\% range $0$--$7$) for both groups on
occupancy and for LU on detection, and $7$ (95\% range $3$--$10$) for DF on detection, out
of 27 species. The shape parameter of the full conditional for
$\sigma^2_{\xi,\ell}$ scales with this number (Web Appendix~\ref{sec:mcmc_com}).\vspace*{0.25cm}

To assess sensitivity to the prior, we refitted the model with group-size-scaled
hyperparameters, $\sigma^2_{\xi,\ell} \sim \mathrm{IG}(4L_\ell, 0.75L_\ell)$, with
$L_\ell$ the number of parameters in group $\ell$, which leaves the prior mean
approximately unchanged but concentrates it for larger groups. Mixing did not
improve ($\hat{R}$ $1.16$--$1.79$, $\mathrm{ESS}_{\text{bulk}}$ $5.9$--$16.4$),
and the posterior means of the four variances fell from $0.40$--$0.69$ to
$0.25$--$0.38$, confirming that they are weakly identified and largely
prior-driven in this application. We therefore retain the uniform prior
$\mathrm{IG}(4, 0.75)$ and do not report posterior summaries for these
parameters.

These variances are nuisance quantities, entering inference only through the
prior on the species-level coefficients, so we assessed whether their poor
mixing and prior sensitivity affected the posterior inclusion probabilities.
Across chains, the largest spread in species-level PIPs was $0.18$ for both
groups on occupancy and $0.24$ and $0.32$ for LU and DF on detection. Strongly
supported pairs were stable (e.g.\ DF for Bearded Pig: $0.967$--$0.980$
across chains), whereas LU on detection for Leopard Cat straddled the
threshold ($0.608$, $0.373$, $0.495$, $0.573$; pooled $\mathrm{PIP}=0.512$).
Across priors, no occupancy selection changed (largest PIP difference $0.13$),
and five detection selections changed, all for pairs with PIPs between $0.38$
and $0.56$ under either prior (largest difference $0.18$). Selection is
therefore robust for well-supported effects, while effects close to the median
probability threshold should be interpreted with the caveat that their status
depends on the prior and on Monte Carlo error. We report PIPs pooled across all
four chains throughout.

\begin{table}[H]
\centering
\caption{Convergence diagnostics for the community-level variances
$\sigma^2_{\xi,\ell}$ of land use (LU) and deployment feature (DF), under the
uniform prior $\mathrm{IG}(4, 0.75)$ and the group-size-scaled prior
$\mathrm{IG}(4L_\ell, 0.75L_\ell)$, across four MCMC chains. $\hat{R}$,
$\mathrm{ESS}_{\text{bulk}}$ and $\mathrm{ESS}_{\text{tail}}$ are the
rank-normalised diagnostics of \citet{vehtari2021rank}; $n_{\text{eff}}$ is the
classical effective sample size from \texttt{coda} \citep{plummer2006coda},
shown for comparison.}
\label{tab:msom_convergence}
\begin{tabular}{lllccccc}
\hline
Prior & Component & Covariate & Mean & $\hat{R}$ & $\mathrm{ESS}_{\text{bulk}}$ & $\mathrm{ESS}_{\text{tail}}$ & $n_{\text{eff}}$ \\
\hline
Uniform & $\psi$ & LU & 0.402 & 1.24 & 11.8 & 45.1  & 17{,}840 \\
        & $\psi$ & DF & 0.684 & 1.09 & 26.5 & 166.3 & 14{,}732 \\
        & $p$    & LU & 0.438 & 1.20 & 13.4 & 35.8  & 14{,}911 \\
        & $p$    & DF & 0.685 & 1.45 & 7.8  & 36.5  & 17{,}852 \\
Scaled  & $\psi$ & LU & 0.253 & 1.27 & 10.8 & 26.5  & 17{,}616 \\
        & $\psi$ & DF & 0.256 & 1.49 & 7.4  & 26.2  & 13{,}877 \\
        & $p$    & LU & 0.354 & 1.16 & 16.4 & 104.2 & 11{,}102 \\
        & $p$    & DF & 0.377 & 1.79 & 5.9  & 27.3  & 11{,}954 \\
\hline
\end{tabular}
\end{table}

\end{document}